\pdfoutput=1
\documentclass[aps,prl,reprint,superscriptaddress,amsmath,amssymb,floatfix]{revtex4-2}
\usepackage{amsmath,amssymb,bm,amsthm,graphicx,booktabs,array}
\usepackage[T1]{fontenc}
\usepackage[colorlinks=true,linkcolor=blue,citecolor=blue,urlcolor=blue]{hyperref}
\newcommand{\Tr}{\operatorname{Tr}}
\newcommand{\supp}{\operatorname{supp}}

\newcommand{\diag}{\operatorname{diag}}

\newcommand{\E}{\mathbb E}
\newcommand{\R}{\mathbb R}
\newcommand{\C}{\mathbb C}
\newcommand{\Z}{\mathbb Z}
\newcommand{\Fp}{\tilde{F}^{\text{opt}}}
\newcommand{\dL}{d_L}

\newcommand{\rhoE}{\rho_E}
\newcommand{\Chan}{\mathcal N}

\newcommand{\ket}[1]{\lvert #1\rangle}
\newcommand{\bra}[1]{\langle #1\rvert}

\newcommand{\abs}[1]{\lvert #1\rvert}
\newcommand{\norm}[1]{\lVert #1\rVert}

\newtheorem{theorem}{Theorem}
\newtheorem{lemma}{Lemma}

\newtheorem{corollary}{Corollary}

\newcommand{\authors}{%
\author{Guo Zheng}
\email{guozheng@uchicago.edu}
\affiliation{Pritzker School of Molecular Engineering, The University of Chicago, Chicago, Illinois 60637, USA}
\author{Liang Jiang}
\email{liangjiang@uchicago.edu}
\affiliation{Pritzker School of Molecular Engineering, The University of Chicago, Chicago, Illinois 60637, USA}}
\usepackage{xcolor}

\begin{document}
\title{Achieving coherent information rates for Gaussian-dilatable channels
through Gottesman-Kitaev-Preskill codes}
\authors
\begin{abstract}
We show that Gottesman-Kitaev-Preskill (GKP) codes attain the positive
part of the infinite-energy coherent information of a thermal state for
single-mode Gaussian-dilatable channels with finite-energy environments.
For thermal loss and amplification, GKP codes achieve the quantum capacity
at sufficiently low noise. We bound the recovery infidelity of finite-energy
GKP codes under thermal loss and obtain the limiting bound in closed form.
We also establish rigorous connections among lattice packing, mean
energy, and code performance.
\end{abstract}
\maketitle

Gaussian channels model noise by coupling a signal to a Gaussian
environment through a Gaussian unitary~\cite{caruso2008}. The quantum
capacity of many such channels remains unknown. Nevertheless, coding
theorems guarantee rates below the coherent information without specifying
the code or decoder~\cite{devetak2005,wildeqi2018energy}.
The coherent information of a thermal state thus provides a standard
benchmark for explicit codes~\cite{holevowerner2001,rosati2018}.

GKP codes encode quantum information in phase-space lattices~\cite{gkp2001,conrad2022}.
Numerical comparisons at similar energies and with optimized recovery
favor GKP codes over cat and binomial codes across a broad range of
pure-loss parameters~\cite{albert2018}. Inspired by these results,
experimentalists demonstrated grid-state error correction~\cite{campagne2020}
and later adapted a protocol for stabilizing finite-energy GKP
states~\cite{royer2020} to achieve storage beyond break-even~\cite{sivak2023}.

From an information-theoretic perspective, Harrington and
Preskill~\cite{harrington2001} established achievable GKP rates for Gaussian
displacement noise. For practical channels such as thermal loss, one can
compensate for attenuation by amplification and apply the displacement-noise
bound. The amplifier's added noise limits the achievable rate~\cite{albert2018,nohalbertjiang2019}.
On the other hand, the near-optimal fidelity~\cite{zheng2024} gives direct
rate bounds for pure loss and amplification~\cite{zheng2025}. Furthermore,
concatenation removes the integer-floor restriction on GKP rates,
allowing a continuous approach to the pure-loss capacity and the
displacement-noise benchmark~\cite{subramanian2025}.

For thermal loss, however, pre-amplified GKP codes generally fall short
of the thermal-state benchmark~\cite{nohalbertjiang2019}.
Recent work~\cite{mele2026,pirandola2026exact,zhuang2026thermal} shows that
this benchmark equals the unassisted quantum capacity of thermal attenuators
and amplifiers at sufficiently low noise.
We close this gap by proving that GKP codes attain the benchmark
exactly for both channels. The proof extends to single-mode Gaussian-dilatable
channels with finite-energy environments.

\emph{Channel.}---For loss, a beam splitter couples the signal mode $\hat a$ to an environmental mode
$\hat e$. The Heisenberg-picture input-output relation is
\begin{equation}
 \hat a\otimes I_E\xrightarrow{\hat U}
 \sqrt{c_2}\,\hat a\otimes I_E+\sqrt{c_1}\,I_a\otimes\hat e,
 \label{eq:model}
\end{equation}
where $\hat U$ is the interaction unitary. For two-mode squeezing (amplification), replace $\hat e$ by $\hat e^\dagger$.
For $0<\eta<1$ and $G>1$, the interaction coefficients are
\begin{equation}
 (c_1,c_2):=\begin{cases}
 (1-\eta,\eta),&\text{beam splitter},\\
 (G-1,G),&\text{two-mode squeezing}.
 \end{cases}
 \label{eq:maincoefficients}
\end{equation}
A displacement $\alpha$ on the discarded mode corresponds to input displacements of
magnitudes $\sqrt{c_1}|\alpha|$ on the signal and $\sqrt{c_2}|\alpha|$ on the
environment. We define
\begin{equation}
        \chi:=c_2/c_1,
\end{equation}
the squared ratio of the environmental displacement amplitude to that of the
signal.

\begin{figure*}[!t]
 \centering\includegraphics[width=\textwidth]{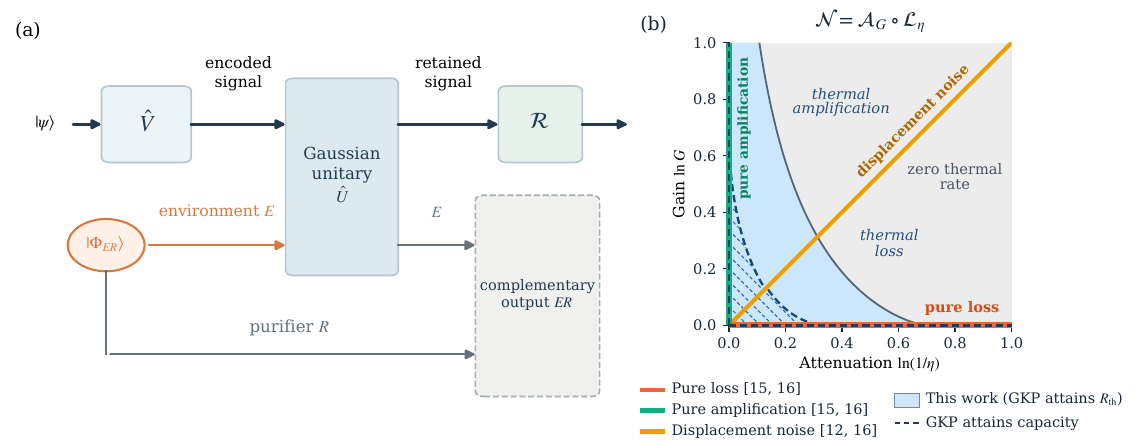}
 \caption{Gaussian-dilatable channels and the Gaussian-channel landscape.
 (a) The isometry $\hat V$ encodes the logical input in GKP codewords.
 A Gaussian unitary $\hat U$ couples the signal to the environment, and
 $\mathcal R$ acts on the retained signal. The state $\ket{\Phi_{ER}}$
 purifies $\rhoE$. The discarded output $E$ and purifier $R$ form the
 complementary output.
 (b) Phase-insensitive, phase-preserving Gaussian channels factor as
 $\mathcal A_G\circ\mathcal L_\eta$, with pure-loss transmissivity $\eta$
 and quantum-limited amplifier gain $G$.
 GKP codes attain the thermal rate $R_{\mathrm{th}}$, the positive part of the
 infinite-energy coherent information of a thermal state. This rate is positive
 in blue and zero in gray. It equals the quantum capacity $Q$ in the hatched
 region~\cite{mele2026,pirandola2026exact,zhuang2026thermal} and along both dashed axes.
 Colored lines mark prior GKP results~\cite{zheng2025,subramanian2025,harrington2001}.}
 \label{fig:generalinteraction}
\end{figure*}

More generally, a channel is \emph{Gaussian-dilatable} if it admits
a representation~\cite{sabapathy2017photonadded,lami2018linear}
\begin{equation}
 \Chan(\rho):=\Tr_{E}\!\left[\hat U(\rho\otimes\rhoE)\hat U^\dagger\right],
 \label{eq:maingaussiandilatable}
\end{equation}
where $\hat U$ is a Gaussian unitary and $\rhoE$ is a state on
finitely many environmental modes.
Figure~\ref{fig:generalinteraction}(a) illustrates this dilation and
its complementary output.

Phase-insensitive, phase-preserving Gaussian channels are a special
case~\cite{weedbrook2012} and admit the decomposition~\cite{giovannetti2015}
\begin{equation}
 \Chan=\mathcal A_G\circ\mathcal L_\eta.
 \label{eq:maingaussiancomposition}
\end{equation}
Here $\mathcal L_\eta$ is pure loss ($0<\eta\leq1$) and
$\mathcal A_G$ is quantum-limited amplification ($G\geq1$).

For thermal loss, we can equivalently use a beam splitter with a
single-mode thermal environment of mean occupation $\bar n\geq0$,
\begin{equation}
 \rhoE=\rho_{\rm th}(\bar n):=
 \sum_{m=0}^\infty\frac{\bar n^m}{(1+\bar n)^{m+1}}\ket m\bra m.
 \label{eq:mainthermalstate}
\end{equation}
The rate depends on the environment through its von Neumann entropy
\begin{equation}
 S(\rhoE):=-\Tr(\rhoE\log\rhoE).
 \label{eq:mainentropy}
\end{equation}
We use $\log$ for the base-two logarithm.

\pagebreak[3]
\emph{Gottesman-Kitaev-Preskill code.}---The commuting displacements
$\hat S_i:=\hat D(\xi(v_i))$ generate the stabilizer group of an ideal GKP code.
Its codewords satisfy $\hat S_i\ket\mu_0=\ket\mu_0$~\cite{gkp2001,zheng2025}.
The real vectors $v_i$ generate a symplectically integral lattice $\Lambda$,
with $\xi_j(x):=\sqrt\pi(x_{2j-1}+ix_{2j})$ converting lattice coordinates
to complex displacement amplitudes. Each generator $\hat S_i$ corresponds to the lattice point $v_i$.
Displacements that commute with all stabilizers act as logical operators. Their
lattice coordinates form the symplectic dual $\Lambda^\perp$. 

Ideal codewords have infinite energy. We therefore apply the envelope
operator and normalize the resulting states to obtain
$\ket\mu_\Delta\propto e^{-\Delta^2\hat n_{\rm tot}}\ket\mu_0$,
where $\Delta>0$ and $\hat n_{\rm tot}:=\sum_j\hat a_j^\dagger\hat a_j$.
Since these codewords can overlap, we Gram-orthonormalize them
to obtain the encoded basis states $\hat V\ket\mu$.
The normalized codewords become exponentially close to orthonormal
as energy grows.

\emph{Near-optimal fidelity.}---To bound the recovery error for an
isometry $\hat V:\C^{\dL}\to\mathcal H_a$ and Kraus operators $\hat K_a$,
we use the quantum error correction (QEC) matrix
\begin{equation}
 M_{\mu a,\nu b}:=\bra\mu \hat V^\dagger\hat K_a^\dagger\hat K_b\hat V\ket\nu.
 \label{eq:qecmain}
\end{equation}
The trace of $M$ equals the logical dimension $\dL$. With $\Tr_L$ the logical partial trace
and $\norm{\cdot}_F$ the Frobenius norm, the near-optimal fidelity is~\cite{zheng2024}
\begin{equation}
 \Fp:=\frac{\norm{\Tr_L\sqrt M}_F^2}{\dL^2}.
 \label{eq:petzmain}
\end{equation}
The Petz recovery~\cite{barnumknill2002} attains entanglement fidelity
$\Fp$. The optimal entanglement fidelity $F^{\rm opt}$ satisfies
$\tfrac12(1-\Fp)\leq1-F^{\rm opt}\leq1-\Fp$.

The same matrix describes information leakage, since $M/\dL$ is the
transpose of the Choi state of the encoded complementary channel.
For a mixed bath, the discarded mode $E$ and purifier $R$ form the complementary
output [Fig.~\ref{fig:generalinteraction}(a)].

To evaluate $M$, we first decompose the bath state as
\begin{equation}
 \rhoE=\sum_r\lambda_r\ket{\phi_r}\bra{\phi_r}.
 \label{eq:environmentspectrum}
\end{equation}
For $N$ uses, we substitute the purification of $\rhoE^{\otimes N}$
into the channel dilation and use Eq.~\eqref{eq:model} to obtain
\begin{widetext}

\begin{equation}
 M_{\mu\ell r,\nu k s}
 =\sqrt{\lambda_r\lambda_s}
 \int\frac{d^{2N}\alpha}{\pi^N}
 \bra k\hat D(-\alpha)\ket\ell\bra{\phi_r}\hat D(\sqrt{c_2}\alpha)\ket{\phi_s}
 \bra\mu \hat V^\dagger\hat D(g(\alpha))\hat V\ket\nu,
 \label{eq:mainweyl}
\end{equation}
\end{widetext}
Here $\mu,\nu$ label logical codewords and $\ell,k$ label Fock states of the
discarded modes. For $N$ independent uses, $r,s$ label terms in the
purification $\sum_r\sqrt{\lambda_r}\ket{\phi_r}_E\otimes\ket r_R$,
where $\lambda_r$ and $\ket{\phi_r}$ are the eigenvalues and
eigenvectors of $\rhoE^{\otimes N}$.
The displacement is $g(\alpha):=-\sqrt{c_1}\alpha$ for a beam splitter
and $g(\alpha):=-\sqrt{c_1}\alpha^\ast$ for two-mode squeezing.
Thus, for any isometric encoding, Eq.~\eqref{eq:mainweyl} separates
the discarded-mode, environment, and code overlaps.

\begin{figure*}[!tb]
 \centering\includegraphics[width=\textwidth]{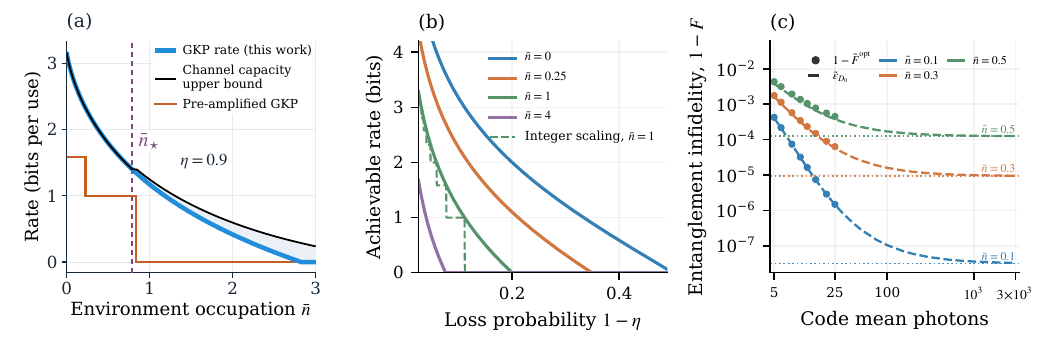}
 \caption{Achievable GKP rates and finite-energy performance under thermal loss.
 Rates are in bits per channel use.
 (a) At $\eta=0.9$, GKP codes (blue) achieve the thermal rate $R_{\mathrm{th}}$.
 For $\bar n\leq\bar n_\star$, this rate matches the capacity upper bound
 (black), so $R_{\mathrm{th}}=Q$~\cite{mele2026,pirandola2026exact,zhuang2026thermal,supplement}.
 The orange staircase shows the rate of the pre-amplified
 GKP construction~\cite{nohalbertjiang2019}.
 (b) Solid curves show the achievable rates for different bath occupations.
 The dashed staircase shows integer scaling at $\bar n=1$.
 (c) At $\eta=0.95$, points give the near-optimal infidelity $1-\Fp$ for
 square GKP qubits with 5--25 mean photons. Dashed curves give the $D_0$
 proxy $\tilde\epsilon_{D_0}$ from the finite-energy lattice-pair integral
 up to 3000 photons. Dotted lines give its infinite-energy limits.}
 \label{fig:rates}
\end{figure*}

\emph{Achievable rates.}---Consider independent uses of either interaction
in Eq.~\eqref{eq:model}.

\begin{samepage}
\begin{theorem}\label{thm:mainrate}
For finite $S(\rhoE)$ and every rate below
\begin{equation}
 R=\max\left(\log\chi-S(\rhoE),0\right),
 \label{eq:rate}
\end{equation}
a family of finite-energy GKP codes and recovery channels achieves that rate with
entanglement fidelity approaching one.
\end{theorem}
\par\end{samepage}

Each code has finite energy, which can grow with block length as
$\Delta\to0$. The bath itself may be non-Gaussian and have infinite mean energy.
For a thermal bath, $S(\rhoE)=g_2(\bar n)$, where
$g_2(n):=(n+1)\log(n+1)-n\log n$ and $g_2(0)=0$.
For baths of finite mean energy, the lower bounds of
Lim \emph{et al.}~\cite{lim2019} give Eq.~\eqref{eq:rate} in the infinite-energy limit.

The proof bounds the leakage of logical information. In QEC, the
exact correction of errors requires the complementary output to be
independent of the logical input. This is the Knill--Laflamme condition
$M=I_L\otimes D$~\cite{knilllaflamme1997}. The normalized complementary reference $D$
represents the joint state of the discarded output and purifier up to
transposition. For a maximally mixed logical input, the marginal reference
is $D_{\rm marg}:=\Tr_LM/\dL$~\cite{zheng2024}.

To measure deviations from $I_L\otimes D$, diagonalize $D$ on its support as
$D_U:=UDU^\dagger=\sum_a d_a\ket a\bra a$ with $d_a>0$, and set $M_U:=(I_L\otimes
U)M(I_L\otimes U^\dagger)$.
The infidelity proxy is
\begin{equation}
 \tilde\epsilon_D(M):=\frac1{\dL}\sum_{\mu\nu ab}
 \frac{\abs{(M_U-I_L\otimes D_U)_{\mu a,\nu b}}^2}
 {(\sqrt{d_a}+\sqrt{d_b})^2},
 \label{eq:proxy}
\end{equation}
where a positive trace-class reference $D$ is \emph{admissible} if $\supp
M\subseteq\C^{\dL}\otimes\supp D$ and $\tilde\epsilon_D(M)<\infty$.
Small reference eigenvalues give greater weight to the corresponding
matrix elements.

Near exact correctability, $\tilde\epsilon_{D_{\rm marg}}$ is the leading term of
$1-\Fp$ at fixed finite dimension and reference support~\cite{zheng2025}.

\begin{samepage}
\begin{lemma}\label{lem:mainglobal}
For every isometric code, trace-preserving channel, and admissible
complementary reference $D$, the near-optimal infidelity obeys
\begin{equation}
 1-\Fp\leq4\,\tilde\epsilon_D(M).
\label{eq:global}
\end{equation}
\end{lemma}
\par\end{samepage}

The factor of four is independent of the dimension and spectrum of $D$,
so we can choose the reference to suit each calculation.
For the finite-energy bound we use
$D_0:=[\Chan^c(\rho_{\rm th}(n_\Delta))]^T$, the transposed complementary
output for a thermal state with mean photon number equal to the code
energy parameter $n_\Delta:=(e^{2\Delta^2}-1)^{-1}$.
For the coding theorem, we use the product reference $D_{\rm p}:=\rho_{\rm
th}(\tilde n_\Delta)^{\otimes N}\otimes\diag(\lambda_r)$, where $\tilde
n_\Delta:=c_1n_\Delta+(c_1+c_2-1)/2$. Its factors describe the thermal state of the discarded modes and the state of the
purification register. The latter has the same spectrum as the environmental state.
In the asymptotic coding limit, GKP families produce complementary
outputs approaching $D_{\rm p}$ for a maximally mixed logical
input~\cite{supplement}.

\emph{Finite-energy performance.}---At high energy, the overlap
$\hat V^\dagger\hat D(\alpha)\hat V$ in Eq.~\eqref{eq:mainweyl} peaks near
$\xi(x)$ for $x\in\Lambda^\perp$. A Gaussian envelope suppresses peaks
at large displacements~\cite{zheng2025}. For thermal loss, integrating
these Gaussian peaks gives a sum over the dual lattice. For a kernel $f$,
write
\begin{equation}
 S_f(\Lambda):=\sum_{x\in\Lambda\setminus\{0\}}f(x).
 \label{eq:mainkernelsum}
\end{equation}
For a fixed one-mode lattice and fixed thermal-loss parameters, the proxy for the
normalized encoding with QEC matrix $M_\Delta$ is
\begin{equation}
 \tilde\epsilon_{D_0}(M_\Delta)
 =S_{\kappa_{\bar n}}(\Lambda^\perp)+\mathcal O(n_\Delta^{-1}).
 \label{eq:mainfiniteproxy}
\end{equation}
For $v:=\chi\norm{\xi(x)}^2$, the radial thermal-loss kernel is
\begin{equation}
 \kappa_{\bar n}(x):=e^{-(2\bar n+1)v}
 \sum_{j\in\mathbb Z}
 \frac{I_{|j|}\!\left(2v\sqrt{\bar n(1+\bar n)}\right)}
 {4\cosh^2\!\left(\frac j4\ln t_E\right)}.
 \label{eq:mainthermalkernel}
\end{equation}
Here $I_j$ is the modified Bessel function of the first kind and $t_E:=\bar
n/(1+\bar n)$ for $\bar n>0$. In vacuum, $\kappa_0(x)=e^{-v}/4$.
A summable Gaussian bound controls the remainder. Including all orders
and the Gram correction gives the dashed curves in Fig.~\ref{fig:rates}(c),
which closely track the Petz infidelity. At high energy, lattice
sums and quadrature avoid the matrix square root in Eq.~\eqref{eq:petzmain}.

\emph{Energy dependence.}---Under pure loss, numerical studies found
lower GKP infidelity at higher code energies~\cite{albert2018,zheng2024,zheng2025}.
By contrast, at fixed Fock-state spacing, increasing the energy need
not improve the performance of cat or binomial codes~\cite{zheng2024}.
For a fixed one-mode GKP lattice, we can study this trend using
the $D_0$ proxy. Under pure loss or quantum-limited amplification,
\begin{equation}
 \frac{d\tilde\epsilon_{D_0}(M_\Delta)}{dn_\Delta}
 =-\frac{8c_2-3}{32c_1^2n_\Delta^2}S_h(\Lambda^\perp)
   +\mathcal O(n_\Delta^{-3}),
 \label{eq:mainenergy}
\end{equation}
where $h(x):=\norm{\xi(x)}^2e^{-\chi\norm{\xi(x)}^2}$ and
$S_h(\Lambda^\perp)>0$. Thus the proxy decreases at high energy for pure loss
with $\eta>3/8$ and for every quantum-limited amplifier. For $\eta>3/8$,
this decrease persists at sufficiently small fixed $\bar n>0$~\cite{supplement}.

\begin{figure*}[t]
 \centering\includegraphics[width=\textwidth]{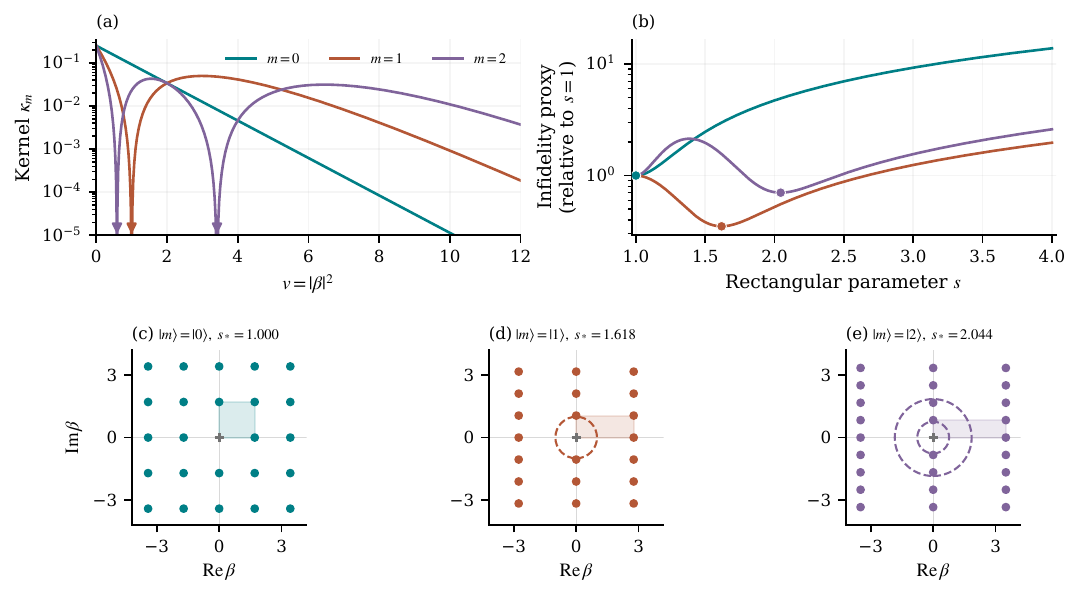}
 \caption{Environmental overlap nodes change the preferred
 GKP lattice geometry. The environment is $\ket m$, $m=0,1,2$~\cite{lami2020}.
(a) Triangles mark the zeros of the Laguerre polynomials in $\kappa_m$.
 (b) At $\eta=0.65$, we plot the infinite-energy proxy for rectangular
 qubit dual lattices $\Lambda_s^\perp=\diag(s,s^{-1})\Z^2/\sqrt2$,
 normalized to its value at $s=1$ for each $m$.
 Dots mark the numerical minima over $1\leq s\leq4$.
 (c)--(e) The minimizing lattices in $\beta$ coordinates. Dashed rings
 mark Laguerre zeros, shading identifies a cell of aspect ratio $s^2$,
 and the cross marks the excluded origin.
 }
 \label{fig:mainnodes}
\end{figure*}

\emph{Infinite-energy limit.}---As $\Delta\to0$, the proxy becomes a sum of environmental displacement overlaps
over the dual lattice. Using the spectrum of the block environment
$\rhoE^{\otimes N}$ as in Eq.~\eqref{eq:environmentspectrum}, the QEC
matrix $M_\Delta$ and product reference $D_{\rm p}$ defined above give
\begin{equation}
 \lim_{\Delta\to0}\tilde\epsilon_{D_{\rm p}}(M_\Delta)
 =S_{f_{\rhoE}}(\Lambda^\perp).
 \label{eq:limit}
\end{equation}
The environmental kernel is
\begin{equation}
 f_{\rhoE}(x):=\sum_{r,s}
 \frac{\lambda_r\lambda_s
 |\langle\phi_r|\hat D(\beta(x))|\phi_s\rangle|^2}
 {(\sqrt{\lambda_r}+\sqrt{\lambda_s})^2}.
 \label{eq:mainenvironmentkernel}
\end{equation}
Here $\beta(x):=-\sqrt\chi\,\xi(x)$ for a beam splitter, with
$\xi(x)$ complex conjugated for two-mode squeezing.
The eigenvalues determine the weights, and the eigenvectors determine the
displacement overlaps.

For a thermal state, Eq.~\eqref{eq:mainenvironmentkernel} reduces to
$\kappa_{\bar n}$ in Eq.~\eqref{eq:mainthermalkernel}, the same kernel
that gives the $D_0$ limits in Fig.~\ref{fig:rates}(c).
In vacuum, $D_{\rm p}=D_0$ and $f_{\rhoE}(x)=\kappa_0(x)$, recovering the
pure-loss and amplification results of Ref.~\cite{zheng2025}.
The thermal kernel is positive and radial. For non-Gaussian environments,
the kernel can depend on direction or vanish at particular displacements
[Fig.~\ref{fig:mainnodes}].

We average Eq.~\eqref{eq:limit} over lattices to prove the rate bound.
Earlier GKP proofs used the Buser--Sarnak bound for radial
kernels~\cite{busersarnak1994,harrington2001,zheng2025}. To include
nonradial kernels, we combine the symplectic Siegel first-moment
identity~\cite{kelmeryu2021,conrad2026shadows} with sublattice counting.
For prime $m$, choose $\Lambda$ uniformly among the index-$m$
sublattices of a Haar-random symplectic self-dual lattice.
For any nonnegative integrable $f$,
\begin{equation}
 \E_\Lambda S_f(\Lambda^\perp)
 =m\int_{\R^{2N}}f(x)\,d^{2N}x .
 \label{eq:mainlatticeaverage}
\end{equation}

Since the index $m$ is also the logical dimension $\dL$, varying
$m$ lets us tune the rate $(\log m)/N$ and avoid the integer-floor
restriction of uniformly scaled lattices.

We first derive Eq.~\eqref{eq:limit} for a finite environmental spectrum and finite
Fock support. For a general environment and any fixed $\delta_b>0$,
typicality bounds the retained rank by
$2^{N[S(\rhoE)+\delta_b]}$. Approximating the retained eigenvectors in a finite Fock subspace incurs vanishing
trace-distance error. Lattice averaging and Weyl orthogonality eliminate the dependence on the
environmental eigenbasis. Under the rate condition of
Theorem~\ref{thm:mainrate}, we obtain a sequence of lattices with vanishing
infidelity proxy on the approximating channels. Lemma~\ref{lem:mainglobal}
and the vanishing approximation error then imply that the optimal
infidelity tends to zero on the original channel~\cite{supplement}.

For single-mode Gaussian channels, we can absorb Gaussian unitaries
into the encoder and decoder, leaving six canonical classes
$A_1$, $A_2$, $B_1$, $B_2$, $C$, and $D$~\cite{weedbrook2012}.
Theorem~\ref{thm:mainrate} also allows non-Gaussian environments.
This lets us extend the argument to Gaussian-dilatable channels by
reducing loss and amplification to one effective environmental mode
and treating random displacements separately~\cite{supplement}.

\noindent\begin{minipage}{\columnwidth}
\begin{corollary}\label{cor:gaussian}
Let $\Chan$ be a Gaussian-dilatable channel with one input and one
output mode and a finite-mode environment of finite mean energy.
Write $I_c^\infty(\Chan):=\lim_{n\to\infty}I_c(\rho_{\rm th}(n),\Chan)$.
For every rate below
\begin{equation}
 R=\max(I_c^\infty(\Chan),0),
 \label{eq:maingeneralrate}
\end{equation}
a family of finite-energy GKP codes and recovery channels achieves that rate with
entanglement fidelity approaching one.
\end{corollary}
\end{minipage}

\emph{Geometry beyond packing.}---The rate bound depends on a lattice
average. To choose a specific lattice, however, we must consider the
shape of the kernel. Dense packings guide GKP lattice design for
Gaussian noise and pure loss~\cite{nohalbertjiang2019,zheng2025}.
Examples include the hexagonal lattice in two dimensions and the $D_4$,
$E_8$, and Leech lattices in $4$, $8$, and $24$ dimensions,
respectively~\cite{pfender2004,royer2022}. Among planar lattices of fixed
covolume, the hexagonal lattice minimizes the Gaussian sum~\cite{montgomery1988}.
It therefore minimizes the infinite-energy $D_0$ proxy under thermal loss,
whose kernel is a positive mixture of Gaussians.
For a Fock-state environment $\ket m$~\cite{lami2020}, the limiting
kernel instead takes the form
\begin{equation}
 \kappa_m(x)=\tfrac14e^{-v}L_m(v)^2,\qquad v:=\chi\norm{\xi(x)}^2,
 \label{eq:mainfockkernel}
\end{equation}
where $L_m$ is a Laguerre polynomial.
For $m>0$, even short lattice vectors contribute little to the proxy
near a zero of $L_m$ [Fig.~\ref{fig:mainnodes}(a)]. For example,
at $\eta=0.65$ and $m=1$, the shortest
shell of a rectangular qubit lattice lies near such a zero
[Fig.~\ref{fig:mainnodes}(d)]. Its proxy falls below those of both the square
and hexagonal lattices. For a pure environment, the kernel is proportional
to the squared magnitude of its characteristic function. For Fock environments, Voss \emph{et al.} relate
zeros of this function to suppressed information leakage~\cite{voss2026,supplement}.

\emph{Discussion.}---GKP codes attain the thermal rate for single-mode
Gaussian-dilatable channels with finite-energy environments.
For a fixed beam splitter, our rate bound depends on the environment
only through \mbox{its entropy.} Yet environments with the same entropy, such as
the vacuum and a single-photon state, can favor different lattice geometries.

It remains to determine which rates GKP codes can achieve at fixed
mean energy per mode and to design practical decoders that approach
those rates. Our analysis of information leakage could also guide the
design of other bosonic codes, including quantum spherical
codes~\cite{jain2024spherical}.
\par

We acknowledge support from the ARO (W911NF-23-1-0077), ARO MURI
(W911NF-21-1-0325), AFOSR MURI (FA9550-21-1-0209, FA9550-23-1-0338),
ONR MURI (N000142612102), DARPA (HR0011-24-9-0361), and NSF (OSI-2326767,
OSI-2426975, EEC-2550064, OSI-2553578, OSI-2553619). This material is
based upon work supported by the U.S. Department of Energy, Office of
Science, National Quantum Information Science Research Centers and
Advanced Scientific Computing Research (ASCR) program under contract
number DE-AC02-06CH11357 as part of the InterQnet quantum networking project.
\par

\emph{Data and software availability.}---The numerical data and code used in
this study are available from the authors upon reasonable request.

\begin{samepage}
\emph{AI Use Disclosure.}---G.Z. used OpenAI Codex (\mbox{GPT-6}) and Anthropic
Claude Opus~5 to improve and validate derivations and revise the manuscript.
Codex also assisted with literature searches and \mbox{figure preparation.}
\par\end{samepage}

\end{document}


\title{Supplemental Material:\\
Achieving coherent information rates for Gaussian-dilatable channels\\
through Gottesman-Kitaev-Preskill codes}
\authors
\maketitle
\tableofcontents

\section[Background and notation]{Background and notation}\label{sec:conventions}

\subsection{Phase-space operators}
We follow the phase-space and lattice conventions of Appendices B and C of
Ref.~\cite{zheng2025}. For $N$ modes, let
$\hat x\mathrel{:=}(\hat q_1,\hat p_1,\ldots,\hat q_N,\hat p_N)^T$,
$\Omega\mathrel{:=}I_N\otimes\omega$, and
$\omega\mathrel{:=}\left(\begin{smallmatrix}0&1\\-1&0\end{smallmatrix}\right)$.
Thus $[\hat x_j,\hat x_k]=i\Omega_{jk}$,
$\hat a_j\mathrel{:=}(\hat q_j+i\hat p_j)/\sqrt2$, and the vacuum covariance is $I_{2N}/2$.
The real displacement operator is
\begin{equation}
 \hat T(u)\mathrel{:=}e^{-iu^T\Omega\hat x}.
 \label{eq:realcomplex}
\end{equation}
The complex displacement operator is
$\hat D(\alpha)\mathrel{:=}\exp\!\left(\sum_j\alpha_j\hat a_j^\dagger-\alpha_j^\ast\hat a_j\right)$.
For $u\in\R^{2N}$, define $C\mathrel{:=}I_N\otimes(1\ \ i)/\sqrt2$. The complex
amplitude $\alpha=Cu\in\C^N$ has components $\alpha_j=(u_{2j-1}+iu_{2j})/\sqrt2$,
so $\hat T(u)=\hat D(Cu)$.
Real displacements obey the Weyl relation
\begin{equation}
 \hat T(u)\hat T(v)=e^{-iu^T\Omega v/2}\hat T(u+v).
 \label{eq:weyl}
\end{equation}
Equivalently,
$\hat D(\alpha)\hat D(\beta)=e^{(\alpha\cdot\beta^\ast-\alpha^\ast\cdot\beta)/2}\hat D(\alpha+\beta)$.
The squared Frobenius (Hilbert--Schmidt) norm is
$\norm{A}_F^2\mathrel{:=}\Tr(A^\dagger A)$.
We denote the trace norm by $\norm{\cdot}_1$. Without a subscript, the norm is
spectral for operators and Euclidean for vectors.

We write $\log$ for the base-two logarithm.
The von Neumann entropy is $S(\rho):=-\Tr\rho\log\rho$.

\subsection{Symplectic lattices and GKP stabilizers}
Write the basis vectors $v_i$ as rows of a generator matrix,
\begin{equation}
 M_\Lambda\mathrel{:=}\begin{pmatrix}v_1^T\\ \vdots\\v_{2N}^T\end{pmatrix},\qquad
 \Lambda\mathrel{:=}\{M_\Lambda^T a:a\in\Z^{2N}\},\qquad
 A_\Lambda\mathrel{:=}M_\Lambda\Omega M_\Lambda^T.
 \label{eq:latticegenerator}
\end{equation}
The symplectic dual is
$\Lambda^\perp\mathrel{:=}\{x:x^T\Omega y\in\Z\text{ for all }y\in\Lambda\}$.
Symplectic integrality means that $A_\Lambda$ has integer entries or, equivalently,
that $\Lambda\subseteq\Lambda^\perp$.

The GKP stabilizer generators are $\hat S_i\mathrel{:=}\hat T(\sqrt{2\pi}\,v_i)$.
By Eq.~\eqref{eq:weyl}, the generators commute if and only if $\Lambda$ is
symplectically integral. Their joint $+1$ eigenspace defines the ideal code, and products carry the Weyl phase
\begin{equation}
 \prod_{i=1}^{2N}\hat S_i^{a_i}
 =\exp\!\left[-i\pi\sum_{i<j}a_i a_j(A_\Lambda)_{ij}\right]
   \hat T(\sqrt{2\pi}\,M_\Lambda^T a).
 \label{eq:stabilizerphase}
\end{equation}
The chosen generators fix the phase of the stabilizer at each lattice point. The
logical Weyl coefficients below include these phases.

An integer change of basis puts $A_\Lambda$ into the canonical form
$\diag(d_1,\ldots,d_N)\otimes\omega$, with positive integers $d_j$
(Lemmas B1 and B2 of Ref.~\cite{zheng2025}). In that basis set
$M_{\rm sq}\mathrel{:=}\diag(\sqrt{d_1},\ldots,\sqrt{d_N})\otimes I_2$.
Writing $M_\Lambda=M_{\rm sq}S^T$ gives $S^T\Omega S=\Omega$.
If $\hat U_S^\dagger\hat x\hat U_S=S\hat x$, then $\hat U_S\hat T(u)\hat
U_S^\dagger=\hat T(Su)$. Thus $\hat U_S$ maps the square code to the code for
$\Lambda$, up to a displacement that sets the stabilizer eigenvalues. Such a displacement accounts for phases introduced by
an integer change of generators and does not change the logical dimension.
Each square factor has $d_j$ logical states, so
\begin{equation}
 \dL=\prod_jd_j=\abs{\det M_\Lambda}=\operatorname{covol}\Lambda,\qquad
 \abs{\Lambda^\perp/\Lambda}=\dL^2.
 \label{eq:latticedimension}
\end{equation}
The covolume is the volume of a fundamental cell, here $\abs{\det M_\Lambda}$.
The second identity follows also from
$\operatorname{covol}\Lambda^\perp=(\operatorname{covol}\Lambda)^{-1}$.
A self-dual lattice has covolume one.

For a dimensionless lattice coordinate $x\in\R^{2N}$, define the physical
displacement amplitude
\begin{equation}
 \xi(x)\mathrel{:=}\sqrt{2\pi}\,Cx.
 \label{eq:latticecoordinates}
\end{equation}
Its components are $\xi_j(x)=\sqrt\pi\,(x_{2j-1}+ix_{2j})$.
Thus the displacement associated with $x$ is
$\hat T(\sqrt{2\pi}\,x)=\hat D(\xi(x))$ and
$\norm{\xi(x)}^2=\pi\norm{x}^2$.

\subsection{Structure of results}
For beam splitters and two-mode squeezers, the coding theorem requires
only finite environmental entropy. Section~\ref{sec:generalinteractions}
extends the result to Gaussian-dilatable channels with finitely many
environmental modes of finite total mean energy.

Section~\ref{sec:channels} specifies the dilations.
Section~\ref{sec:recovery} bounds the near-optimal infidelity by a quadratic
proxy uniformly in the logical dimension. Sections~\ref{sec:regulator}
and~\ref{sec:qec} construct finite-energy codes and derive the limiting proxy.
Section~\ref{sec:proof} combines lattice averaging with an approximation
of the environment to prove the coding theorem.

\section[Noise channels and their dilations]{Noise channels and their dilations}\label{sec:channels}

\begin{definition}[Gaussian-dilatable channel~\cite{sabapathy2017photonadded,lami2018linear}]
\label{def:gaussiandilatable}
A channel is Gaussian-dilatable if it admits a representation
\begin{equation}
 \Chan(\rho):=\Tr_F\!\left[\hat U(\rho\otimes\rhoE)\hat U^\dagger\right],
 \label{eq:gaussiandilatable}
\end{equation}
where $\hat U:aE\to bF$ is a Gaussian unitary and $\rhoE$ is a state
on finitely many environmental modes.
\end{definition}
Figure~1 of the main text illustrates this dilation.
Here $a,b$ label the signal input and retained output, while $E,F$
label the environmental input and discarded output modes.
For attenuation and amplification, a signal mode $\hat a$ interacts
with a single environmental mode $\hat e$ in state $\rhoE$.
Thermal loss corresponds to a beam splitter with
$\rhoE=\rho_{\rm th}(\bar n)$ [Eq.~\eqref{eq:thermalsignal}].
We order the input factors as $\mathcal H_a\otimes\mathcal H_E$ and the output
factors as $\mathcal H_b\otimes\mathcal H_f$, so
$\hat U:\mathcal H_a\otimes\mathcal H_E\to\mathcal H_b\otimes\mathcal H_f$.
The identity on a factor $X$ is $I_X$.
For an input state $\rho$, the resulting channel is
\begin{equation}
\Chan_{\rhoE}(\rho)\mathrel{:=}\Tr_f\!\left[\hat U(\rho\otimes\rhoE)\hat U^\dagger\right],
 \qquad
 \rhoE=\Tr_R\ket{\psi_{ER}}\bra{\psi_{ER}}.
\label{eq:channeldefinition}
\end{equation}
We retain the signal output $b$ and discard mode $f$. For a mixed bath, the
complementary output includes both $f$ and the purifier $R$. The purified dilation
gives
\begin{equation}
\rho_{bfR}\mathrel{:=}(\hat U\otimes I_R)
       (\rho\otimes\ket{\psi_{ER}}\bra{\psi_{ER}})
       (\hat U^\dagger\otimes I_R),\qquad
 \Chan_{\rhoE}^c(\rho)\mathrel{:=}\Tr_b\rho_{bfR}.
\label{eq:purifiedchannel}
\end{equation}
For $N$ independent uses, the proof approximates the bath state $\rhoE^{\otimes N}$
by possibly correlated block states.

\subsection{Attenuation and amplification}
For attenuation, take
$\hat U\mathrel{:=}\exp[\theta(\hat a^\dagger\otimes\hat e-\hat a\otimes\hat e^\dagger)]$
with $\theta\in(0,\pi/2)$, $\cos\theta=\sqrt\eta$, and $0<\eta<1$.
For amplification, take
$\hat U\mathrel{:=}\exp[r(\hat a^\dagger\otimes\hat e^\dagger-\hat a\otimes\hat e)]$
with $r>0$, $\cosh r=\sqrt G$, and $G>1$.
Let $\hat a_b$ and $\hat a_f$ denote the annihilation operators on the two output
modes. In the Heisenberg picture, these operators become
\begin{equation}
 \hat b\mathrel{:=}\hat U^\dagger(\hat a_b\otimes I_f)\hat U,\qquad
 \hat f\mathrel{:=}\hat U^\dagger(I_b\otimes\hat a_f)\hat U.
 \label{eq:outputoperators}
\end{equation}
The operators $\hat b$ and $\hat f$ act on the joint input space,
while $b,f$ label output subsystems. Table~\ref{tab:dilation} gives their
input-output relations and the coefficients $c_1,c_2$.
\begin{table}[htbp]
 \caption{Heisenberg-picture input-output relations and interaction coefficients.}
 \label{tab:dilation}
 \centering\small
 \setlength{\tabcolsep}{3pt}
 \begin{tabular}{l|c|c|c|c|c}
 \toprule
 Interaction & $\hat b$ & $\hat f$ & $c_1$ & $c_2$ & $\chi=c_2/c_1$\\
 \midrule
 Beam splitter
 &$\sqrt\eta\,\hat a\otimes I_E+\sqrt{1-\eta}\,I_a\otimes\hat e$
 &$-\sqrt{1-\eta}\,\hat a\otimes I_E+\sqrt\eta\,I_a\otimes\hat e$
 &$1-\eta$&$\eta$&$\eta/(1-\eta)$\\
 Two-mode squeezing
 &$\sqrt G\,\hat a\otimes I_E+\sqrt{G-1}\,I_a\otimes\hat e^\dagger$
 &$\sqrt{G-1}\,\hat a^\dagger\otimes I_E+\sqrt G\,I_a\otimes\hat e$
 &$G-1$&$G$&$G/(G-1)$\\
 \bottomrule
 \end{tabular}
\end{table}

\begin{samepage}
For both interactions, the displacement of the discarded output takes the same
Heisenberg-picture form,
\begin{equation}
 \hat U^\dagger\bigl(I_b\otimes\hat D_f(\alpha)\bigr)\hat U
 =\hat D_a(g(\alpha))\otimes\hat D_E(\sqrt{c_2}\alpha),\qquad
 g(\alpha)\mathrel{:=}
 \begin{cases}
 -\sqrt{c_1}\alpha,&\text{beam splitter},\\
 -\sqrt{c_1}\alpha^\ast,&\text{two-mode squeezing}.
 \end{cases}
 \label{eq:weylheisenberg}
\end{equation}
\end{samepage}

Here $\hat D_f(\alpha)\mathrel{:=}e^{\alpha\hat a_f^\dagger-\alpha^\ast\hat a_f}$
displaces the discarded mode. The ratio $\chi\mathrel{:=}c_2/c_1$ is the square of
the bath-to-signal displacement amplitude ratio.
Define the environmental displacement coordinate
\begin{equation}
\beta(x)\mathrel{:=}
 \begin{cases}-\sqrt\chi\,\xi(x),&\text{beam splitter},\\
 -\sqrt\chi\,\xi(x)^\ast,&\text{two-mode squeezing}.\end{cases}
\label{eq:coordinates}
\end{equation}
The Jacobian is $d^{2N}\beta=\pi^N\chi^N\,d^{2N}x$.
Attenuation and amplification differ by complex conjugation in this coordinate.

\subsection{Vacuum, thermal, and non-Gaussian baths}
A vacuum bath gives pure loss or quantum-limited amplification.
With $\gamma\mathrel{:=}1-\eta$, the Kraus operators in Eqs.~(D1) and (D11)
of Ref.~\cite{zheng2025} take the equivalent form
\begin{equation}
\hat E_\ell\mathrel{:=}
 \sqrt{\frac{(1-\eta)^\ell}{\ell!}}\,
       \eta^{\hat n/2}\hat a^\ell,\qquad
 \hat A_\ell\mathrel{:=}
 \sqrt{\frac{(G-1)^\ell}{G\,\ell!}}\,
       G^{-\hat n/2}(\hat a^\dagger)^\ell,
 \qquad \hat n\mathrel{:=}\hat a^\dagger\hat a .
\label{eq:vacuumkraus}
\end{equation}
Their actions on Fock states are
\begin{equation*}
\begin{aligned}
 \hat E_\ell\ket n
 &=\sqrt{\binom n\ell}(1-\eta)^{\ell/2}\eta^{(n-\ell)/2}\ket{n-\ell},
 &&n\geq\ell,\\
 \hat A_\ell\ket n
 &=\sqrt{\binom{n+\ell}\ell}(G-1)^{\ell/2}G^{-(n+\ell+1)/2}\ket{n+\ell},
 &&n\geq0.
 \end{aligned}
\end{equation*}
The binomial and negative-binomial sums give
$\sum_\ell\hat E_\ell^\dagger\hat E_\ell
=\sum_\ell\hat A_\ell^\dagger\hat A_\ell=I$.

A thermal state of mean occupation $\nu\geq0$ is
\begin{equation}
 \rho_{\rm th}(\nu):=
 \sum_{m=0}^\infty\frac{\nu^m}{(1+\nu)^{m+1}}\ket m\bra m.
 \label{eq:thermalsignal}
\end{equation}
The bath $\rhoE=\rho_{\rm th}(\bar n)$ gives thermal attenuation or
amplification. With the same interaction, a non-Gaussian bath generally produces a non-Gaussian
channel.
Section~\ref{sec:canonical} covers additive Gaussian displacement noise and the
other canonical forms.

\section[The near-optimal fidelity]{The near-optimal fidelity}\label{sec:recovery}

The transpose (Petz) recovery attains near-optimal entanglement
fidelity~\cite{barnumknill2002}. Lemma~\ref{lem:linear} bounds its
infidelity in terms of the weighted deviation of the quantum error
correction (QEC) matrix from the Knill--Laflamme form.

Let $\hat V:\C^{\dL}\to\mathcal H_a$ be an isometric encoding,
$\mathcal E(\rho)\mathrel{:=}\hat V\rho\hat V^\dagger$, and let $\Chan$ be a trace-preserving channel with
Kraus operators $\{\hat K_a\}$. Define the QEC matrix $M$ and the logical partial trace by
\begin{equation}
 M_{\mu a,\nu b}\mathrel{:=}\bra\mu\hat V^\dagger \hat K_a^\dagger \hat K_b\hat V\ket\nu,\qquad
 (\Tr_LB)_{ab}\mathrel{:=}\sum_{\mu=1}^{\dL}B_{\mu a,\mu b}.
 \label{eq:qecdefinition}
\end{equation}
For a logical channel $\mathcal Q$, the entanglement fidelity is
\begin{equation}
F(\mathcal Q)\mathrel{:=}\bra\varphi
  (\mathcal Q\otimes\id_{L'})(\ket\varphi\bra\varphi)\ket\varphi,\qquad
 \ket\varphi\mathrel{:=}\frac1{\sqrt{\dL}}\sum_{\mu=1}^{\dL}\ket\mu_L\otimes\ket\mu_{L'}.
\label{eq:fidelitydefinition}
\end{equation}
Here $L'$ is a logical reference.
Write $F^{\rm opt}:=\sup_{\Rec}F(\Rec\circ\Chan\circ\mathcal E)$,
where the supremum is over trace-preserving recoveries.

\begin{proposition}[Near-optimal fidelity, Theorem~1 of Ref.~\cite{zheng2024}]\label{prop:petz}
For an isometric encoding and a trace-preserving channel with
QEC matrix $M$, the Petz recovery attains
\begin{equation}
 \Fp\mathrel{:=}\frac1{\dL^2}\norm{\Tr_L\sqrt M}_F^2,
 \label{eq:FP}
\end{equation}
with
\begin{equation}
 \tfrac12(1-\Fp)\leq1-F^{\rm opt}\leq1-\Fp .
 \label{eq:nearoptimalbounds}
\end{equation}
\end{proposition}

Let $D$ be a positive trace-class operator on the complementary space. We call $D$
the \emph{complementary reference}, or simply the reference. For $K$ Kraus operators and logical dimension
$d_L$, $M$ is a $(d_LK)\times(d_LK)$ matrix and $D$ is a
$K\times K$ matrix. Choose $U$ so that $D_U:=UDU^\dagger=\sum_a d_a\ket a\bra a$ is diagonal on the
support of $D$, with $d_a>0$. Set $M_U:=(I_L\otimes U)M(I_L\otimes U^\dagger)$.

\begin{definition}[Infidelity proxy and admissibility]\label{def:eps}
For the reference above, the infidelity proxy is

\begin{equation}
\tilde\epsilon_D(M)\mathrel{:=}\frac1{\dL}\sum_{\mu,\nu,a,b}
 \frac{\abs{(M_U-I_L\otimes D_U)_{\mu a,\nu b}}^2}
 {(\sqrt{d_a}+\sqrt{d_b})^2}.
\label{eq:eps}
\end{equation}
The reference is admissible for $M$ when

\begin{equation}
\supp M\subseteq\C^{\dL}\otimes\supp D,\qquad
 \tilde\epsilon_D(M)<\infty.
\label{eq:admissible}
\end{equation}
\end{definition}

An admissible reference need not have unit trace. The \emph{marginal reference} is
\begin{equation}
D_{\rm marg}\mathrel{:=}\frac{\Tr_LM}{\dL}.
\label{eq:Dphys}
\end{equation}
For this choice, Eq.~\eqref{eq:eps} measures deviations from
$M=I_L\otimes D_{\rm marg}$. We use the convention
$[\Chan^c_{\hat V}(\ket\mu\bra\nu)]_{ab}=\bra\nu\hat V^\dagger
\hat K_b^\dagger\hat K_a\hat V\ket\mu$ for the encoded complementary channel.
Its normalized Choi state, with the logical reference first, is
$J^c:=d_L^{-1}\sum_{\mu,\nu}(\ket\mu\bra\nu)_{L'}\otimes\Chan^c_{\hat V}(\ket\mu\bra\nu)$.
Thus $M/d_L=(J^c)^T$ and $D_{\rm marg}=(\Tr_{L'}J^c)^T
=[\Chan^c(\hat V I_L\hat V^\dagger/d_L)]^T$.

For this reference, Lemma E2 of Ref.~\cite{zheng2025}, restating
Corollary 1 of Ref.~\cite{zheng2024}, gives

\begin{equation}
1-\Fp=\tilde\epsilon_{D_{\rm marg}}+\mathcal{O}(\tilde\epsilon_{D_{\rm marg}}^{3/2}).
\label{eq:perturbative}
\end{equation}
This expansion holds near exact correctability at fixed finite dimension
and fixed reference support. Other references can simplify the calculation.
Earlier results show that $\tilde\epsilon_D(M)\to0$ and $\Tr D\to1$
imply $\Fp\to1$ (Corollary~3 in the Supplemental Material of Ref.~\cite{zheng2024},
Lemma~E3 and Corollary~E1 of Ref.~\cite{zheng2025}).
Our bound holds for every admissible reference at any logical dimension~\cite{zheng2026thesis}.

\begin{lemma}[Infidelity bound for an arbitrary admissible reference]\label{lem:linear}

Let $M$ be the QEC matrix of an isometric encoding and a trace-preserving
channel. For every admissible reference $D$ from
Definition~\ref{def:eps}, the near-optimal \emph{infidelity} satisfies

\begin{equation}
1-\Fp\leq 4\,\tilde\epsilon_D(M).
\label{eq:linear}
\end{equation}
\end{lemma}

\begin{proof}
We bound the distance between $\sqrt M$ and $I_L\otimes\sqrt D$ using
Lemma~\ref{lem:rootcomparison}, then relate this distance to the near-optimal
infidelity by orthogonal projection.

Lemma~\ref{lem:rootcomparison} gives

\begin{equation}
\frac1{\dL}\norm{\sqrt M-I_L\otimes\sqrt D}_F^2
 \leq4\tilde\epsilon_D(M).
\label{eq:qecrootbound}
\end{equation}
Let $\Pi(Z):=(I_L/\dL)\otimes\Tr_LZ$ be the Hilbert--Schmidt
orthogonal projection onto operators proportional to the logical
identity. Equation~\eqref{eq:FP} gives
$\norm{\Pi\sqrt M}_F^2=\dL\Fp$, while $\Tr M=\dL$.
Since $I_L\otimes\sqrt D$ lies in the range of $\Pi$, orthogonality
and the bound above give

\begin{equation}
\begin{aligned}
 1-\Fp
 &=\frac1{\dL}\norm{(I-\Pi)\sqrt M}_F^2\\
 &\leq\frac1{\dL}\norm{\sqrt M-I_L\otimes\sqrt D}_F^2
 \leq4\tilde\epsilon_D(M).
\end{aligned}
\end{equation}
\end{proof}

Up to transposition, a normalized $D$ represents a joint state of the
discarded output and the purifier independent of the logical input.
When $M=I_L\otimes D$, the complementary channel reveals no logical
information and exact correction is possible. The factor of four in
Lemma~\ref{lem:linear} is independent of the dimension and spectrum
of $D$, so the bound applies in the coding limit.

\begin{table}[htbp]
\caption{Reference operators for the local expansion, closed-form
thermal-loss proxy, and coding bound.}\label{tab:references}
\centering\small
\newcommand{\refcell}[2]{\parbox[t]{#1\textwidth}{\raggedright\strut #2\strut}}
\begin{tabular}{lll}
\toprule
\refcell{.14}{Symbol} & \refcell{.36}{Definition} & \refcell{.41}{Role} \\
\midrule
\refcell{.14}{$D_{\rm marg}$} & \refcell{.36}{$\Tr_LM/\dL$ for the maximally mixed logical input.} &
\refcell{.41}{Gives the leading term in Eq.~\eqref{eq:perturbative}
(Lemma~E2 of Ref.~\cite{zheng2025}) and the proxy used in Fig.~\ref{fig:finite}.} \\
\refcell{.14}{$D_0$} & \refcell{.36}{$[\Chan^c(\rho_{\rm th}(\nD))]^T$, the transposed complementary output for a thermal state.} &
\refcell{.41}{The zero-displacement term of the raw QEC matrix gives the closed-form thermal-loss proxy in Sec.~\ref{sec:closedform}.} \\
\refcell{.14}{$D_{\rm p}$} & \refcell{.36}{$\rho_{\rm th}(\tilde n_\Delta)^{\otimes N}\otimes\diag(\lambda_r)$, with
$\tilde n_\Delta$ specified in Eq.~\eqref{eq:parameters}.} & \refcell{.41}{Has full support on the retained complementary space in the coding proof (Sec.~\ref{sec:rateproof}).} \\
\bottomrule
\end{tabular}
\end{table}

For the reference $D_0$ in Table~\ref{tab:references}, the thermal state
at the channel input has mean occupation $\nD$.
For a vacuum bath, $D_0$ is thermal with mean $(1-\eta)\nD$ for loss
or $(G-1)(\nD+1)$ for amplification.

Each thermal factor in $D_{\rm p}$ [Eq.~\eqref{eq:DP}] acts on a single discarded
mode and has unit trace and mean occupation $\tilde n_\Delta$
[Eq.~\eqref{eq:parameters}]. The factor $\diag(\lambda_r)$ acts on the
purification-label space and depends only on the environmental spectrum.

\section{Finite-energy GKP codes}\label{sec:regulator}

Following Appendices C and F of Ref.~\cite{zheng2025}, define the
individually normalized finite-energy codewords by
\begin{equation}
\ket\mu_\Delta:=N_{\Delta,\mu}
 e^{-\Delta^2\hat n_{\rm tot}}\ket\mu_0,
 \qquad \hat n_{\rm tot}:=\sum_{j=1}^N\hat n_j,\quad\Delta>0.
\end{equation}
Here $\{\ket\mu_L\}$ is an orthonormal logical basis and
$e^{-\Delta^2\hat n_{\rm tot}}$ is the finite-energy envelope operator.
For the overlap expansion, we use the raw encoding operator $\hat
C_\Delta\ket\mu_L:=\mathcal N_\Delta e^{-\Delta^2\hat n_{\rm tot}}\ket\mu_0$.
The common positive factor $\mathcal N_\Delta$ fixes the $x=0$
term of the lattice expansion of
$\hat G_\Delta:=\hat C_\Delta^\dagger\hat C_\Delta$ to $I_L$.
Nonzero lattice vectors contribute to both norms and off-diagonal overlaps.
The factors $N_{\Delta,\mu}=\mathcal N_\Delta/\sqrt{(\hat G_\Delta)_{\mu\mu}}$
normalize the individual codewords, which can still overlap.

For each fixed $x\in\Lambda^\perp$,
define the logical matrix $\hat W_x$ by
\[
(\hat W_x)_{\mu\nu}
 :=\lim_{\Delta\to0}{}_\Delta\!\bra\mu
 \hat D(\xi(x))\ket\nu_\Delta.
\]
Here $\mu,\nu$ label logical states and $\xi(x)$ is defined in
Eq.~\eqref{eq:latticecoordinates}. The logical Weyl matrices obey
\begin{equation}
 \hat W_0=I_L,\qquad \hat W_{-x}=\hat W_x^\dagger,\qquad \norm{\hat W_x}_{F}^2=\dL .
 \label{eq:Wprop}
\end{equation}
The code energy parameter is

\begin{equation}
\nD:=(e^{2\Delta^2}-1)^{-1}.
\label{eq:envelopeparams}
\end{equation}
At fixed lattice, the exact mean photon number per mode differs from $\nD$ by a
correction that decays exponentially up to a polynomial prefactor.
Equation~\eqref{eq:codeenergy} gives the exact mean in terms of the Gram matrix.

\begin{lemma}[Overlap of displaced GKP states, adapted from Lemma F3, Eq.~(F28) of Ref.~\cite{zheng2025}]\label{lem:overlap}
For $\Delta>0$, the raw encoding operator $\hat C_\Delta$ satisfies

\begin{equation}
\hat C_\Delta^\dagger\hat D(\alpha)\hat C_\Delta
 =\sum_{x\in\Lambda^\perp}\hat W_x
 \exp\!\left[-(\nD+\tfrac12)
                 (\norm{\xi(x)}^2+\norm\alpha^2)
              +2\sqrt{\nD(\nD+1)}\,
                 \operatorname{Re}(\xi(x)^\dagger\alpha)\right].
\label{eq:comb}
\end{equation}

\end{lemma}

We absorb the scalar prefactor of Ref.~\cite{zheng2025} into $\hat C_\Delta$.
Replacing $\hat C_\Delta$ with the encoding isometry in Eq.~\eqref{eq:comb}
requires the Gram correction below on both sides of the overlap.

\begin{proposition}[Gram orthonormalization]\label{prop:isometry}
At a fixed full-rank lattice,

\[
\hat G_\Delta:=\hat C_\Delta^\dagger\hat C_\Delta
 =I_L+\sum_{x\in\Lambda^\perp\setminus\{0\}}\hat W_xe^{-(\nD+1/2)\norm{\xi(x)}^2}
 \longrightarrow I_L\quad(\Delta\to0).
\]
For every $\Delta>0$, $\hat G_\Delta>0$ and
$\hat V_\Delta\mathrel{:=}\hat C_\Delta \hat G_\Delta^{-1/2}$ is a finite-energy isometry.

\end{proposition}

\begin{proof}
Setting $\alpha=0$ in Eq.~\eqref{eq:comb} gives the Gram matrix.
The operators $\hat W_x$ are bounded and the lattice-point count grows
polynomially, so the sum over nonzero vectors vanishes as $\Delta\to0$.
For every $\Delta>0$, the envelope operator maps the ideal combs to
finite-energy Schwartz functions and preserves their linear independence
(Lemma~\ref{lem:heatkernel}). Thus $\hat G_\Delta>0$ and
$\hat V_\Delta^\dagger\hat V_\Delta=I_L$. Gram orthonormalization
preserves the Schwartz property.

\end{proof}

\emph{Mean code energy.}
For a fixed one-mode lattice, the mean photon number averaged over the
Gram-orthonormalized codewords satisfies
\begin{equation}
\bar n_C:=\frac1{d_L}\sum_\mu
\bra\mu_L\hat V_\Delta^\dagger\hat n\hat V_\Delta\ket\mu_L
=\nD+\mathcal O\!\left(\nD^2e^{-c\nD}\right)
\quad(\Delta\to0).
\label{eq:codeenergy}
\end{equation}
Here $c>0$ depends on the lattice. Differentiating Eq.~\eqref{eq:comb} at $\alpha=0$ and taking the logical trace
after Gram orthonormalization gives the exponentially small correction to $\nD$.

\section[Infidelity proxy of GKP codes]{Infidelity proxy of GKP codes}\label{sec:qec}

The finite-energy QEC matrix admits an exact expansion whose zeroth-order
term determines the infinite-energy limit of the proxy. Section~\ref{sec:limit}
expresses this limit as a convergent lattice sum.

\subsection[Ordered QEC expansion]{Ordered QEC expansion}\label{sec:generating}

We expand the Kraus products in displacements and use the GKP overlaps
to group terms by explicit inverse powers of $1+\tilde n_\Delta$.
Here $\tilde n_\Delta$ grows linearly with the code energy parameter $\nD$.

Throughout Sec.~\ref{sec:qec}, fix the number of modes $N$, a
symplectically integral lattice $\Lambda$, and the environmental state

\begin{equation}
 \sigma\mathrel{:=}\sum_{r=1}^K\lambda_r\ket{\phi_r}\bra{\phi_r},\qquad\lambda_r>0,\quad\sum_r\lambda_r=1,
 \label{eq:sigma}
\end{equation}
whose orthonormal eigenvectors lie in a finite $N$-mode Fock
subspace. Each use of the physical channel has a single environmental mode in state $\rho_E$.
The block approximation in Sec.~\ref{sec:typical} allows correlations among the $N$
environmental modes of $\sigma$.
Purification in the eigenbasis of $\sigma$ gives the Kraus operators

\begin{equation}
 \hat K_{\ell r}\mathrel{:=}\sqrt{\lambda_r}\,
 (I_b\otimes{}_f\!\bra\ell)\hat U(I_a\otimes\ket{\phi_r}_E):
 \mathcal H_a\longrightarrow\mathcal H_b .
 \label{eq:krausfactors}
\end{equation}
For $N$ modes, $\hat U$ is the tensor product of the interaction unitaries, with
the signal and environmental factors grouped separately.

We use the interaction coefficients $c_1,c_2$ from
Table~\ref{tab:dilation}. The environmental state has finite Fock
support, so choose $m_*<\infty$ with
$\boldsymbol m\in\mathcal I:=\{0,\ldots,m_*\}^N$ for every retained
Fock component. For a multi-index $\boldsymbol i$, its $1$-norm is
$|\boldsymbol i|_1:=\sum_j i_j$. Define

\begin{equation}
\tilde n_\Delta:=c_1\nD+\frac{c_1+c_2-1}{2}.
\label{eq:parameters}
\end{equation}
The interaction coefficients give the exact identities

\begin{equation}
\tilde n_\Delta=
 \begin{cases}
  (1-\eta)\nD,&\text{beam splitter},\\
  (G-1)(\nD+1),&\text{two-mode squeezing}.
 \end{cases}
\label{eq:interactionenergy}
\end{equation}
For a vacuum environment and a thermal state $\rho_{\rm th}(\nD)$ at
the input, $\tilde n_\Delta$ is the mean occupation of the discarded
output. The amplifier adds $G-1$ photons even for a vacuum input.
Define $t:=\tilde n_\Delta/(1+\tilde n_\Delta)$.
At fixed interaction, $\Delta\to0$ gives $\tilde n_\Delta\to\infty$ and $t\to1$.
We write $\hat f_j$ for the local annihilation operator on output mode
$j$, and $\hat{\boldsymbol f}^{\boldsymbol i}:=\prod_j\hat f_j^{i_j}$.

For the raw encoding $\hat C_\Delta$ and environmental state $\sigma$,
write $M_\Delta$ for the QEC matrix with entries
$\langle\mu_L|\hat C_\Delta^\dagger \hat K_{\ell r}^\dagger
 \hat K_{ks}\hat C_\Delta|\nu_L\rangle$.
The isometry $\hat V_\Delta=\hat C_\Delta\hat G_\Delta^{-1/2}$ accounts for the
finite-energy overlaps. The same Gram correction acts on both logical indices of
the QEC matrix (Remark~\ref{rem:gram}).

\begin{lemma}[Ordered expansion of the QEC matrix]\label{lem:qecexpansion}
Under the preceding setup, $M_\Delta$ has the exact decomposition

\begin{equation}
M_\Delta
 =\sum_{x\in\Lambda^\perp}\hat W_x\otimes
 \sum_{r,s=1}^K M_x^{rs}\otimes\ket r\bra s,
\label{eq:qecexpansion}
\end{equation}
where the tensor factors are the logical space, the $N$ output
environmental modes, and the $K$-dimensional purification-label space.
 Define $\hat R_x:=\bigotimes_{j=1}^N\hat R_{x,j}$ by

\begin{equation}
\hat R_{x,j}:=(1-t)
 \exp\!\left[\frac{\sqrt{c_1\nD(\nD+1)}}{{(1+\tilde n_\Delta)}\sqrt\chi}
                  \beta_j(x)^*\hat f_j^\dagger\right]
 t^{\hat f_j^\dagger\hat f_j}
 \exp\!\left[-\frac{\sqrt{c_1\nD(\nD+1)}}{{(1+\tilde n_\Delta)}\sqrt\chi}
                  \beta_j(x)\hat f_j\right].
\label{eq:R}
\end{equation}
Lemma~\ref{lem:normalordering} represents the ordered operator with the same
displacement on both sides. Each complementary block is

\begin{equation}
\begin{aligned}
 M_x^{rs}
 &=\sqrt{\lambda_r\lambda_s}\,e^{\left(\frac{c_1\nD(\nD+1)}{1+\tilde n_\Delta}-\nD-\frac12\right)\|\beta(x)/\sqrt\chi\|^2}
 \Bigl[d_{rs,\Delta}(x)\hat R_x\\
 &\qquad+
 \sum_{\substack{\boldsymbol i,\boldsymbol j\in\mathcal I\\
 |\boldsymbol i|_1+|\boldsymbol j|_1>0}}
 \left(\frac{\sqrt{c_2}}{1+\tilde n_\Delta}\right)^{|\boldsymbol i|_1+|\boldsymbol j|_1}
 d_{rs\boldsymbol i\boldsymbol j,\Delta}(x)
 (\hat{\boldsymbol f}^\dagger)^{\boldsymbol i}
 \hat R_x\hat{\boldsymbol f}^{\boldsymbol j}\Bigr].
 \end{aligned}
\label{eq:orderedexpansion}
\end{equation}
Complex Hermite polynomials give the coefficients $d_{rs\boldsymbol i\boldsymbol
j,\Delta}(x)$. Each higher-order correction contains an explicit factor $(1+\tilde
n_\Delta)^{-|\boldsymbol i|_1-|\boldsymbol j|_1}$.
Lemma~\ref{lem:higherorderbounds} separately bounds these corrections in the
weighted norm.
The zeroth-order coefficient is

\begin{equation}
\begin{aligned}
 d_{rs,\Delta}(x)
 &=\exp\!\left[\frac{c_1^2\nD(\nD+1)}{2{(1+\tilde n_\Delta)}({(1+\tilde n_\Delta)}-c_2)}\norm{\beta(x)}^2\right]\\
 &\quad\times\bra{\phi_r}(1-c_2/{(1+\tilde n_\Delta)})^{\hat n_{\rm tot}/2}\\
 &\quad\times
 \hat D\!\left(\frac{c_1\sqrt{\nD(\nD+1)}}{\sqrt{{(1+\tilde n_\Delta)}({(1+\tilde n_\Delta)}-c_2)}}\beta(x)\right)
 (1-c_2/{(1+\tilde n_\Delta)})^{\hat n_{\rm tot}/2}\ket{\phi_s}.
 \end{aligned}
\label{eq:finiteleading}
\end{equation}
For each fixed $x$, its large-energy expansion is

\begin{equation}
\begin{aligned}
 d_{rs,\Delta}(x)&=d_{rs,\infty}(x)+\mathcal O(\tilde n_\Delta^{-1}),\\
 d_{rs,\infty}(x)&:=e^{\norm{\beta(x)}^2/2}
 \bra{\phi_r}\hat D(\beta(x))\ket{\phi_s}.
 \end{aligned}
\label{eq:leadinglimit}
\end{equation}
\end{lemma}

Both the coefficients and $\hat R_x$ retain their finite-energy dependence.
Section~\ref{sec:higherorders} bounds the higher-order corrections in the
weighted norm.

\begin{proof}
We derive a Gaussian generating function for each lattice contribution, extract its
coefficients, and identify the zeroth-order term for arbitrary environmental
eigenvectors.

\emph{Displacement representation and generating function.}
Expanding the Kraus products in the displacement-operator basis gives

\begin{equation}
\hat K_{\ell r}^\dagger \hat K_{ks}=\sqrt{\lambda_r\lambda_s}
 \int\frac{d^{2N}\alpha}{\pi^N}\bra k\hat D_f(-\alpha)\ket\ell
 \bra{\phi_r}\hat D_E(\sqrt{c_2}\alpha)\ket{\phi_s}
 \hat D_a(g(\alpha)).
\label{eq:krausweyl}
\end{equation}
Here $g$ is defined in Eq.~\eqref{eq:weylheisenberg}.
Substituting Eq.~\eqref{eq:comb} gives a sum over the dual lattice. For one mode
with environmental Fock states $\ket m,\ket n$, the scalar coefficient is

\begin{equation}
\begin{aligned}
 \mathcal B_x(\ell,m;k,n)
 &:=
 \int\frac{d^2\alpha}{\pi}\,
 \bra k\hat D(-\alpha)\ket\ell
 \bra m\hat D(\sqrt{c_2}\alpha)\ket n\\
 &\quad{}\times
 \exp\!\left[-(\nD+\tfrac12)(c_1|\alpha|^2+|\beta(x)/\sqrt\chi|^2)
       \right.\\
 &\qquad\left.{}+\frac{\sqrt{c_1\nD(\nD+1)}}{\sqrt\chi}
 (\alpha\beta(x)^*+\alpha^*\beta(x))\right].
 \end{aligned}
\label{eq:barecontribution}
\end{equation}
This coefficient excludes $\hat W_x$ and $\sqrt{\lambda_r\lambda_s}$.
Write $\phi_{r,\boldsymbol m}:=\langle\boldsymbol m|\phi_r\rangle$. For mode $j$,
define $\mathcal B_{x,j}$ by replacing $\beta(x)$ with $\beta_j(x)$ in the one-mode
expression. The multimode complementary
block is

\begin{equation}
(M_x^{rs})_{\boldsymbol\ell,\boldsymbol k}
 :=\sqrt{\lambda_r\lambda_s}
 \sum_{\boldsymbol m,\boldsymbol n\in\mathcal I}
 \phi_{r,\boldsymbol m}^{\ast}\phi_{s,\boldsymbol n}
 \prod_{j=1}^N
 \mathcal B_{x,j}(\ell_j,m_j;k_j,n_j).
\label{eq:recordblock}
\end{equation}
This proves Eq.~\eqref{eq:qecexpansion}.
To evaluate the coefficients, introduce independent formal variables
$v,y,z,w$ and the exponential generating function

\[
\mathcal G_x(v,y,z,w):=
 \sum_{\ell,m,k,n\geq0}
 \frac{\mathcal B_x(\ell,m;k,n)}
 {\sqrt{\ell!m!k!n!}}\,v^\ell y^n z^k w^m.
\]
The formal variables $y,w$ label the environment ket and bra.
The Fock generating functions of the two displacement matrix elements are
$\exp[vz-|\alpha|^2/2+\alpha^\ast v-\alpha z]$ and
$\exp[yw-c_2|\alpha|^2/2+\sqrt{c_2}(\alpha w-\alpha^\ast y)]$.
Gaussian integration gives

\begin{equation}
\begin{aligned}
 \mathcal G_x
 &={(1+\tilde n_\Delta)}^{-1}\exp\!\left[\left(
 \frac{c_1\nD(\nD+1)}{1+\tilde n_\Delta}-\nD-\frac12\right)
 \frac{|\beta(x)|^2}{\chi}\right]\\
 &\quad\times\exp\!\left[tvz+(1-c_2/{(1+\tilde n_\Delta)})yw
 +\frac{\sqrt{c_2}}{1+\tilde n_\Delta}(vw+yz)\right]\\
 &\quad\times\exp\!\left[
 \frac{\sqrt{c_1\nD(\nD+1)}}{{(1+\tilde n_\Delta)}\sqrt\chi}
 \bigl(\beta(x)^*(v-\sqrt{c_2}y)
       -\beta(x)(z-\sqrt{c_2}w)\bigr)\right].
 \end{aligned}
\label{eq:GF}
\end{equation}

\emph{Coefficient extraction.}
First consider a single mode with environmental eigenvectors $\phi_r=\ket r$ and
$\phi_s=\ket s$. The factor
${(1+\tilde n_\Delta)}^{-1}\exp[tvz+\frac{\sqrt{c_1\nD(\nD+1)}}{{(1+\tilde n_\Delta)}\sqrt\chi}
(\beta(x)^*v-\beta(x)z)]$
generates the matrix entries of $\hat R_x$.
The remaining coupling factor expands as

\[
e^{\frac{\sqrt{c_2}}{1+\tilde n_\Delta}(vw+yz)}
 =\sum_{i,j\geq0}\frac{\left(\frac{\sqrt{c_2}}{1+\tilde n_\Delta}\right)^{i+j}v^iw^iy^jz^j}{i!j!}.
\]
Only $i\leq r$ and $j\leq s$ contribute to the coefficient of $y^sw^r$. The factor
$w^iy^j$ requires a term $w^{r-i}y^{s-j}$ from the remaining exponential, which
contains only nonnegative powers.

Define the scaled complex Hermite coefficients by

\[
h_{ab}(x):=[y^aw^b]\,
 \exp\!\left[(1-c_2/{(1+\tilde n_\Delta)})yw+
 \frac{c_1\sqrt{\nD(\nD+1)}}{1+\tilde n_\Delta}(-\beta(x)^*y+\beta(x)w)\right],
\]
where $[y^aw^b]$ extracts the coefficient of $y^aw^b$ for nonnegative integers
$a,b$. We set $h_{ab}:=0$ if either index is negative. Expansion gives

\begin{equation}
\begin{aligned}
 h_{ab}(x)
 &=\sum_{h=0}^{\min(a,b)}
 \Biggl\{
 \frac{(1-c_2/{(1+\tilde n_\Delta)})^h}{h!(a-h)!(b-h)!}\\
 &\quad\times
 \left(-\frac{c_1\sqrt{\nD(\nD+1)}\beta(x)^*}{1+\tilde n_\Delta}\right)^{a-h}
 \left(\frac{c_1\sqrt{\nD(\nD+1)}\beta(x)}{1+\tilde n_\Delta}\right)^{b-h}\Biggr\}\\
 &=\frac{(1-c_2/{(1+\tilde n_\Delta)})^{(a+b)/2}}{\sqrt{a!b!}}\,
 e^{\frac{c_1^2\nD(\nD+1)|\beta(x)|^2}{2{(1+\tilde n_\Delta)}({(1+\tilde n_\Delta)}-c_2)}}
 \bra b\hat D\!\left(
 \frac{c_1\sqrt{\nD(\nD+1)}}{\sqrt{{(1+\tilde n_\Delta)}({(1+\tilde n_\Delta)}-c_2)}}\beta(x)\right)\ket a .
 \end{aligned}
\label{eq:Hclosed}
\end{equation}
The second equality is the Hermite coefficient identity in
Lemma~\ref{lem:hermitecoefficients}. Multiplication of the outcome
generating function by $v^iz^j$ corresponds to
$(\hat f^\dagger)^i\hat R_x\hat f^j$.
Hence the one-mode coefficients are

\begin{equation}
d_{rsij,\Delta}(x)
 =\frac{\sqrt{r!s!}}{i!j!}h_{s-j,r-i}(x),
 \qquad 0\leq i\leq r,\quad 0\leq j\leq s.
\label{eq:expansioncoefficients}
\end{equation}
Let $h^{(k)}_{ab}(x)$ be the one-mode coefficient evaluated at
$\beta_k(x)$. Taking tensor products over modes and contracting with the finite Fock expansions
gives

\begin{equation}
d_{rs\boldsymbol i\boldsymbol j,\Delta}(x)
 =\sum_{\boldsymbol m,\boldsymbol n\in\mathcal I}
 \phi_{r,\boldsymbol m}^{\ast}\phi_{s,\boldsymbol n}
 \prod_{k=1}^N
 \frac{\sqrt{m_k!n_k!}}{i_k!j_k!}
 h^{(k)}_{n_k-j_k,m_k-i_k}(x).
\label{eq:multimodecoefficients}
\end{equation}
Separating $d_{rs,\Delta}:=d_{rs\boldsymbol0\boldsymbol0,\Delta}$ gives
Eq.~\eqref{eq:orderedexpansion}.

\emph{Zeroth-order coefficient and its limit.}
Setting $i=j=0$ in Eq.~\eqref{eq:Hclosed} and contracting the
finite Fock expansions gives Eq.~\eqref{eq:finiteleading}.
At fixed interaction, Eq.~\eqref{eq:parameters} gives

\begin{equation}
\frac{c_1\nD(\nD+1)}{{(1+\tilde n_\Delta)}^2}\to\frac1{c_1},\qquad
 \frac{c_1\nD(\nD+1)}{1+\tilde n_\Delta}-\nD-\frac12
 =-\frac{(c_2+1)\nD+(c_1+c_2+1)/2}{2{(1+\tilde n_\Delta)}}
 \to-\frac{c_2+1}{2c_1}.
\label{eq:limits}
\end{equation}
In Eq.~\eqref{eq:finiteleading}, the Gaussian factor in each Fock matrix element
cancels the exponential prefactor. The remaining polynomial has coefficients that
depend smoothly on $(1+\tilde n_\Delta)^{-1}$ near zero. Fixed finite Fock support
then gives an error of $\mathcal O(\tilde n_\Delta^{-1})$ in each coefficient.

\end{proof}

\subsection[Infinite-energy limit]{Infinite-energy limit}\label{sec:limit}

For the recovery estimate, choose the product complementary reference

\begin{equation}
D_{\rm p}:=\rho_{\rm th}(\tilde n_\Delta)^{\otimes N}\otimes\diag(\lambda_r).
\label{eq:DP}
\end{equation}
This reference has unit trace and full support on the complementary space of the
retained purification. Section~\ref{sec:higherorders} shows that its infidelity
proxy is finite for sufficiently small $\Delta$. At the zero lattice vector,
$d_{rs,\Delta}(0)=\langle\phi_r|(1-c_2/{(1+\tilde n_\Delta)})^{\hat n_{\rm tot}}|\phi_s\rangle
\to\delta_{rs}$, so the zero-vector block approaches $D_{\rm p}$.

Define the environmental kernel and its spectral weights by

\begin{equation}
f_\sigma(x):=\sum_{r,s}w_{rs}
 \abs{\bra{\phi_r}\hat D(\beta(x))\ket{\phi_s}}^2,\qquad
 w_{rs}:=\frac{\lambda_r\lambda_s}{(\sqrt{\lambda_r}+\sqrt{\lambda_s})^2}.
\label{eq:environmentkernel}
\end{equation}

\begin{proposition}[Infinite-energy proxy and infidelity bound]\label{prop:limit}
For $\sigma$ as in Eq.~\eqref{eq:sigma}, the isometry of Proposition~\ref{prop:isometry}, and
the reference of Eq.~\eqref{eq:DP}, the infidelity proxy obeys
\begin{equation}
\lim_{\Delta\to0}\tilde\epsilon_{D_{\rm p}}(M_{\hat V_\Delta,\sigma})
 =\sum_{x\in\Lambda^\perp\setminus\{0\}}f_\sigma(x).
\label{eq:fixedlimit}
\end{equation}
\end{proposition}

Together with Lemma~\ref{lem:linear}, this gives
$\limsup_{\Delta\to0}(1-\Fp)\leq4\sum_{x\ne0}f_\sigma(x)$.

\subsubsection[Higher-order suppression]{Higher-order terms}\label{sec:higherorders}

Denote the eigenvalues of the thermal factor in $D_{\rm p}$ by
$q_{\boldsymbol\ell}:=(1-t)^Nt^{|\boldsymbol\ell|_1}$.
Suppressing boldface on the multi-indices, define the weighted norm of
a residual matrix $B$ in the diagonal basis of $D_{\rm p}$ by

\begin{equation}
\norm{B}_{D_{\rm p}}^2:=
 \frac1{\dL}\sum_{\mu,\nu,\ell r,ks}
 \frac{\abs{B_{\mu\ell r,\nu ks}}^2}
 {(\sqrt{q_\ell\lambda_r}+\sqrt{q_k\lambda_s})^2}.
\label{eq:weightednorm}
\end{equation}
Thus $\tilde\epsilon_{D_{\rm p}}(M)=\norm{M-I_L\otimes D_{\rm p}}_{D_{\rm p}}^2$.

\begin{lemma}[Suppression of higher-order terms]\label{lem:higherorderbounds}
Under the fixed setup of Sec.~\ref{sec:qec}, let $B_{>0,\Delta}(x)$ be
the contribution to $M_\Delta$ from the terms in
Eq.~\eqref{eq:orderedexpansion} with
$|\boldsymbol i|_1+|\boldsymbol j|_1>0$, including their scalar,
logical, and purification-label factors. Then

\begin{equation}
\norm{\sum_xB_{>0,\Delta}(x)}_{D_{\rm p}}=\mathcal O(\tilde n_\Delta^{-1/2}).
\label{eq:higherorderbound}
\end{equation}
\end{lemma}

\begin{proof}
We remove the geometric weights from the norm and use geometric moments to bound
the remaining creation and annihilation operators. We then sum the resulting
Gaussian bound over the lattice.
Constants may vary between estimates and depend on the fixed channel, environmental
support, and block length. An integer $i_0\geq0$ bounds the polynomial degree in the displacement.

The arithmetic--geometric mean inequality gives

\begin{equation}
\frac{\lambda_r\lambda_s}
 {(\sqrt{q_\ell\lambda_r}+\sqrt{q_k\lambda_s})^2}
 \leq\frac{\sqrt{\lambda_r\lambda_s}}{4\sqrt{q_\ell q_k}}.
\label{eq:weightbound}
\end{equation}
A Frobenius norm with $\rho_{\rm th}(\tilde n_\Delta)^{-1/4}$ on each side bounds
each block. In one mode,
Lemma~\ref{lem:normalordering} gives

\begin{equation}
\begin{aligned}
 &\rho_{\rm th}(\tilde n_\Delta)^{-1/4}\hat R_x\rho_{\rm th}(\tilde n_\Delta)^{-1/4}\\
 &=\sqrt{1-t}\exp\!\left[
 \frac{c_1\nD(\nD+1)|\beta(x)|^2}{{(1+\tilde n_\Delta)}^2\chi\sqrt t(1+\sqrt t)}\right]\\
 &\quad\times\hat D\!\left(
 \frac{\sqrt{c_1\nD(\nD+1)}\beta(x)^*}{{(1+\tilde n_\Delta)}\sqrt\chi\,t^{1/4}(1+\sqrt t)}\right)
 t^{\hat n/2}
 \hat D\!\left(
 \frac{\sqrt{c_1\nD(\nD+1)}\beta(x)^*}{{(1+\tilde n_\Delta)}\sqrt\chi\,t^{1/4}(1+\sqrt t)}\right).
 \end{aligned}
\label{eq:whitening}
\end{equation}

Commuting the exterior
weights through an order-$(i+j)$ term gives $t^{-(i+j)/4}$.
Removing the displacement unitaries leaves binomials in
the creation and annihilation operators shifted by the displacement
arguments in Eq.~\eqref{eq:whitening}.
Set aside the factor $\left(\frac{\sqrt{c_2}}{1+\tilde
n_\Delta}\right)^{i+j}e^{\left(\frac{c_1\nD(\nD+1)}{1+\tilde
n_\Delta}-\nD-\frac12\right)|\beta(x)/\sqrt\chi|^2}$. With the factor $\sqrt{1-t}$
from Eq.~\eqref{eq:whitening} included, Lemma~\ref{lem:geometricmoments} bounds the
remaining norm by

\begin{equation}
b_*{(1+\tilde n_\Delta)}^{(i+j)/2}(1+|\beta(x)/\sqrt\chi|)^{i_0}
 \exp\!\left[\frac{\frac{c_1\nD(\nD+1)}{{(1+\tilde n_\Delta)}^2}|\beta(x)/\sqrt\chi|^2}{\sqrt t(1+\sqrt t)}\right].
\label{eq:insertionbound}
\end{equation}
The explicit coupling is
$\left(\frac{\sqrt{c_2}}{1+\tilde n_\Delta}\right)^{i+j}=\mathcal{O}({(1+\tilde n_\Delta)}^{-i-j})$, so every positive order is at most
$\mathcal{O}({(1+\tilde n_\Delta)}^{-1/2})$. Combining the two exponentials gives

\begin{equation}
h_{\Delta}:=\left(\frac{c_1\nD(\nD+1)}{1+\tilde n_\Delta}-\nD-\frac12\right)+\frac{\frac{c_1\nD(\nD+1)}{{(1+\tilde n_\Delta)}^2}}{\sqrt t(1+\sqrt t)}
 \longrightarrow-\frac{c_2}{2c_1}<0.
\label{eq:envelope}
\end{equation}
This follows from $\frac{c_1\nD(\nD+1)}{{(1+\tilde n_\Delta)}^2}\to1/c_1$, $t\to1$, and
$\left(\frac{c_1\nD(\nD+1)}{1+\tilde n_\Delta}-\nD-\frac12\right)\to-(c_2+1)/(2c_1)$. Thus $h_{\Delta}\leq-b_*'$ for all sufficiently
large ${(1+\tilde n_\Delta)}$. The Frobenius norm of a tensor product factors over modes. The triangle inequality
extends the bound to the finite contractions in
Eq.~\eqref{eq:multimodecoefficients}. In particular, there are $b_*>0$, $b_*'>0$, and an integer
$i_0\geq0$, independent of ${(1+\tilde n_\Delta)},x$, such that

\begin{equation}
\norm{B_{>0,\Delta}(x)}_{D_{\rm p}}
 \leq b_*{(1+\tilde n_\Delta)}^{-1/2}(1+\norm{\beta(x)/\sqrt\chi})^{i_0}
 e^{-b_*'\norm{\beta(x)/\sqrt\chi}^2}.
\label{eq:higherorderpointwise}
\end{equation}
A polynomial times a decaying Gaussian is summable over any fixed full-rank
lattice, which proves Eq.~\eqref{eq:higherorderbound}. The coefficient errors
$\mathcal{O}({(1+\tilde n_\Delta)}^{-1})$ in Lemma~\ref{lem:qecexpansion}, including the
zero-vector discrepancy from $D_{\rm p}$, satisfy the same Gaussian bound
and vanish in this norm as well.

\end{proof}

\subsubsection[The zeroth-order term]{The zeroth-order limit}\label{sec:contract}\label{sec:pairs}

For fixed spectral labels $r,s$, define the weighted contraction
of the zeroth-order outcome operators by
\begin{equation}
\mathcal K_{\Delta}(x,x'):=
 e^{\left(\frac{c_1\nD(\nD+1)}{1+\tilde n_\Delta}-\nD-\frac12\right)(\norm{\beta(x)/\sqrt\chi}^2+\norm{\beta(x')/\sqrt\chi}^2)}
 \sum_{\ell,k}
 \frac{\lambda_r\lambda_s
 \prod_{j=1}^N(\hat R_{x,j})_{\ell_jk_j}
 \overline{(\hat R_{x',j})_{\ell_jk_j}}}
 {(\sqrt{q_\ell\lambda_r}+\sqrt{q_k\lambda_s})^2}.
\label{eq:pairdefinition}
\end{equation}
The overbar denotes complex conjugation of the Fock-basis matrix
element. Only pairs with $x=x'$ contribute in the limit $\Delta\to0$.

\begin{proposition}[Zeroth-order pair limits]\label{prop:pairlimit}
At fixed $x,x'$ as $\Delta\to0$,
$\mathcal K_{\Delta}(x,x')\to0$ if $x\ne x'$, whereas

\begin{equation}
\mathcal K_{\Delta}(x,x)\,
 \abs{d_{rs,\infty}(x)}^2
 \longrightarrow
 w_{rs}\abs{\bra{\phi_r}\hat D(\beta(x))\ket{\phi_s}}^2.
\label{eq:pairlimit}
\end{equation}
\end{proposition}

\begin{proof}
We sum over occupations using the Hardy--Hille identity and take the limit in the
Fourier representation of the spectral weight under an integrable bound. Gaussian
decay suppresses unequal radii, and oscillatory cancellation suppresses unequal
angles. Equal vectors yield the displacement-overlap kernel. Write $\rho_j:=|\beta_j(x)/\sqrt\chi|$,
$\rho'_j:=|\beta_j(x')/\sqrt\chi|$ and $\theta_j:=\arg\beta_j(x)-\arg\beta_j(x')$ when both
radii are nonzero.

For $j\geq0$ the outcome entries of Eq.~\eqref{eq:R} are

\begin{equation*}
(\hat R_x)_{k+j,k}=(1-t)\sqrt{k!/(k+j)!}\,(\frac{\sqrt{c_1\nD(\nD+1)}}{1+\tilde n_\Delta}\beta(x)^\ast/\sqrt\chi)^jt^kL_k^{(j)}(\frac{c_1\nD(\nD+1)}{{(1+\tilde n_\Delta)}^2}\abs{\beta(x)/\sqrt\chi}^2/t).
\end{equation*}
For $(\hat R_x)_{k,k+j}$, replace $\beta(x)^\ast$ in the power by $-\beta(x)$.
After division by $\sqrt{q_{k+j}q_k}$, Lemma~\ref{lem:hardyhille} gives the sum
over $k$ for each signed difference $j\in\Z$,

\[
e^{-c_1\nD(\nD+1)(\rho^2+\rho'^2)/[{(1+\tilde n_\Delta)}^2(1-t)]}I_{\abs j}(z)e^{-ij\theta},
\]
with
$z\mathrel{:=}2\frac{c_1\nD(\nD+1)}{{(1+\tilde n_\Delta)}^2}\rho\rho'/[\sqrt {t}(1-{t})]$ and $\theta\mathrel{:=}\arg\beta(x)-\arg\beta(x')$.

Use the spectral weight $w_{rs}(\omega)$ defined in
Eq.~\eqref{eq:spectralweight}.
The metric factor in Eq.~\eqref{eq:eps} splits as

\begin{equation}
\frac{\lambda_r\lambda_s}
 {(\sqrt{q_\ell\lambda_r}+\sqrt{q_k\lambda_s})^2}
 =\frac{w_{rs}(\ln(q_\ell/q_k))}{\sqrt{q_\ell q_k}}.
\label{eq:metricsplit}
\end{equation}
The Hardy--Hille sum includes $1/\sqrt{q_\ell q_k}$.
The remaining weight depends on the total occupation difference through
$\omega=(|\ell|_1-|k|_1)\ln t$. At $\omega=0$ it equals $w_{rs}$ in
Proposition~\ref{prop:limit}.

Lemma~\ref{lem:fourierskellam} gives the Fourier representation
of the spectral weight and its contraction with independent Skellam
variables.

Combining Eqs.~\eqref{eq:hardyhille} and \eqref{eq:universal} with
$z_j=2\frac{c_1\nD(\nD+1)}{{(1+\tilde n_\Delta)}^2}\rho_j\rho_j'/[\sqrt {t}(1-{t})]$, the zeroth-order pair contribution, before logical and
polynomial factors, is exactly

\begin{equation}
\begin{aligned}
 \mathcal K_{\Delta}(x,x')&=e^{\varphi_{\Delta}}\,
 \E\Big[w_{rs}\Big(\ln {t}\sum_jJ_j\Big)e^{-i\sum_j\theta_jJ_j}\Big],\\
 \varphi_{\Delta}&\mathrel{:=}\sum_j\left[
 \left(\frac{c_1\nD(\nD+1)}{1+\tilde n_\Delta}-\nD-\frac12
 -\frac{c_1\nD(\nD+1)}{{(1+\tilde n_\Delta)}^2(1-t)}\right)
 (\rho_j^2+\rho_j'^2)+z_j\right].
 \end{aligned}
\label{eq:pair}
\end{equation}
The exponent decomposes as

\begin{equation}
\varphi_{\Delta}=h_{\Delta}(\norm{\beta(x)/\sqrt\chi}^2+\norm{\beta(x')/\sqrt\chi}^2)-\frac{\frac{c_1\nD(\nD+1)}{{(1+\tilde n_\Delta)}^2}}{\sqrt {t}(1-{t})}\sum_j(\rho_j-\rho_j')^2 .
\label{eq:Phidecomp}
\end{equation}

The expectation in Eq.~\eqref{eq:pair} is bounded by $\sqrt{\lambda_r\lambda_s}/4$
(Eq.~\eqref{eq:universal}). If radii differ, the second term of Eq.~\eqref{eq:Phidecomp} tends to
$-\infty$ because $\frac{c_1\nD(\nD+1)}{{(1+\tilde n_\Delta)}^2}/[\sqrt {t}(1-{t})]=\Theta({(1+\tilde n_\Delta)})$, so $\mathcal K_{\Delta}\to0$. If all radii agree but $\beta(x)/\sqrt\chi\neq\beta(x')/\sqrt\chi$, some coordinate
with nonzero radius has $\theta_j\notin2\pi\Z$ and $z_j=\Theta(1+\tilde
n_\Delta)\to\infty$. Since $\tau_j=\ln t\to0$, the exponent in
Eq.~\eqref{eq:universal} tends to $-\infty$ for each fixed $k$. The integrable
bound $\varrho_F$ then gives a vanishing integral by dominated convergence.
Coordinates of zero radius have $z_j=0$ and need no angle.

For $\beta(x)/\sqrt\chi=\beta(x')/\sqrt\chi$ every $\theta_j=0$, and
$\abs{z_j\{\cos(k\ln {t})-1\}}\leq z_jk^2(\ln {t})^2/2=\mathcal{O}({(1+\tilde n_\Delta)}^{-1})$ at each fixed $k$, using
$z_j=\mathcal{O}({(1+\tilde n_\Delta)})$ and $\ln {t}=\mathcal{O}({(1+\tilde n_\Delta)}^{-1})$.
Thus the exponent tends to zero for each fixed $k$. Dominated convergence
then gives $\sqrt{\lambda_r\lambda_s}\int\varrho_Fe^{2ik\nu_{rs}}dk=w_{rs}(0)$ by
Eq.~\eqref{eq:fourierweight}. Meanwhile $\varphi_{\Delta}\to-\chi\norm{\beta(x)/\sqrt\chi}^2$ by Eq.~\eqref{eq:limits},
and $\abs{d_{rs,\infty}}^2=e^{\chi\norm{\beta(x)/\sqrt\chi}^2}\abs{\bra{\phi_r}\hat D(\beta(x))\ket{\phi_s}}^2$
cancels that Gaussian exactly.

A fixed polynomial times
$e^{-b_*'(\norm{\beta(x)/\sqrt\chi}^2+\norm{\beta(x')/\sqrt\chi}^2)}$ bounds each
pair contribution, including its polynomial coefficients. This bound is summable
over $(x,x')$, so dominated convergence allows us to take the limit in
Proposition~\ref{prop:pairlimit} term by term. The
diagonal logical coefficient contributes $\Tr(\hat W_x^\dagger \hat W_x)=\dL$, cancelling the $1/\dL$ in
Eq.~\eqref{eq:eps}, and subtracting $I_L\otimes D_{\rm p}$ removes the zero vector.

\end{proof}

\begin{remark}[Gram correction]\label{rem:gram}
Gram orthonormalization corrects the exponentially small overlaps between
codewords, and the correction vanishes in the same weighted norm.
Let $\hat H_\Delta\mathrel{:=}\hat G_\Delta^{-1/2}$,
$E_C\mathrel{:=}M_\Delta-I_L\otimes D_{\rm p}$ and
$E_{\hat V}\mathrel{:=}M_{\hat V_\Delta}-I_L\otimes D_{\rm p}$. The exact relation is

\begin{equation}
E_{\hat V}=(\hat H_\Delta\otimes I)E_C(\hat H_\Delta\otimes I)
 +(\hat H_\Delta^2-I_L)\otimes D_{\rm p} .
\label{eq:gramresidual}
\end{equation}
The weights in Eq.~\eqref{eq:eps} act on complementary indices and commute with
multiplication on the logical space. The congruence therefore changes the weighted
norm of the first term by a factor tending to one. By
Proposition~\ref{prop:isometry}, the second term has squared weighted norm
$\Tr(D_{\rm p})\norm{\hat H_\Delta^2-I_L}_{F}^2/(4\dL)\to0$. This proves Proposition~\ref{prop:limit} for the physical
isometry.

\end{remark}

\section[Achievable rates]{Achievable rates}\label{sec:proof}

\begin{theorem}[Operational coding bound]\label{thm:rate}
Let $\rhoE$ be any one-mode state with $S(\rhoE)<\infty$ and let $\chi$ be as in
Table~\ref{tab:dilation}. For every rate satisfying

\[
0<R<\mathop{\log}\nolimits \chi-S(\rhoE),
\]
there exist Gram-orthonormalized GKP encoding isometries $\hat
V_N:\C^{d_{L,N}}\to\mathcal H^{\otimes N}$ with finite-energy envelopes and
trace-preserving recoveries $\Rec_N$ such that
\begin{equation}
 \frac{\mathop{\log}\nolimits  d_{L,N}}{N}\to R,\qquad
 F_e\big(\Rec_N\circ\Chan_{\rhoE}^{\otimes N}\circ \mathcal E_N\big)\to1 ,
 \label{eq:operational}
\end{equation}
where $\mathcal E_N(\rho):=\hat V_N\rho\hat V_N^\dagger$.
Hence the achievable rate is at least $\max(\mathop{\log}\nolimits \chi-S(\rhoE),0)$.
\end{theorem}
We approximate the environment (Sec.~\ref{sec:typical}) and choose a lattice of the
required logical dimension (Sec.~\ref{sec:lattices}). Proposition~\ref{prop:limit}
gives a finite-energy code whose fidelity we transfer to the original channel
(Sec.~\ref{sec:rateproof}).

\subsection[Spectral cost and environment approximation]{Spectral cost and environment approximation}\label{sec:typical}

The entropy $S$ controls the integrated kernel when we approximate the $N$-mode
bath in trace norm by a state of finite Fock support.
Here $f_\sigma$ is the kernel in Eq.~\eqref{eq:environmentkernel}.

\begin{proposition}[Entropy-controlled environment approximation]\label{prop:entropyapprox}
Let $\rhoE$ have finite entropy $S:=S(\rhoE)$ in bits. Given $\delta>0$ and
$\varepsilon_N>0$, for all sufficiently large $N$ there exist $N$-mode states
$\sigma_N'$ of finite Fock support and retained probabilities $p_N\to1$ such that
\begin{equation}
 \norm{\sigma_N'-\rhoE^{\otimes N}}_1
 \leq2(1-p_N+\varepsilon_N),
 \label{eq:envdist}
\end{equation}
\begin{equation}
 \int_{\mathbb R^{2N}} f_{\sigma_N'}(x)\,d^{2N}x
 \mathrel{\leq}\frac14 2^{N(S+\delta-\log\chi)}.
 \label{eq:entropyintegral}
\end{equation}
\end{proposition}

\begin{proof}
We integrate the displacement overlaps, restrict the spectrum to a typical set, and
approximate the retained eigenvectors in a finite Fock subspace while preserving
their eigenvalues.
\emph{Integrating the displacement overlaps.}
Using Weyl orthogonality and
$d^{2N}\beta=\pi^N\chi^N\,d^{2N}x$ from
Eq.~\eqref{eq:coordinates}, for any state
$\sigma=\sum_r\lambda_r\ket{\phi_r}\bra{\phi_r}$ we obtain

\begin{equation}
\int f_\sigma(x)\,d^{2N}x
 =\chi^{-N}\sum_{r,s}
 \frac{\lambda_r\lambda_s}{(\sqrt{\lambda_r}+\sqrt{\lambda_s})^2}
 \leq\frac{\chi^{-N}}4\Big(\sum_r\sqrt{\lambda_r}\Big)^2.
\label{eq:spectralintegral}
\end{equation}
Tonelli's theorem allows the exchange of the nonnegative sum and integral even if
both diverge. The kernel is integrable exactly when
$\sum_{r,s}w_{rs}<\infty$.
Lattice averaging enters separately through Eq.~\eqref{eq:siegel}.
Rotating the eigenvectors can change the shape of the kernel while preserving its
integral.

\emph{Typical restriction.}
Write the nonzero eigenvalues of $\rhoE$ as $\lambda_i$.
For a product label $r=(r_1,\ldots,r_N)$, put
$\lambda_r:=\prod_j\lambda_{r_j}$ and let $\ket{\phi_r}$ be the
corresponding product eigenvector of $\rhoE^{\otimes N}$. Define

\begin{equation}
T_N:=\{r:-\log\lambda_r\leq N(S+\delta)\},\quad
 p_N:=\sum_{r\in T_N}\lambda_r,\quad K_N:=|T_N|,\quad
 \sigma_N:=\sum_{r\in T_N}\frac{\lambda_r}{p_N}
 \ket{\phi_r}\bra{\phi_r}.
\label{eq:typicalset}
\end{equation}
Thus $K_N=\operatorname{rank}\sigma_N$ is the dimension of the
typical environmental subspace. The spectrum-preserving approximation
below also has rank $K_N$.
The variable $-\log\lambda_i$ has finite mean $S$ under $\{\lambda_i\}$. Thus
$p_N\to1$ by the law of large numbers even for a countably infinite spectrum. Each retained eigenvalue is at
least $2^{-N(S+\delta)}$, so $K_N\leq2^{N(S+\delta)}$.
For sufficiently large $N$, $p_N>0$, and orthogonality of retained and
discarded eigenspaces gives

\begin{equation}
\norm{\rhoE^{\otimes N}-\sigma_N}_1=2(1-p_N).
\label{eq:typdist}
\end{equation}

\emph{Finite-Fock approximation.}
For fixed $N$, form $\hat\Phi$ with the retained eigenvectors as columns. Let
$\hat\Pi_L$ project onto $\operatorname{span}\{\ket{\boldsymbol m}:0\leq m_j\leq
L\}$. The projections converge strongly to $I$, so $\norm{\hat\Pi_L\psi-\psi}\to0$
for every vector $\psi$.
Lemma~\ref{lem:finiteprojection} gives an isometry $\hat\Psi_L$
with columns in this cutoff space and $\norm{\hat\Psi_L-\hat\Phi}\to0$.
For each fixed block length $N$, choose the Fock cutoff $L_N$ so that
$\norm{\hat\Psi_{L_N}-\hat\Phi}\leq\varepsilon_N$, and put
$\sigma_N':=\hat\Psi_{L_N}\diag(\lambda_r/p_N)\hat\Psi_{L_N}^\dagger$.
This preserves the normalized typical spectrum within finite Fock support.
The same lemma gives
$\norm{\sigma_N'-\sigma_N}_1\leq2\varepsilon_N$.
Together with Eq.~\eqref{eq:typdist}, this proves Eq.~\eqref{eq:envdist}.

For $\lambda_r':=\lambda_r/p_N$ on $T_N$, the Cauchy--Schwarz inequality gives
$(\sum_r\sqrt{\lambda_r'})^2\leq K_N\sum_r\lambda_r'=K_N$.
Equation~\eqref{eq:spectralintegral} proves Eq.~\eqref{eq:entropyintegral}.
The approximation preserves the retained spectrum and may introduce
correlations, as allowed in Proposition~\ref{prop:limit}.

\end{proof}

\begin{remark}[Typicality and the thermal example]\label{rem:typicality}
The tolerance $\delta$ controls the retained rank exponent
$S+\delta$, while $\varepsilon_N$ controls the finite-Fock approximation
of its eigenvectors.

For a thermal environment with $\bar n>0$, put
$t_E:=\bar n/(1+\bar n)$. The product eigenvalues obey
$-\log\lambda_r=-N\log(1-t_E)+|r|_1\log(1/t_E)$, so the typical set in
Eq.~\eqref{eq:typicalset} is the total-photon-number cutoff
$|r|_1\leq\lfloor N(\bar n+\delta_{\rm ph})\rfloor$, where
$\delta_{\rm ph}:=\delta/\log(1/t_E)$.
This subspace has finite Fock support, so $\sigma_N'=\sigma_N$.
For vacuum, the retained state is $\ket0\bra0$.
\end{remark}

\subsection[Lattice averaging]{Lattice averaging}\label{sec:lattices}

Averaging over lattices bounds the dual-lattice sum in Proposition~\ref{prop:limit}
in terms of the kernel integral.
The symplectic mean-value formula~\cite{kelmeryu2021,conrad2026shadows}
applies to nonradial kernels and thus to arbitrary environmental eigenvectors.
Choosing a sublattice of prime index $m$ sets the logical dimension to $m$,
allowing a continuous range of rates in the large-block limit.
For radial kernels, the Buser--Sarnak bound used in earlier GKP rate
proofs~\cite{busersarnak1994,harrington2001,zheng2025} yields the same estimate
(Remark~\ref{rem:radialroute}).

For a nonnegative kernel $f$, its lattice sum on $\Lambda$ is
$S_f(\Lambda):=\sum_{x\in\Lambda\setminus\{0\}}f(x)$.

\begin{lemma}[Symplectic Siegel first moment, Eqs.~(117)--(118) of Ref.~\cite{conrad2026shadows}]\label{lem:siegel}
Let $\Lambda_0\subset\R^{2N}$ be a symplectic self-dual lattice drawn from Haar
probability measure. For every nonnegative integrable $f$,

\begin{equation}
\E_{\Lambda_0}S_f(\Lambda_0)=\int_{\R^{2N}}f(x)\,d^{2N}x .
\label{eq:siegel}
\end{equation}
\end{lemma}

\begin{definition}[Index-$m$ sublattice]\label{def:indexsublattice}
A full-rank sublattice $\Lambda'\subseteq\Lambda$ has index $m$
when $|\Lambda/\Lambda'|=m$. Equivalently,
$\operatorname{covol}(\Lambda')=m\operatorname{covol}(\Lambda)$.

\end{definition}

\begin{lemma}[Prime-index sublattice identities]\label{lem:indexsublattice}
Let $\Lambda_0\subset\mathbb R^{2N}$ be symplectic self-dual and
$\Lambda'\subseteq\Lambda_0$ have prime index $m$.
Then $\Lambda'$ is symplectically integral, has covolume and
GKP logical dimension $m$, and satisfies
$m\Lambda_0\subseteq\Lambda'\subseteq\Lambda_0,
   \Lambda_0\subseteq\Lambda'^\perp\subseteq m^{-1}\Lambda_0,
 \Lambda'^\perp/\Lambda_0\cong\mathbb F_m,
  \operatorname{covol}(\Lambda'^\perp)=m^{-1}$.
For a uniformly random index-$m$ sublattice and any nonnegative $f$,
with $q:=(m-1)/(m^{2N}-1)$,

\begin{equation}
\E_{\rm sub}\big[S_f(\Lambda'^\perp)\mid\Lambda_0\big]
 =(1-q)S_f(\Lambda_0)+q\,S_{f(\cdot/m)}(\Lambda_0).
\label{eq:subaverage}
\end{equation}
\end{lemma}

\begin{proof}
The quotient $\Lambda_0/\Lambda'$ has prime order $m$, so
$m\Lambda_0\subseteq\Lambda'$. Taking symplectic duals reverses the inclusions. Since $\Lambda_0$ is self-dual, it
has covolume one. The index and dual-covolume identities give the stated covolumes. Integrality follows from
$\Lambda'\subseteq\Lambda_0\subseteq\Lambda'^\perp$, and the
GKP dimension equals the covolume of a symplectically integral lattice.

The quotient $\Lambda'^\perp/\Lambda_0$ has order $m$ and is a
line in $(m^{-1}\Lambda_0)/\Lambda_0\cong\mathbb F_m^{2N}$.
Taking the dual gives a bijection between index-$m$ sublattices and
these lines. Each nonzero residue belongs to exactly one of the $(m^{2N}-1)/(m-1)$ lines, so its
inclusion probability is $q$.
Vectors in $\Lambda_0$ are always included. Summing over the residue
classes and using $S_f(m^{-1}\Lambda_0)=S_{f(\cdot/m)}(\Lambda_0)$
proves Eq.~\eqref{eq:subaverage}.

\end{proof}

Symplectic integrality of the scaled lattice $\sqrt\lambda\Lambda_0$ requires
integer $\lambda$, which fixes $d_L=\lambda^N$. An index-$m$ sublattice gives
$d_L=m$.
Choosing a prime $2^{NR}\leq m_N\leq2^{NR+1}$ yields
$R\leq N^{-1}\mathop{\log}\nolimits m_N\leq R+1/N$, removing the integer-floor
restriction in the large-block limit. 

Subramanian \emph{et al.}~\cite{subramanian2025} remove
the floor by concatenating square GKP qudits with an outer
$[[N,K]]_d$ stabilizer code, giving $d_L=d^K$ and rate
$(K/N)\mathop{\log}\nolimits d$. For pure loss, they combine finite-field code averaging with Gaussian
theta-function estimates and control the remainder as $N,d\to\infty$.
Their displacement-noise construction instead uses quantum polar codes
with analog syndrome information. Here we tune the logical dimension
by counting lines over a finite field. Haar averaging over self-dual base
lattices then gives Eq.~\eqref{eq:jointmean} for every nonnegative integrable
kernel, including nonradial kernels for mixed environments.

\begin{proposition}[Lattice selection at prime logical dimension]\label{prop:jointmean}
For a nonnegative integrable $f:\mathbb R^{2N}\to\mathbb R$
and a prime $m$, choose a Haar-random symplectic self-dual lattice
$\Lambda_0$ and a uniformly random index-$m$ sublattice
$\Lambda'\subseteq\Lambda_0$. Then
\begin{equation}
 \mathbb E\,S_f(\Lambda'^\perp)=m\int_{\mathbb R^{2N}}f(x)\,d^{2N}x.
 \label{eq:jointmean}
\end{equation}
Each $\Lambda'$ has logical dimension $m$, and at least one satisfies
$S_f(\Lambda'^\perp)\leq m\int f$.
\end{proposition}

\begin{proof}
Using Lemmas~\ref{lem:indexsublattice} and \ref{lem:siegel}, and
$\int f(x/m)\,d^{2N}x=m^{2N}\int f$, we obtain

\begin{equation}
\mathbb E S_f(\Lambda'^\perp)
 =[1-q+qm^{2N}]\int f=m\int f,
\end{equation}
since $1+q(m^{2N}-1)=m$. Nonnegativity justifies exchanging sums and averages. Some lattice sum is at most
the mean.
The logical dimension follows from Lemma~\ref{lem:indexsublattice}.

\end{proof}

\begin{remark}[A radial-only alternative]\label{rem:radialroute}
For the thermal cutoff in Remark~\ref{rem:typicality}, the retained
state is a function of total photon number. Let $P_k$ project onto
total photon number $k$ and let $\lambda_k'$ be the normalized eigenvalue
on that shell. Its kernel is
$f_T(\beta):=\sum_{k,h}w(\lambda_k',\lambda_h')
\norm{P_k\hat D(\beta)P_h}_F^2$, summed over retained shells.
Passive mode rotations commute with each $P_k$ and send
$\hat D(\beta)$ to $\hat D(U\beta)$. Unitary invariance of the
Frobenius norm therefore gives $f_T(U\beta)=f_T(\beta)$.
Since $U(N)$ acts transitively on spheres in $\mathbb C^N$, the
kernel remains radial after truncation. Vacuum has the radial kernel
$e^{-\norm\beta^2}/4$.

The same radiality holds for any retained state invariant under
passive $U(N)$ rotations. Invariance under independent phase rotations alone allows anisotropy. For a product
of $N>1$ one-photon states, the dependence on the individual modes is evident in
$e^{-\norm\beta^2}\prod_j(1-|\beta_j|^2)^2$.

For radial $f$, the rotationally invariant
Minkowski--Hlawka/Buser--Sarnak statement~\cite{busersarnak1994,harrington2001}
applied to the radial test function $(1-q)f(\cdot)+qf(\cdot/m)$
supplies a self-dual $\Lambda_0$ for which the conditional average in
Eq.~\eqref{eq:subaverage} is at most
$[1-q+qm^{2N}]\int f=m\int f$. Choosing a sublattice whose sum is at most this average gives the same bound.

\end{remark}

\subsection[Proof of the coding theorem]{Proof of the coding theorem}\label{sec:rateproof}

\begin{proof}[Proof of Theorem~\ref{thm:rate}]
We approximate the environment, select a lattice, and choose the finite-energy
envelope. The global bound controls the Petz infidelity on the approximating
channel. Trace-norm contractivity then bounds the fidelity loss on the original
channel.
Fix $0<R<\mathop{\log}\nolimits \chi-S(\rhoE)$ and choose $\delta>0$ with
$a_*:=\log\chi-S-\delta-R>0$.

\emph{Environment approximation.}
For fixed $\delta$ and $\varepsilon_N\to0$, Proposition~\ref{prop:entropyapprox}
gives states $\sigma_N'$ satisfying Eqs.~\eqref{eq:envdist} and
\eqref{eq:entropyintegral}.

\emph{Lattice selection.} For sufficiently large $N$, Bertrand's postulate gives a prime $m_N$ with
$2^{NR}\leq m_N\leq2^{NR+1}$. Thus $N^{-1}\log m_N\to R$. For $f_{\sigma_N'}$, Proposition~\ref{prop:jointmean} and
Eq.~\eqref{eq:entropyintegral} give a symplectically integral lattice $\Lambda_N$
with $d_{L,N}=m_N$ and

\begin{equation}
s_N:=\sum_{x\in\Lambda_N^\perp\setminus\{0\}}f_{\sigma_N'}(x)\mathrel{\leq}\tfrac12 2^{-Na_*} .
\label{eq:sumsmall}
\end{equation}

\emph{Finite energy.} For fixed $N$, $\sigma_N'$, its support, and $\Lambda_N$,
Proposition~\ref{prop:limit} allows us to choose $0<\Delta_N\leq1/N$ so that the
physical isometry $\hat V_N$ satisfies $\tilde\epsilon_{D_{\rm p}^{(N)}}(M_{\hat
V_N,\sigma_N'})\leq s_N+e^{-N}$.
This choice may depend on the block length, environment approximation,
and lattice. Each code has finite energy, and $\Delta_N\to0$.

\emph{Recovery.}
The reference $D_{\rm p}^{(N)}$ has unit trace and full complementary support. Our
choice of $\Delta_N$ makes the proxy finite, ensuring admissibility.
Lemma~\ref{lem:linear} gives a Petz recovery $\Rec_N$ with
$1-F_e^{\rm approx}\leq4(s_N+e^{-N})$.

\emph{Fidelity transfer.} Use the same $\hat V_N,\Rec_N$ on the original channel. The common dilation and
trace-norm contractivity bound the output trace distance by $\norm{\rhoE^{\otimes
N}-\sigma_N'}_1$.
The entanglement fidelity is the probability of projecting onto the maximally
entangled state. Thus Eq.~\eqref{eq:envdist} gives

\begin{equation}
|F_e^{\rm true}-F_e^{\rm approx}|
 \leq\tfrac12\norm{\rhoE^{\otimes N}-\sigma_N'}_1
 \leq(1-p_N)+\varepsilon_N.
\label{eq:fidelitytransfer}
\end{equation}
Combining this with the recovery bound gives

\begin{equation}
1-F_e^{\rm true}\leq4(s_N+e^{-N})+(1-p_N)+\varepsilon_N\longrightarrow0 .
\label{eq:finalerror}
\end{equation}
Since $N^{-1}\log d_{L,N}\to R$, every positive rate below the threshold is
achievable. A one-dimensional logical space gives rate zero when the threshold is
nonpositive. The resulting lower bound is $\max(\log\chi-S,0)$.\qedhere

\end{proof}

\subsection[Gaussian-channel corollaries]{Gaussian-channel corollaries}\label{sec:canonical}

A thermal bath has entropy $S(\rhoE)=g_2(\bar n)$, where
$g_2(n):=(n+1)\mathop{\log}\nolimits (n+1)-n\mathop{\log}\nolimits n$ with $g_2(0)=0$.
Theorem~\ref{thm:rate} gives the thermal-channel rates below.
Up to Gaussian unitaries at the input and output, a single-mode Gaussian
channel is an attenuator, an amplifier, a phase-conjugating channel, an
additive-noise channel, or a channel in a singular canonical class~\cite{caruso2006}.
Receiver postprocessing and these unitaries give the remaining cases.

\begin{corollary}[Thermal loss and amplification]\label{cor:thermal}
$R_{\rm loss}\geq\max(\mathop{\log}\nolimits \frac\eta{1-\eta}-g_2(\bar n),0)$ and
$R_{\rm amp}\geq\max(\mathop{\log}\nolimits \frac G{G-1}-g_2(\bar n),0)$.
\end{corollary}

For attenuators and amplifiers with environments of finite mean energy,
Lim \emph{et al.}~\cite{lim2019} derived capacity lower bounds using a thermal
state at the channel input. In the infinite-energy limit, the positive parts of
their bounds in Eqs.~(22) and (26) give $\max(\mathop{\log}\nolimits \chi-S(\rho_E),0)$.
Theorem~\ref{thm:rate} shows that GKP families attain this bound assuming only
finite environmental entropy.

Lattice averaging turns the sum of displacement overlaps into a phase-space
integral. Weyl orthogonality removes the environmental eigenbasis from this
integral. The typical subspace has dimension at most $2^{N[S(\rhoE)+\delta]}$.
Taking the logarithm per channel use and letting $\delta\to0$ gives the
entropy penalty $S(\rhoE)$. The choice of code can still depend on the
environmental state.

For thermal channels, Corollary~\ref{cor:thermal} matches the infinite-energy
coherent-information bounds for thermal states~\cite{holevowerner2001}.
For thermal loss at $\eta=0.8$ and $\bar n=1$, the thermal benchmark vanishes. An
explicit non-Gaussian state has positive coherent information there, giving a
strictly larger lower bound on the capacity~\cite{mele2026}. At $\bar n=0$, the expressions coincide
with the known pure-channel capacities~\cite{wolf2007}.

\begin{corollary}[Additive noise]\label{cor:additive}
For $\mathcal B_2(v):V\mapsto V+vI$ with $v>0$, $R_{\rm GKP}\geq\max(-\mathop{\log}\nolimits (ev),0)$.
\end{corollary}

\begin{proof}
Appending pure loss $\eta$ at the receiver gives
$V\mapsto\eta V+[\eta v+(1-\eta)/2]I$, a thermal attenuator with $\bar n=\eta v/(1-\eta)$. Since $g_2(n)=\log(en)+o(1)$, the lower bound in Corollary~\ref{cor:thermal}
approaches $\max(-\log(ev),0)$ as $\eta\to1$.
For any strictly smaller target rate, fix $\eta<1$ sufficiently close to one before
applying Theorem~\ref{thm:rate}. The recovery can implement the extra loss, so this
bound also holds for the original channel.
\end{proof}

Harrington and Preskill~\cite{harrington2001} obtained the displacement-noise
benchmark with a discrete restriction on the achievable GKP rates.
Concatenation allows GKP codes to approach it continuously~\cite{subramanian2025}.

\begin{theorem}[Canonical Gaussian classes]\label{cor:classes}
For every single-mode Gaussian channel, GKP families attain the
coherent-information lower bound obtained from thermal states in the
infinite-energy limit.

\end{theorem}

\begin{proof}
The encoder and recovery can absorb the input and output Gaussian unitaries. These
preserve finite code energy, although the transformed envelope may be anisotropic.
Corollary~\ref{cor:thermal} covers class $C$ (loss and amplification), and
Corollary~\ref{cor:additive} covers class $B_2$. For class $B_1:V\mapsto V+\diag(0,w)$, conjugation by $\diag(s,s^{-1})$ gives noise
$\diag(0,w/s^2)$. Adding position noise $w/s^2$ at the receiver yields $\mathcal
B_2(w/s^2)$. The bound in Corollary~\ref{cor:additive} diverges as $s\to\infty$.
For any finite target rate, we can therefore fix a sufficiently large $s$ before
taking the coding limit. Channels in classes $A_1$, $A_2$, and $D$ are
entanglement breaking and have zero quantum capacity (Sec.~6 of Ref.~\cite{holevo2008breaking}). For class $D$,
$\tau<0$ gives $\chi=\abs\tau/(1+\abs\tau)<1$, so the bound returns zero.
The identity channel has unbounded capacity.
\end{proof}

\emph{Comparison with pre-amplification GKP rates.}
Corollary~\ref{cor:thermal} matches or improves on the pre-amplification GKP
rate~\cite{nohalbertjiang2019}. For $0<\eta<1$ and $\bar n\geq0$,
\begin{equation}
 \max\left(\mathop{\log}\nolimits \frac{\eta}{1-\eta}-g_2(\bar n),0\right)
 \geq\mathop{\log}\nolimits \max\left\{1,
 \left\lfloor\frac1{e(1-\eta)(1+\bar n)}\right\rfloor\right\}.
 \label{eq:dominance}
\end{equation}
Whenever the pre-amplification rate is positive, $e(1-\eta)(1+\bar n)<1$
and the left side strictly exceeds even the rate
$\log[1/(e(1-\eta)(1+\bar n))]$ obtained by dropping the floor.
Amplification after the channel gives the
benchmark $\max\left(\mathop{\log}\nolimits \{\eta/[e(1-\eta)(1+\bar n)]\},0\right)$.

\subsection{Quantum capacity at low noise}\label{sec:low_noise_capacity}

For single-mode Gaussian channels at sufficiently low noise, the
infinite-energy coherent information of a thermal state equals the
unassisted quantum capacity $Q$ (Theorems~2 and S12 of Ref.~\cite{mele2026}).
By Theorem~\ref{cor:classes}, GKP codes then achieve every rate below $Q$ without
a fixed energy constraint.

Let $R_{\mathrm{th}}$ denote the positive part of this coherent information.
For $\bar n>0$, set $d:=1/\chi$, \mbox{$\phi:=(1+\sqrt5)/2$}
and $a_{\bar n}:=(\sqrt{\bar n+1}-\sqrt{\bar n})^2$.
The bounds below imply \mbox{$R_{\mathrm{th}}=Q=\log\chi-g_2(\bar n)$}.
\begin{equation*}
 \begin{aligned}
 \text{Thermal loss}\qquad &d=(1-\eta)/\eta, &d+2[\phi+(1+\phi)\bar n]d^2&\leq a_{\bar n},\\
 \text{Thermal amplification}\qquad &d=(G-1)/G, &d+(2+6\bar n)d^2&\leq a_{\bar n}.
 \end{aligned}
\end{equation*}
The loss condition, including its boundary, follows from Zhuang~\cite{zhuang2026thermal}
(Theorem~2 and Appendix~F.8). The amplifier condition follows from
Pirandola~\cite{pirandola2026exact} (Corollary~2(b)).

In the notation of Mele \emph{et al.}~\cite{mele2026},
$W=(2\bar n+1)dI$, $D=\pm d\omega$ and
$t_1=1/(2\bar n+1)$, with $+$ for loss and $-$ for amplification.
The sufficient condition in their Theorem~S12, Eq.~(S174), reduces to
$d[1+s+3((2\bar n+1)d+\abs{\pm d-s})]\leq a_{\bar n}$ for some $s\geq0$.
For loss, the minimum at $s=d$ gives $d+(4+6\bar n)d^2\leq a_{\bar n}$
(Theorem~1 of Ref.~\cite{mele2026} and Corollary~2(a) of Ref.~\cite{pirandola2026exact}).
Since $\phi<2$, Zhuang's condition allows higher bath occupations at fixed $\eta$.
For amplification, the minimum at $s=0$ gives $d+6(1+\bar n)d^2\leq a_{\bar n}$.
Pirandola's condition therefore certifies a larger range of gains.

In the convention of Ref.~\cite{mele2026}, the vacuum covariance is $I$ and
Gaussian displacement noise $\mathcal B_2(v)$ has $W=2vI$ and $D=0$.
At $s=0$ the criterion becomes $4v(1+6v)\leq1$. Thus the GKP rate in
Corollary~\ref{cor:additive} equals
$Q=-\log(ev)$ for $0<v\leq(\sqrt{7}-1)/12\approx0.13715$
[Corollary~2(c) of Ref.~\cite{pirandola2026exact}].
At $v=159/400>1/e$, the thermal lower bound vanishes, yet a squeezed
three-component cat code gives positive coherent information~\cite{lin2026tighter}.

For thermal loss with $1/2<\eta<1$ and $0<\bar n\leq1$,
Zhuang's Theorem~1~\cite{zhuang2026thermal} gives
\begin{equation*}
 0\leq Q-R_{\mathrm{th}}<
 \bar n\,g_2\!\left(\frac{(1-\eta)^2}{2\eta-1}\right).
\end{equation*}
At fixed $\eta$, the leading correction to both rates is therefore
$-\bar n\log(1/\bar n)$ as $\bar n\to0^+$.

\begin{figure}[!htbp]
 \centering
 \includegraphics[width=.74\linewidth]{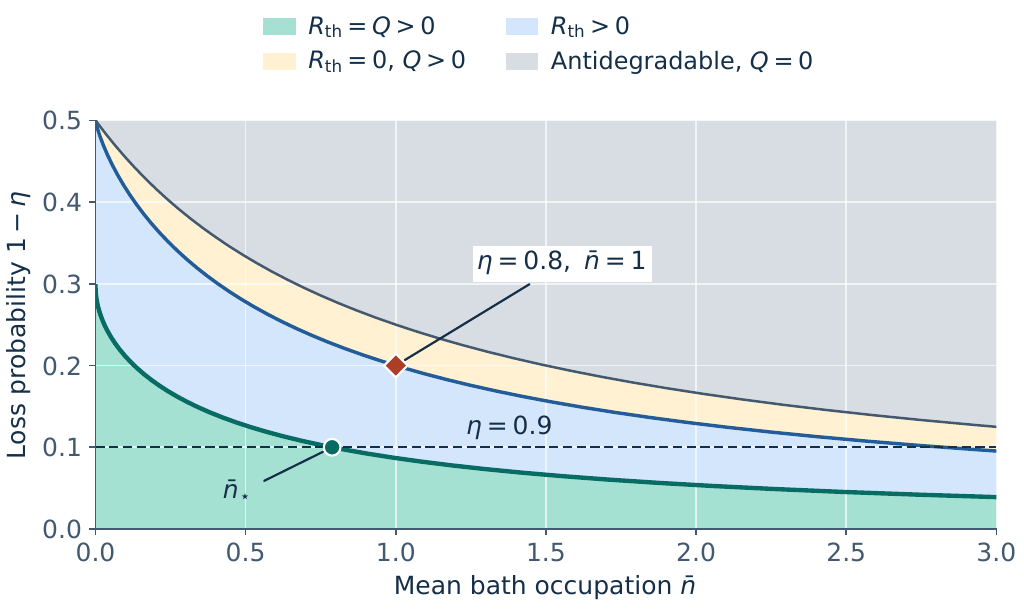}
 \caption{GKP codes achieve the quantum capacity of thermal attenuators
 in the green region for $\bar n>0$~\cite{zhuang2026thermal}.
 The boundary of this sufficient region intersects $\eta=0.9$ at $\bar n_\star$
 [Fig.~2(a) of the Letter]. The thermal rate $R_{\mathrm{th}}$ is positive
 in green and blue and vanishes for $1-\eta\geq1/(1+2^{g_2(\bar n)})$.
 In yellow, $R_{\mathrm{th}}=0$ but $Q>0$, including at the diamond
 $(\eta,\bar n)=(0.8,1)$ (Theorems~4 and 5 of Ref.~\cite{mele2026}).
 In gray, $1-\eta\geq1/[2(1+\bar n)]$ and antidegradability gives $Q=0$~\cite{lami2019extendibility}.}
 \label{fig:thermal_loss_capacity}
\end{figure}

\subsection[Extension to Gaussian-dilatable channels]{Extension to Gaussian-dilatable channels}
\label{sec:generalinteractions}

Consider a Gaussian-dilatable channel (Definition~\ref{def:gaussiandilatable})
with one input $a$ and one retained output $b$ per use. The $K$
environmental modes are independent of the input but may be correlated
with one another. Their joint state $\rhoE$ may be non-Gaussian.

\begin{definition}[Gaussian unitary and input--output relations]
\label{def:generalgaussianunitary}
A Gaussian unitary $\hat U:aE\to bF$ acts affinely on the interleaved
quadratures, with real displacement $d$ and symplectic matrix $S$,
\begin{equation}
 \hat U^\dagger\begin{pmatrix}\hat x_b\\\hat x_F\end{pmatrix}\hat U
 =S\begin{pmatrix}\hat x_a\\\hat x_E\end{pmatrix}+d,\qquad
 S:=\begin{pmatrix}X&B\\C_F&D_F\end{pmatrix},\qquad
 S(\omega\oplus\Omega_E)S^T=\omega\oplus\Omega_E.
 \label{eq:generalfullinteraction}
\end{equation}
Here $F$ contains the $K$ discarded modes and $\Omega_E:=I_K\otimes\omega$.
Removing the displacement gives the retained mode's input-output relation
\begin{equation}
 \hat x_b=X\hat x_a+B\hat x_E,\qquad
 B\Omega_EB^T=(1-\tau)\omega,\qquad \tau:=\det X,
 \label{eq:generalinteraction}
\end{equation}
with output operators in the Heisenberg picture and $B\in\R^{2\times2K}$.
\end{definition}
The induced channel need not preserve Gaussian states when $\rhoE$ is
non-Gaussian.

We require finite total mean energy,
$\Tr\rhoE\sum_{j=1}^K\hat e_j^\dagger\hat e_j<\infty$.
This assumption goes beyond Gaussian dilatability~\cite{lami2018linear}
and implies the finite entropy required by Theorem~\ref{thm:rate}.
Let $\ket{\Phi_{ER}}$ purify $\rhoE=\Tr_R\ket{\Phi_{ER}}\bra{\Phi_{ER}}$.
For an input state $\rho$, set
$\omega_{bFR}(\rho):=(\hat U\otimes I_R)
(\rho\otimes\ket{\Phi_{ER}}\bra{\Phi_{ER}})
(\hat U^\dagger\otimes I_R)$.
The coherent information is
$I_c(\rho,\Chan):=S(\omega_b)-S(\omega_{FR})$, with
$\omega_b:=\Tr_{FR}\omega_{bFR}$ and
$\omega_{FR}:=\Tr_b\omega_{bFR}$.
The thermal-state benchmark is
\begin{equation}
 I_c^\infty(\Chan):=\lim_{n\to\infty}I_c(\rho_{\rm th}(n),\Chan).
 \label{eq:generalthermalbenchmark}
\end{equation}

\begin{corollary}[Gaussian-dilatable channels]
\label{thm:generalinteractions}
Let $\Chan$ have one input and one output mode and admit a Gaussian unitary
dilation with finitely many environmental modes of finite total mean energy. GKP
families attain every positive rate below $\max(I_c^\infty(\Chan),0)$.
\end{corollary}

For $\tau>0$, this result includes displacement noise at $\tau=1$.
For $\tau\leq0$, the positive part of $I_c^\infty$ vanishes.
At $\tau=0$, the channel is entanglement breaking and has zero capacity.

\begin{proof}
For $\tau\ne1$, we reduce the interaction to a single environmental mode.
Theorem~\ref{thm:rate} then applies for $\tau>0$. For $\tau=0$ the channel has a
measure-and-prepare representation.
At $\tau=1$, receiver attenuation yields the displacement-noise rate and its
thermal-state limit. All limits below also hold for a fixed
squeezed thermal family with covariance $(n+1/2)H$, $H>0$, $\det H=1$.

\emph{Effective environmental mode ($\tau\neq1$).}
Let $Z:=\diag(1,-1)$ and define
\begin{equation}
 L_E:=\begin{cases}B/\sqrt{1-\tau},&\tau<1,\\
 ZB/\sqrt{\tau-1},&\tau>1,\end{cases}
 \qquad L_E\Omega_EL_E^T=\omega.
 \label{eq:effectiverows}
\end{equation}
Extend these rows to a symplectic matrix $S_E$, implemented by
$\hat U_E^\dagger\hat x_E\hat U_E=S_E\hat x_E$, and set
\begin{equation}
 \rho_{E,\mathrm{eff}}:=\Tr_{E_2\cdots E_K}
 (\hat U_E\rhoE\hat U_E^\dagger).
 \label{eq:effectivestate}
\end{equation}
The effective mode has finite mean energy. For $\tau>0$, preprocessing the signal
by $\sqrt\tau X^{-1}$ gives the attenuator with $\eta=\tau$ or the amplifier with
$G=\tau$ in Table~\ref{tab:dilation}.
For $\tau=-\kappa<0$, preprocessing by $\sqrt\kappa X^{-1}Z$ gives
$\hat x_b=\sqrt\kappa Z\hat x_a+\sqrt{1+\kappa}\hat x_{E_1}$.
Factorizing the characteristic function establishes equality of the channels. The
other environmental modes form part of the effective mode's purification.

For $\tau\neq0,1$, the conditional entropy-power inequality
(Theorem~6, Eq.~(107) of Ref.~\cite{depalma2018conditional}) and Gaussian maximal entropy give
\begin{equation}
 I_c^\infty(\Chan)=\mathop{\log}\nolimits \frac{|\tau|}{|1-\tau|}
 -S(\rho_{E,\mathrm{eff}}).
 \label{eq:generalthermallimit}
\end{equation}
Indeed, these bounds yield $S(b)=\mathop{\log}\nolimits (e|\tau|n)+o(1)$ and
$S(f|R_{\rm eff})=\mathop{\log}\nolimits (e|1-\tau|n)+o(1)$, where
$R_{\rm eff}:=E_2\cdots E_KR$ purifies the effective mode.
The equivalent one-mode dilation has complementary output $fR_{\rm eff}$,
with $S(R_{\rm eff})=S(\rho_{E,\mathrm{eff}})$.
For $\tau>0$ with $\tau\ne1$, Theorem~\ref{thm:rate} gives the positive
part of this expression. For attenuators and amplifiers with finite-energy
environments, the lower bounds of Lim \emph{et al.}~\cite{lim2019} give the
same asymptotic rate. Holevo and Werner~\cite{holevowerner2001} evaluated
the phase-insensitive Gaussian cases in their Sec.~V.
For $K=1$, $S(\rho_{E,\mathrm{eff}})=S(\rhoE)$. For $K>1$, only the
entropy of the effective mode enters the rate. This entropy can be
positive even for a pure entangled environment.

For $\tau=0$, the effective environmental rows are still a canonical pair.
For $X=0$, the output is independent of the input. Otherwise $X=vw^T$ and
\begin{equation}
 \Chan(\rho)=\int p_\rho(dz)\,
 \hat T(vz)\rho_{E,\mathrm{eff}}\hat T(vz)^\dagger,
 \label{eq:generalmeasureprepare}
\end{equation}
where $p_\rho$ is the spectral law of $w^T\hat x_a$.
This is a measure-and-prepare channel. For a thermal state at
the input and its purifying system $A'$,
$S(b)\leq\tfrac12\mathop{\log}\nolimits (n+1)+\mathcal O(1)$ and
$I(A':b)\leq I(z:b)=S(b)-S(\rho_{E,\mathrm{eff}})$.
Thus $I_c=I(A':b)-g_2(n)\to-\infty$.
For a replacement channel, $I_c=-g_2(n)$.
For $\tau<0$, Eq.~\eqref{eq:generalthermallimit} is negative. This alone does not
establish that a non-Gaussian phase-conjugating channel is entanglement breaking.

\emph{Displacement noise ($\tau=1$).}
The components of $B\hat x_E$ commute. Preprocessing by $X^{-1}$
gives a random displacement with joint law $\mu$. Pure loss of
transmissivity $\eta<1$ at the receiver converts this channel into
an attenuator with the environmental state given below.
\begin{align}
 \Chan_\mu(\rho)&:=\int\mu(du)\,\hat T(u)\rho\hat T(u)^\dagger,
 \label{eq:generaldisplacement}\\
 \rho_{E,\eta}&:=\int\mu(du)\,
 \hat T\!\left(\sqrt{\frac\eta{1-\eta}}u\right)\ket0\bra0
 \hat T\!\left(\sqrt{\frac\eta{1-\eta}}u\right)^\dagger.
 \label{eq:displacementeffective}
\end{align}
We fix $\eta$ before the coding limit and include the loss in the recovery.
Theorem~\ref{thm:rate} gives
\begin{equation}
 R_{\rm GKP}(\Chan_\mu)\geq\sup_{0<\eta<1}
 \max\left(\mathop{\log}\nolimits \frac\eta{1-\eta}-S(\rho_{E,\eta}),0\right).
 \label{eq:generaldisplacementrate}
\end{equation}
For $\rank B=2$, $\mu(du)=p(u)d^2u$ has finite second moments.
Its differential entropy $h_2(p):=-\int p(u)\mathop{\log}\nolimits p(u)d^2u$ is finite.
Measuring a full-rank product thermal reference gives a nonsingular Gaussian
distribution $q$. By data processing, the relative entropy $D_{\rm bits}(p\Vert q)$
is finite. The finite second moments of $p$ give finite Gaussian cross entropy, so
$h_2(p)=-\int p(u)\log q(u)d^2u-D_{\rm bits}(p\Vert q)$.
Theorem~5 and the proof of Lemma~3 in Ref.~\cite{depalma2018additive},
together with Eq.~(49) of Ref.~\cite{lieb2005stronger}, give
\begin{equation}
 S(\rho_{E,\eta})=\mathop{\log}\nolimits \frac\eta{1-\eta}
 +h_2(p)-\mathop{\log}\nolimits (2\pi)+o(1)\quad(\eta\to1),
 \label{eq:generalmixturelimit}
\end{equation}
with the constant fixed by the Weyl measure $d^2u/(2\pi)$.
For a thermal state at the input, Theorem~5 of Ref.~\cite{depalma2018additive} with
the purifier as memory gives
$S(\omega_{FR})\geq g_2(n)+h_2(p)-\mathop{\log}\nolimits (2\pi)$, while
$S(\omega_b)=g_2(n)+o(1)$.
Data processing and Eq.~\eqref{eq:generalthermallimit} give
\begin{equation}
 \liminf_{n\to\infty}I_c(\rho_{\rm th}(n),\Chan_p)
 \geq\mathop{\log}\nolimits \frac\eta{1-\eta}-S(\rho_{E,\eta}).
 \label{eq:generaladditivelower}
\end{equation}
Taking $\eta\to1$ after $n\to\infty$ proves
\begin{equation}
 I_c^\infty(\Chan_p)=\mathop{\log}\nolimits (2\pi)-h_2(p),\qquad
 R_{\rm GKP}(\Chan_p)\geq\max(\mathop{\log}\nolimits (2\pi)-h_2(p),0).
 \label{eq:generaladditivebenchmark}
\end{equation}
For $\rank B\leq1$, symplecticity gives $\rank C_F\leq1$.
Gaussian maximal entropy gives
$S(\rho_{E,\eta})\leq\tfrac12\mathop{\log}\nolimits [\eta/(1-\eta)]+\mathcal O(1)$
and $S(F)\leq\tfrac12\mathop{\log}\nolimits (n+1)+\mathcal O(1)$.
The first bound allows GKP codes to achieve every finite rate. The second, together
with $S(b)\geq g_2(n)$ and finite $S(R)$, gives $I_c^\infty=+\infty$.
\end{proof}

\section[Closed-form performance under thermal loss]{Closed-form performance under thermal loss}\label{sec:closedform}

For thermal loss, the infinite-energy proxy has a closed form for any fixed
one-mode GKP lattice, regardless of shape or logical dimension. We use $D_0$, the
zero-displacement QEC term before Gram orthonormalization
(Table~\ref{tab:references}).
Write $\mathcal L:=\{\xi(x):x\in\Lambda^\perp\}$ for the lattice in
physical displacement coordinates and $\hat W_\xi:=\hat W_x$ when $\xi=\xi(x)$.
Thus $|\xi(x)|^2=\pi|x|^2$.
In the fixed-code calculations below, $M_\Delta$ denotes the QEC matrix for the
isometry $\hat V_\Delta$.

\begin{proposition}[Fixed-lattice thermal-loss asymptote]\label{prop:thermalasymptote}
For a fixed one-mode GKP lattice, $0<\eta<1$, and $0\leq\bar n<\infty$,

\begin{equation}
\lim_{\Delta\to0}\tilde\epsilon_{D_0}(M_\Delta)
 =\sum_{\xi\in\mathcal L\setminus\{0\}}f_{\bar n}(\chi|\xi|^2),
 \qquad \chi=\frac{\eta}{1-\eta},
\label{eq:thermalproxylimit}
\end{equation}
where the kernel for $t_E=\bar n/(1+\bar n)>0$ and its vacuum limit are

\begin{equation}
\begin{aligned}
 f_{\bar n}(v)&:=e^{-v(1+t_E)/(1-t_E)}
 \sum_{j\in\mathbb Z}I_{|j|}\!\left(\frac{2v\sqrt{t_E}}{1-t_E}\right)
 \frac{t_E^{j/2}}{(1+t_E^{j/2})^2},\\
 f_0(v)&:=\tfrac14e^{-v}.
 \end{aligned}
\label{eq:thermallimit}
\end{equation}
\end{proposition}

Lemma~\ref{lem:linear} consequently gives
$\limsup_{\Delta\to0}(1-\Fp)\leq4\sum_{\xi\ne0}f_{\bar n}(\chi|\xi|^2)$.
Section~\ref{sec:finiteproxy} evaluates the exact finite-energy proxy using
Eqs.~\eqref{eq:fourierpair} and \eqref{eq:gramclosed}.

\begin{proof}
We diagonalize the Gaussian reference while keeping track of the mode labels and
express each lattice-pair contraction as a one-dimensional Fourier integral. A
summable bound lets us take the limit term by term. Only equal displacements
contribute.

\textit{The Gaussian reference and lattice operators.}
To construct $D_0$ for thermal loss, prepare the channel input in
the thermal state $\rho_{\rm th}(\nD)$ of Eq.~\eqref{eq:thermalsignal},
and purify the environment of mean occupation $\bar n$ as
$\sum_r\sqrt{(1-t_E)t_E^r}\ket r_E\otimes\ket r_R$, where
$t_E$ is the thermal ratio from Remark~\ref{rem:typicality}
(with $t_E=0$ for vacuum).
Table~\ref{tab:dilation} then gives

\begin{equation}
\langle\hat f^\dagger\hat f\rangle=(1-\eta)\nD+\eta\bar n,\qquad
 \langle\hat r^\dagger\hat r\rangle=\bar n,\qquad
 \langle\hat f\otimes\hat r\rangle=\sqrt{\eta\bar n(1+\bar n)} .
\label{eq:thermalrecordmoments}
\end{equation}
Here $\hat r$ is the purifier's annihilation operator. The first
moments and all other independent anomalous or intermode moments vanish.
Lemma~\ref{lem:gaussiannormalmodes} gives the normal-mode occupations of $D_0$,

\begin{equation}
n_{1,2}^{\rm th}:=\frac12\left[
 \sqrt{\bigl(\gamma\nD+(1+\eta)\bar n+1\bigr)^2
             -4\eta\bar n(1+\bar n)}-1
 \pm\gamma(\nD-\bar n)\right].
\label{eq:thermalnormalmodes}
\end{equation}
The associated squeezing parameter satisfies
$\tanh(2r)=2\sqrt{\eta\bar n(1+\bar n)}/[\gamma\nD+(1+\eta)\bar n+1]$.
Define $t_{1,2}:=n_{1,2}^{\rm th}/(1+n_{1,2}^{\rm th})$ and the parameters

\begin{equation}
\begin{aligned}
 u_1&:=\frac{\sqrt{\gamma\nD(\nD+1)}}{1+\tilde n_\Delta}
       (\cosh r-{t_1}\sqrt{\eta t_E}\sinh r),\\
 u_2&:=\frac{\sqrt{\gamma\nD(\nD+1)}}{1+\tilde n_\Delta}
       (\sqrt{\eta t_E}\cosh r-{t_2}\sinh r),\\
 k_0&:=-\tfrac12-\frac{\eta\nD}{{(1+\tilde n_\Delta)}}
       +\frac{\gamma\nD(\nD+1)}{{(1+\tilde n_\Delta)}^2}
       [\sqrt{\eta t_E}\sinh(2r)-(\eta t_E t_1+{t_2})\sinh^2r].
 \end{aligned}
\label{eq:thermallatticeparameters}
\end{equation}
Then $D_0=[(1-t_1)t_1^{\hat n_1}]\otimes[(1-t_2)t_2^{\hat n_2}]$, where $\hat
n_j:=\hat a_j^\dagger\hat a_j$ are the normal-mode number operators. The raw
lattice operator is

\begin{equation}
\hat O_\xi=e^{k_0\abs\xi^2}
 \bigl(e^{u_1\xi^\ast\hat a_1^\dagger}\otimes e^{u_2\xi\hat a_2^\dagger}\bigr)
 D_0
 \bigl(e^{-u_1\xi\hat a_1}\otimes e^{-u_2\xi^\ast\hat a_2}\bigr).
\label{eq:closedoperator}
\end{equation}
Gaussian integration of the comb characteristic function through the beam splitter,
followed by two-mode squeezing and normal ordering, gives this identity.
Equivalently, both sides have the same exponential generating function. For vacuum,
$t_2=u_2=0$ and the second mode drops out.

\textit{Lattice-pair contraction.}
 Put $\theta:=\arg\xi-\arg\xi'$
if $|\xi||\xi'|>0$, with $\theta:=0$
otherwise. Define

\begin{equation}
c_a\mathrel{:=}\frac{u_1^2}{\sqrt {t_1}(1-{t_1})},\quad c_b\mathrel{:=}\frac{u_2^2}{\sqrt {t_2}(1-{t_2})},\quad
 z_a\mathrel{:=}2c_a|\xi||\xi'|,\quad z_b\mathrel{:=}2c_b|\xi||\xi'|,
\end{equation}
\begin{equation}
h_\Delta\mathrel{:=}k_0+\frac{u_1^2}{\sqrt {t_1}(1+\sqrt {t_1})}+\frac{u_2^2}{\sqrt {t_2}(1+\sqrt {t_2})},\qquad
 \varphi\mathrel{:=}h_\Delta(|\xi|^2+|\xi'|^2)-(c_a+c_b)(|\xi|-|\xi'|)^2 .
\end{equation}

Define $K_\Delta(\xi,\xi')\mathrel{:=}\sum_{a'b'}(\hat O_\xi)_{a'b'}^\ast(\hat O_{\xi'})_{a'b'}/(\sqrt{(D_0)_{a'}}+\sqrt{(D_0)_{b'}})^2$. Then

\begin{equation}
K_\Delta(\xi,\xi')=e^\varphi\int_\R\frac{2k\,dk}{\sinh(2\pi k)}
 \exp\!\Big[-2z_a\sin^2\tfrac{k\ln {t_1}-\theta}2-2z_b\sin^2\tfrac{k\ln {t_2}+\theta}2\Big].
\label{eq:fourierpair}
\end{equation}
The kernel is real and symmetric. The logical operators $\hat W_\xi$ carry the
lattice phases.
For the normal modes in Eq.~\eqref{eq:closedoperator}, the normalization factors of
$D_0$ cancel the denominators in Lemma~\ref{lem:hardyhille}. This leaves
independent Skellam variables $J,I$ with parameters $z_a,z_b$ and weight
$e^{-i(J-I)\theta}/\{4\cosh^2[(J\ln t_1+I\ln t_2)/4]\}$. Lemma~\ref{lem:fourierskellam} combines the two Bessel-order sums into the single
Fourier integral in Eq.~\eqref{eq:fourierpair}, with opposite angles for the two
normal modes.

\textit{The fixed-lattice limit.}
For fixed $\bar n>0$ the preceding parameters obey

\begin{equation}
\begin{gathered}
 {t_1}\to1,\quad \nD(1-{t_1})\to\gamma^{-1},\quad {t_2}\to t_E,\quad
 u_1^2\to\gamma^{-1},\quad u_2^2\to\chi t_E,\quad
 k_0\to-\chi-\tfrac12,\\
 c_a\sim\nD,\qquad c_b\to\frac{\chi\sqrt{t_E}}{1-t_E},\qquad
 h_\Delta\to h_\infty:=-\frac{\chi(1-\sqrt{t_E})}{2(1+\sqrt{t_E})}<0.
 \end{gathered}
\label{eq:thermalparameterlimits}
\end{equation}
The first-mode factor in Eq.~\eqref{eq:fourierpair} is
$\exp[-c_a|\xi-e^{ik\ln {t_1}}\xi'|^2]$.
For fixed $k$, this factor tends to zero for $\xi\ne\xi'$. For $\xi=\xi'$, it tends
to one because $c_a(\ln t_1)^2=\mathcal O(\nD^{-1})$.
The density $\varrho_F(k)=2k/\sinh(2\pi k)$ is integrable,
so dominated convergence removes all unequal displacements.
For an equal pair with $v=\chi|\xi|^2$, the remaining integral is

\begin{equation}
e^{-v(1+t_E)/(1-t_E)}
 \int_{\mathbb R}\varrho_F(k)
 \exp\!\left[\frac{2v\sqrt{t_E}}{1-t_E}\cos(k\ln t_E)\right]\,dk.
\label{eq:thermaldiagonalintegral}
\end{equation}
The expansion $e^{z\cos\theta}=\sum_{j\in\mathbb Z}I_{|j|}(z)e^{ij\theta}$ and
Eq.~\eqref{eq:fourierweight} give Eq.~\eqref{eq:thermallimit}. The coefficients sum
to $e^z$, justifying termwise integration.
In vacuum the second mode is absent and $\int\varrho_F=1/4$.

It remains to include Gram orthonormalization and the infinite sum.
Since $\hat W_\xi$ is unitary, the comb formula gives

\[
\|\hat G_\Delta-I_L\|\leq
 \sum_{\xi\in\mathcal L\setminus\{0\}}e^{-(\nD+1/2)|\xi|^2}
 =\mathcal O(e^{-c\nD})
\]
for some $c>0$. Thus $\hat H_\Delta=\hat G_\Delta^{-1/2}\to I_L$. In Eq.~\eqref{eq:gramclosed}, the
coefficients tend to $\hat W_\xi$ for $\xi\ne0$, and $B_0\to0$. Their norms are uniformly bounded
at sufficiently large $\nD$, and
$\Tr(\hat W_\xi^\dagger \hat W_\xi)/\dL=1$.
Since $h_\infty<0$, $|K_\Delta(\xi,\xi')|\leq e^{h_\Delta(|\xi|^2+|\xi'|^2)}/4$
gives a summable Gaussian bound on $\mathcal L\times\mathcal L$ for small $\Delta$.
Dominated convergence therefore yields Eq.~\eqref{eq:thermalproxylimit}.

\end{proof}

\begin{remark}[Relation to pure loss and amplification]\label{rem:prxqproxy}
For vacuum loss, Eq.~\eqref{eq:thermalproxylimit} reduces to
\[
 \frac14\sum_{x\in\Lambda^\perp\setminus\{0\}}e^{-\pi\chi|x|^2},
\]
the Gaussian dual-lattice expression in Ref.~\cite{zheng2025}.
For quantum-limited amplification the same expression holds with
$\chi=G/(G-1)$, as follows either from its vacuum QEC operator
in Eq.~\eqref{eq:R} or the amplification treatment in that reference.
The thermal kernel extends this fixed-lattice result to $\bar n>0$. We retain the
exact Gram correction until we take the limit.
\end{remark}

\section[Energy monotonicity of the full infidelity proxy]{Energy monotonicity of the full infidelity proxy}\label{sec:monotonicity}

At high energy, the first nonzero inverse-energy coefficient determines the sign of
the derivative of the full $D_0$ proxy. The expansion includes unequal
displacements and Gram orthonormalization. The certified infidelity bound
$4\tilde\epsilon_{D_0}$ has the same monotonicity.
\begin{proposition}[Eventual energy monotonicity]\label{prop:proxymonotonicity}
For vacuum loss and quantum-limited amplification, define
\begin{equation}
\epsilon_\infty:=\frac14\sum_{\xi\in\mathcal L\setminus\{0\}}
 e^{-\chi|\xi|^2},\qquad
 a_{\mathcal L}:=\frac{8c_2-3}{32c_1^2}
 \sum_{\xi\in\mathcal L\setminus\{0\}}|\xi|^2e^{-\chi|\xi|^2}.
\label{eq:proxyenergycoefficient}
\end{equation}
Here $c_1,c_2,\chi$ are as in Table~\ref{tab:dilation}.

For a fixed one-mode GKP lattice under vacuum loss ($0<\eta<1$)
or quantum-limited amplification ($G>1$),
\begin{equation}
 \tilde\epsilon_{D_0}(M_\Delta)
 =\epsilon_\infty+\frac{a_{\mathcal L}}{\nD}
   +\mathcal O(\nD^{-2}),\qquad
 \frac{d\tilde\epsilon_{D_0}(M_\Delta)}{d\nD}
 =-\frac{a_{\mathcal L}}{\nD^2}+\mathcal O(\nD^{-3}).
 \label{eq:fullproxymonotonicity}
\end{equation}
At sufficiently high energy, the proxy decreases for vacuum loss with $\eta>3/8$
and for every quantum-limited amplifier. It increases for vacuum loss with
$\eta<3/8$.
For each fixed lattice and $\eta>3/8$, eventual decrease also holds
for thermal loss with all sufficiently small fixed $\bar n>0$.
\end{proposition}

The energy threshold and the range of thermal occupations may depend on the channel
and lattice. At $\eta=3/8$, $a_{\mathcal L}=0$, so the next nonzero coefficient
determines the derivative's sign.

\begin{proof}
We expand the equal-displacement contractions and their
derivatives under a summable bound. We then control unequal
displacements and Gram corrections. Continuity of the leading
coefficient gives the thermal extension.

\textit{Equal-displacement expansion.}
For either vacuum channel, the zeroth-order operator of
Eq.~\eqref{eq:R} is exact, $D_0=(1-t)t^{\hat n}$,
and the pair kernel takes the form

\begin{equation}
\begin{aligned}
 K_\Delta(\xi,\xi')&=
 e^{h_\Delta(|\xi|^2+|\xi'|^2)}
 \int_{\mathbb R}\varrho_F(k)
 e^{-c_a|\xi-e^{ik\ln t}\xi'|^2}\,dk,\\
 h_\Delta&=\frac{c_1\nD(\nD+1)}{1+\tilde n_\Delta}-\nD-\frac12
 +\frac{c_1\nD(\nD+1)}{{(1+\tilde n_\Delta)}^2\sqrt t(1+\sqrt t)},\\
 c_a&=\frac{c_1\nD(\nD+1)}{{(1+\tilde n_\Delta)}^2\sqrt t(1-t)}.
 \end{aligned}
\label{eq:vacuumpairenergy}
\end{equation}
For amplification, the reflection $\beta(x)/\sqrt\chi=-\xi(x)^\ast$ in
Eq.~\eqref{eq:coordinates} preserves norms, so the same argument applies.
The parameters of Eq.~\eqref{eq:parameters} give

\begin{equation}
h_\Delta=-\frac\chi2+
 \frac{4c_2-1}{8c_1^2\nD}+\mathcal O(\nD^{-2}),\qquad
 c_a(\ln t)^2=\frac1{c_1^2\nD}+\mathcal O(\nD^{-2}).
\label{eq:vacuumparameterexpansion}
\end{equation}
For loss, $t=t_1$ and $c_a=(\nD+1)\sqrt{t_1}$. For amplification,
${(1+\tilde n_\Delta)}=(G-1)\nD+G$ and $c_a=\nD\sqrt t$.
Expanding the diagonal integral and using $\int\varrho_F=1/4$ and $\int
k^2\varrho_F=1/32$ gives

\begin{equation}
K_\Delta(\xi,\xi)=
 \frac14e^{-\chi|\xi|^2}
 +\frac{(8c_2-3)|\xi|^2e^{-\chi|\xi|^2}}
 {32c_1^2\nD}+R_\Delta(\xi).
\label{eq:diagonalenergyexpansion}
\end{equation}
The remainder is bounded by $b_*q(|\xi|)e^{-c|\xi|^2}\nD^{-2}$,
and its $\nD$ derivative by $b_*q(|\xi|)e^{-c|\xi|^2}\nD^{-3}$,
for a fixed polynomial $q$ and positive constants $b_*,c$.
The second-order Taylor remainders of the exponential and cosine and their
derivatives give these bounds. All Fourier moments are finite. Since
$h_\Delta\to-\chi/2<0$, a summable Gaussian absorbs the polynomial factors in the
displacement. We can therefore sum and differentiate the expansion term by term.

\textit{Unequal displacements and Gram orthonormalization.}
Let $\ell>0$ be the minimum lattice separation. For $|\xi|,|\xi'|,|k|\leq\nD^{1/8}$, the rotation $e^{ik\ln t}$ moves
$\xi'$ by $\mathcal O(\nD^{-3/4})$. At sufficiently large $\nD$, distinct
vectors thus remain at least $\ell/2$ apart. Their contractions are exponentially
small because $c_a\sim\nD$.
Outside this region, the Gaussian lattice envelope and exponential
Fourier tail decay faster than every inverse power of $\nD$.
Differentiation adds only polynomial factors, preserving these bounds.
The Gram correction and its derivative are exponentially small by
the comb formula. Consequently unequal pairs and Gram corrections
contribute $\mathcal O(\nD^{-m})$ for every fixed $m>0$, including
after differentiation. Summing Eq.~\eqref{eq:diagonalenergyexpansion}
gives Eq.~\eqref{eq:fullproxymonotonicity}, and the sign of
$a_{\mathcal L}$ is that of $8c_2-3$.
Differentiating the Gram-corrected overlap in Eq.~\eqref{eq:codeenergy} gives
$d\bar n_C/d\nD=1+\mathcal O(\nD^2e^{-c\nD})>0$ at high energy. The same
monotonicity therefore holds as a function of the exact mean photon number.

\textit{Thermal loss.}
For fixed $0<t_E<1$, the second normal mode contributes. We expand its parameters
from Sec.~\ref{sec:closedform} to first order.

Write
$h^{(1)}:=[4\eta(1+t_E)-4\eta^2\sqrt{t_E}-(1+\sqrt{t_E})^2]/
[8\gamma^2(1+\sqrt{t_E})^2]$,
$c_b^{(0)}:=\chi\sqrt{t_E}/(1-t_E)$, and
$c_b^{(1)}:=-\eta(\eta+2)\sqrt{t_E}(1+t_E)/[2\gamma^2(1-t_E)^2]$.
Then

\begin{equation}
\begin{aligned}
 h_\Delta&=h_\infty+\frac{h^{(1)}}{\nD}+\mathcal O(\nD^{-2}),&
 c_b&=c_b^{(0)}+\frac{c_b^{(1)}}{\nD}+\mathcal O(\nD^{-2}),\\
 \ln t_2&=\ln t_E-\frac{\eta}{\gamma\nD}+\mathcal O(\nD^{-2}),&
 c_a(\ln t_1)^2&=\frac1{\gamma^2\nD}+\mathcal O(\nD^{-2}).
\end{aligned}
\label{eq:thermalfirstorderparameters}
\end{equation}
The same estimates as in the vacuum calculation yield
Eq.~\eqref{eq:fullproxymonotonicity} with
$\epsilon_\infty=\sum_{\xi\ne0}f_{\bar n}(\chi|\xi|^2)$ and
the coefficient

\begin{equation}
\begin{aligned}
 a_{\mathcal L}(\eta,\bar n)
 &=\sum_{\xi\in\mathcal L\setminus\{0\}}|\xi|^2e^{2h_\infty|\xi|^2}
 \int_{\mathbb R}\varrho_F(k)
 e^{-2c_b^{(0)}|\xi|^2[1-\cos(k\ln t_E)]}\\[-2pt]
 &\quad\times\left[
 2h^{(1)}-\frac{k^2}{\gamma^2}
 -2c_b^{(1)}[1-\cos(k\ln t_E)]
 +\frac{2\eta c_b^{(0)}}{\gamma}k\sin(k\ln t_E)
 \right]\,dk.
 \end{aligned}
\label{eq:thermalenergycoefficient}
\end{equation}
The last term comes from the dependence of $1-\cos(k\ln t_2)$ on $t_2$ when we
differentiate.
The extra second-mode exponential is at most one and its parameter
derivatives introduce only polynomial factors, so the lattice,
Fourier, and derivative bounds remain valid at every fixed temperature.

As $t_E\to0$, $c_b^{(0)},c_b^{(1)}\to0$ and
$h^{(1)}\to(4\eta-1)/(8\gamma^2)$.
Although $\ln t_E$ diverges, the trigonometric factors stay bounded and their
coefficients vanish, with at most one additional factor of $|k|$.
Also $h_\infty$ stays strictly negative uniformly near vacuum.
Dominated convergence in the integral and lattice sum therefore gives
$a_{\mathcal L}(\eta,\bar n)\to a_{\mathcal L}(\eta,0)$.
For $\eta>3/8$, this limit is positive, so the proxy eventually decreases for
sufficiently small fixed $\bar n>0$. At any fixed temperature, a nonzero
coefficient in Eq.~\eqref{eq:thermalenergycoefficient} determines the sign of the
derivative at sufficiently high energy.

\end{proof}

For $3/8<\eta\leq1/2$, the proxy decreases at high energy even though the vacuum
loss channel is antidegradable~\cite{caruso2006}. For $d_L>1$, antidegradability
rules out vanishing recovery infidelity. The limiting proxy $\epsilon_\infty$ need
not equal the infidelity floor.

\begin{remark}[Interpretation of proxy monotonicity]\label{rem:counterexample}
Proposition~\ref{prop:proxymonotonicity} establishes monotonicity of the
proxy and its certified upper bound. To compare the proxy with the
recovery fidelities in Ref.~\cite{zheng2025}, the local expansion in
Eq.~\eqref{eq:perturbative} requires the marginal reference at fixed
dimension and support. A decreasing proxy alone does not imply
strictly increasing optimal fidelity.

\end{remark}

\section{Lattice geometry beyond sphere packing}\label{sec:geometry}

The infinite-energy proxy is the sum of the environmental displacement-overlap
kernel over nonzero dual-lattice vectors [Eq.~\eqref{eq:fixedlimit}]. Reducing this
sum tightens the certified upper bound on infidelity.
For vacuum loss and quantum-limited amplification,
the kernel is a radially decreasing Gaussian. When the nearest shell dominates, maximizing the shortest dual-lattice distance is
a natural design goal, as for Gaussian displacement noise. Exact optimization
depends on the full sum. For non-Gaussian environments, the kernel can have zeros and nonmonotone radial
weights. Increasing the shortest distance alone may then fail to improve the proxy.

\begin{proposition}[Planar thermal-loss lattice optimality]\label{prop:thermalgeometry}
For fixed $0<\eta<1$ and $0\leq\bar n<\infty$, the hexagonal
lattice uniquely minimizes the infinite-energy $D_0$ infidelity proxy
among one-mode GKP lattices of fixed covolume, up to orthogonal
transformations.
\end{proposition}

\begin{proof}
We express the thermal kernel as a positive mixture of Gaussians
and apply the planar theta-function minimum to each Gaussian.
For $\bar n>0$, Eq.~\eqref{eq:thermaldiagonalintegral} gives
\begin{equation}
 \begin{aligned}
 f_{\bar n}(v)&=\int_{\mathbb R}\varrho_F(k)e^{-a_{\bar n}(k)v}\,dk,\\
 a_{\bar n}(k)&:=2\bar n+1-2\sqrt{\bar n(1+\bar n)}\cos(k\ln t_E),
 \qquad t_E=\frac{\bar n}{1+\bar n}.
 \end{aligned}
 \label{eq:thermalgaussianmixture}
\end{equation}
Here $\varrho_F(k)>0$ and $\int\varrho_F=1/4$ by
Eq.~\eqref{eq:fourierweight}, while
\[
 0<\bigl(\sqrt{1+\bar n}-\sqrt{\bar n}\bigr)^2
 \leq a_{\bar n}(k)
 \leq\bigl(\sqrt{1+\bar n}+\sqrt{\bar n}\bigr)^2.
\]
In particular, the kernel is completely monotone in the squared
displacement $v$. For every integer $q\geq0$,
\begin{equation}
 (-1)^q f_{\bar n}^{(q)}(v)
 =\int_{\mathbb R}\varrho_F(k)a_{\bar n}(k)^q
 e^{-a_{\bar n}(k)v}\,dk>0,\qquad v\geq0.
 \label{eq:thermalcomplete}
\end{equation}
The finite upper bound on $a_{\bar n}$ justifies differentiation under
the integral. For a planar displacement lattice $\mathcal L$, Tonelli's
theorem and Eq.~\eqref{eq:thermalproxylimit} give
\[
 \sum_{\xi\in\mathcal L\setminus\{0\}}f_{\bar n}(\chi|\xi|^2)
 =\int_{\mathbb R}\varrho_F(k)
 \sum_{\xi\in\mathcal L\setminus\{0\}}
 e^{-a_{\bar n}(k)\chi|\xi|^2}\,dk .
\]
The positive lower bound on $a_{\bar n}$ also makes this sum finite.
By Montgomery's theorem~\cite{montgomery1988}, the hexagonal lattice uniquely
minimizes the inner sum at each $k$ up to orthogonal transformations at fixed
covolume. The omitted origin contributes the same constant
for every lattice. Integration with positive weight preserves this
minimum and its uniqueness. In vacuum, $f_0(v)=e^{-v}/4$ and the
same theorem applies directly.
\end{proof}

For the Fock-state environment $\rhoE=\ket m\bra m$~\cite{lami2020}, where
$m\in\{0,1,\ldots\}$ is its photon number, the exact kernel follows
from $\bra m\hat D(\beta)\ket m=e^{-|\beta|^2/2}L_m(|\beta|^2)$.
Writing $v=|\beta(x)|^2=\chi|\xi(x)|^2$, it is
\begin{equation}
 f_m(v)=\tfrac14e^{-v}L_m(v)^2,\qquad
 f_m'(v)=\tfrac14e^{-v}L_m(v)[2L_m'(v)-L_m(v)],
 \label{eq:laguerrenodes}
\end{equation}
so Laguerre zeros are zeros of the overlap kernel.
For $m=1$, $f_1'=e^{-v}(1-v)(v-3)/4$, so $f_1$ decreases on $(0,1)$, increases on
$(1,3)$, then decreases again. The lattice sum depends
on shell multiplicities and their positions relative to these nodes.
A Gaussian theta sum also weights every shell. Although minimizing this sum and
maximizing the packing radius are distinct objectives, both select the hexagonal
lattice in two dimensions at fixed covolume~\cite{montgomery1988} and the
universally optimal $E_8$ and Leech lattices in dimensions $8$ and $24$ at fixed
density~\cite{cohn2022}.

For a hexagonal GKP code in a Fock environment, Voss \emph{et al.}~\cite{voss2026}
relate the coherent information in their Fig.~9 to suppressed leakage at rings
of zeros of the environmental characteristic function in their Fig.~10.
Their Fig.~3 reports fidelity and coherent information for separately optimized encodings.
For a pure environment, Eq.~\eqref{eq:environmentkernel} reduces to
$\tfrac14|\Tr[\rhoE\hat D(\beta)]|^2$. Its zeros therefore coincide
with those of the characteristic function. For a mixed environment,
the complementary output includes the purifier. A zero of
$\Tr[\rhoE\hat D(\beta)]$ need not cancel the off-diagonal overlaps
in Eq.~\eqref{eq:environmentkernel}. For Fock states,
Eq.~\eqref{eq:laguerrenodes} quantifies how the Laguerre zeros affect the
lattice that minimizes the infidelity bound.

Theorem~\ref{thm:rate} gives a lower bound on achievable GKP rates. A code tailored
to the environmental state can exceed this entropy-based guarantee.
Wang and Jiang~\cite{wangjiang2025gkp} match the lattice of a GKP code to that of a
pure GKP environmental state. Under their matching conditions, the ideal code
transmits a $d$-dimensional logical system perfectly at $\log d$ bits per use.
Their construction transmits a qubit at $\eta=1/3$ in the ideal limit.
Finite-energy approximations also give positive coherent information below
$\eta=1/2$, where our beam-splitter lower bound
$\max(\log\{\eta/(1-\eta)\}-S(\rhoE),0)$ vanishes even for pure environments.

\begin{figure}[t]
 \centering\includegraphics[width=\textwidth]{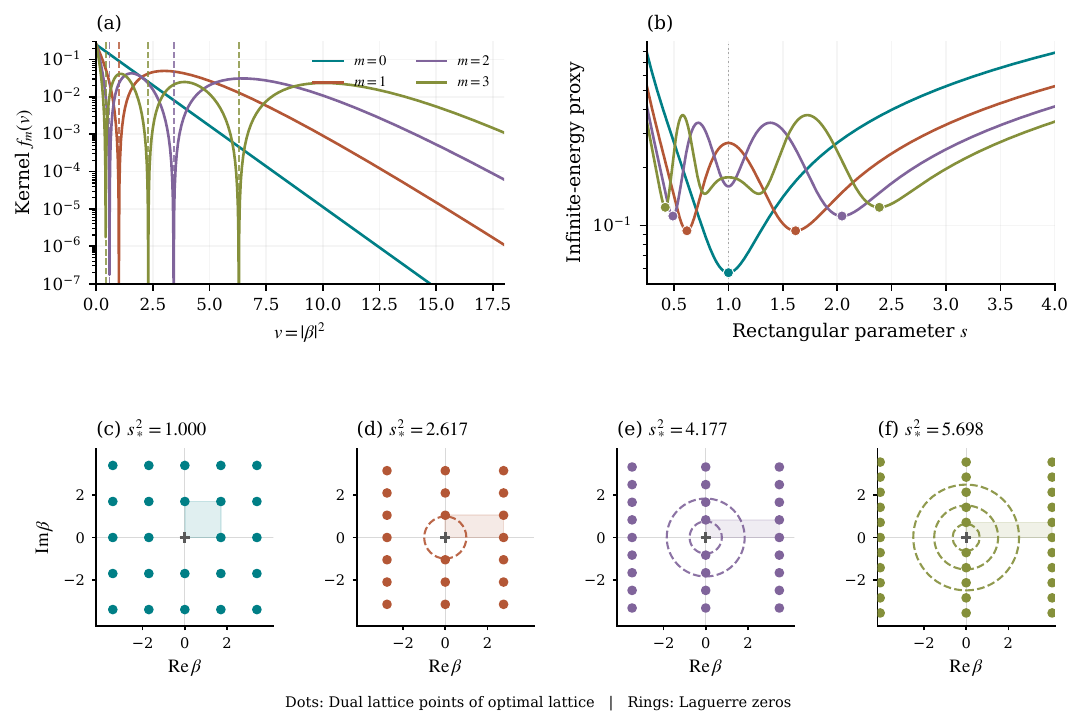}
 \caption{Environmental overlap nodes reshape the preferred lattice geometry.
 The environment is the Fock state $\ket m$~\cite{lami2020}.
 (a) The overlap kernel in Eq.~\eqref{eq:laguerrenodes}.
 (b) Infinite-energy proxy summed over the nonzero vectors of
$\Lambda_s^\perp:=\diag(s,s^{-1})\Z^2/\sqrt2$ at $\eta=0.65$. The stabilizer
lattice is symplectically integral with $d_L=2$.
 Dots mark numerical local minima on $1/4\leq s\leq4$.
 The dotted line marks the square lattice ($s=1$), which minimizes the vacuum curve.
 (c)--(f) Dual lattices for $m=0,1,2,3$ in $\beta$ coordinates. Each $s_*^2$ minimizes the
infinite-energy proxy over rectangular lattices with $1\leq s\leq4$.
 The stretch $s$ determines the kernel radii in (a) through
 $v=|\beta_{jk}|^2=(\pi\chi/2)(s^2j^2+k^2/s^2)$, with
 $\chi=\eta/(1-\eta)$ and $(j,k)\in\Z^2\setminus\{(0,0)\}$;
 the nearest axial shell has $v=\pi\chi/(2s^2)$.
 Dashed circles mark the Laguerre zeros, also indicated by
 color-matched dashed vertical lines in (a).
 Shading marks one cell. The sum excludes the origin.}
 \label{fig:nodes}
\end{figure}

Figure~\ref{fig:nodes} compares the full proxy sums for rectangular lattices at
$\eta=0.65$. Panels (c)--(f) show the minimizing lattices found in the search, with
environmental displacements
\[
 \beta_{jk}=\sqrt{\frac{\pi\chi}{2}}\,(sj+ik/s),\qquad
 (j,k)\in\mathbb Z^2 .
\]
The aspect ratio $s^2$ determines which values of $v=|\beta|^2$ the lattice samples
in panel (a). Since $|\beta_{jk}|^2=(\pi\chi/2)(s^2j^2+k^2/s^2)$, the nearest axial
shell has $v=\pi\chi/(2s^2)$ for $s\geq1$.

Each zero $v_{m,\ell}$ of $L_m$ defines a circle $|\beta|=\sqrt{v_{m,\ell}}$.
Lattice points near that circle contribute little to the proxy. For $m=1$, the nearest axial shell of the minimizing lattice lies at
$|\beta|^2\simeq1.115$, close to the zero at $1$. Contributions from the other
shells shift the minimum away from that zero.

\begin{samepage}
The kernels $f_0(v)=e^{-v}/4$ and
$f_1(v)=e^{-v}(1-v)^2/4$ correspond respectively to a vacuum
environment $\ket0$ and a one-photon environment $\ket1$.
A squeezed-vacuum environment $\hat S(r)\ket0$, with
$\hat S(r):=\exp[r(\hat e^2-\hat e^{\dagger2})/2]$, instead has
\[
 f_{\rm sq}(\beta)=\tfrac14
 \exp[-e^{2r}(\operatorname{Re}\beta)^2
      -e^{-2r}(\operatorname{Im}\beta)^2].
\]
\end{samepage}
All three environments are pure and have $S=0$. Their kernels differ in shape but
share the normalization $\int_{\mathbb C}f(\beta)\,d^2\beta/\pi=1/4$ in
environmental displacement coordinates. In lattice coordinates, the integral
includes the factor $\chi^{-1}$ from Eq.~\eqref{eq:spectralintegral}.

\section{Numerical results}\label{sec:numerics}

We compare the Petz infidelity $1-\Fp$ [Eq.~\eqref{eq:FP}] with the
proxy [Eq.~\eqref{eq:eps}] for each reference and track their ratio as
the code energy increases.

\subsection[Finite-energy evaluation of the infidelity proxy]{Finite-energy evaluation of the infidelity proxy}
\label{sec:finiteproxy}

For Fig.~2(c) of the Letter, we evaluate the full finite-energy proxy using
Eq.~\eqref{eq:gramclosed}, which combines the thermal-loss pair
kernel~\eqref{eq:fourierpair} with exact Gram orthonormalization.
For quantum-limited amplification we use Eq.~\eqref{eq:vacuumpairenergy}, and for
finite Fock support we use Eq.~\eqref{eq:qecexpansion}.
The thermal-loss lattice sum converges absolutely when $h_\Delta<0$,
as holds at sufficiently large energy by
Eq.~\eqref{eq:thermalparameterlimits}.

\begin{figure}[htb]
\centering
\includegraphics[width=0.70\textwidth]{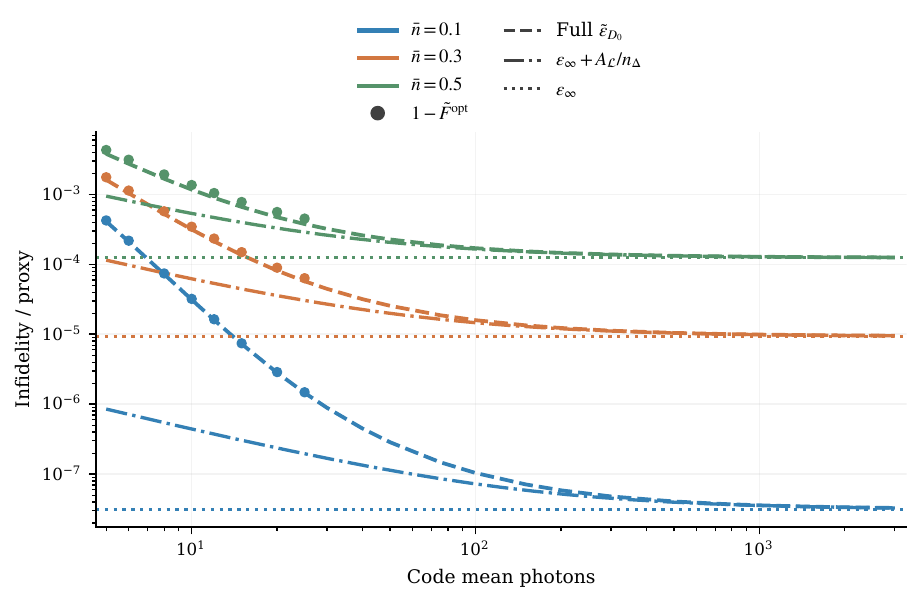}
\caption{Convergence of the first-order energy expansion to the
full finite-energy proxy. For square qubit GKP codes under thermal
loss at $\eta=0.95$, dashed curves show the Gram-orthonormalized
$D_0$-reference proxy, dash-dotted curves its first-order expansion,
and dotted lines its infinite-energy limit. Points show near-optimal
infidelity $1-\Fp$ for mean photon numbers from 5 to 25.
Colors distinguish the bath occupations $\bar n=0.1,0.3,0.5$.
The horizontal axis gives the exact mean code energy corresponding to the value of
$\nD$ used in each expression.}
\label{fig:highenergycomparison}
\end{figure}

Write $M_{\hat C_\Delta}=\sum_\xi \hat W_\xi\otimes\hat O_\xi$
with $\hat W_0=I_L$, and use the Gram matrix
$\hat G_\Delta=\sum_\xi \hat W_\xi e^{-(\nD+1/2)\abs\xi^2}$ and
$\hat H_\Delta=\hat G_\Delta^{-1/2}$ from Remark~\ref{rem:gram}.
Put $B_0:=\hat H_\Delta^2-I_L$ and $B_\xi:=\hat H_\Delta \hat W_\xi \hat H_\Delta$
for $\xi\neq0$. The Gram correction on both logical indices and the identity $\hat O_0=D_0$ give

\begin{equation}
 \tilde\epsilon_{D_0}(M_\Delta)
 =\frac1{\dL}\sum_{\xi,\xi'\in\mathcal L}
 \Tr(B_\xi^\dagger B_{\xi'})K_\Delta(\xi,\xi').
 \label{eq:gramclosed}
\end{equation}
For Fig.~\ref{fig:highenergycomparison}, we include all lattice pairs
within each numerical cutoff and the full Gram correction in
Eq.~\eqref{eq:gramclosed}. The first-order approximation adds
$a_{\mathcal L}/\nD$ to the limit
$\epsilon_\infty$ in Eq.~\eqref{eq:thermalproxylimit}. At fixed channel and
lattice, the remainder is $\mathcal O(\nD^{-2})$
[Eqs.~\eqref{eq:fullproxymonotonicity} and \eqref{eq:thermalenergycoefficient}].

\begin{figure}[t]
 \centering\includegraphics[width=\textwidth]{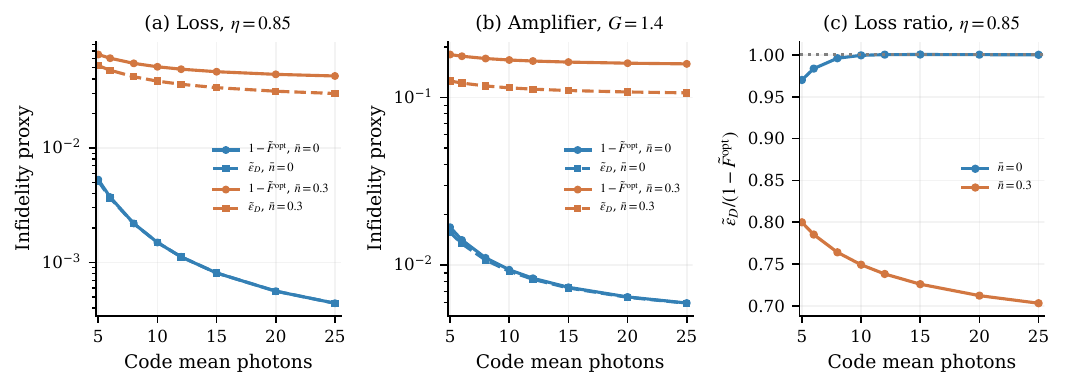}
 \caption{Finite-energy Petz infidelity and its marginal-reference proxy
 for a square GKP qubit. The horizontal axis gives the exact mean photon
 number after Gram orthonormalization. Circles show $1-\Fp$ and squares
 show $\tilde\epsilon_{D_{\rm marg}}$ for (a) thermal loss at $\eta=0.85$
 and (b) thermal amplification at $G=1.4$, each at $\bar n=0$ and $0.3$.
 The plots abbreviate $D_{\rm marg}$ as $D$.
 (c) The ratio $\tilde\epsilon_{D_{\rm marg}}/(1-\Fp)$ for panel (a).
 Higher-order terms in the local expansion can shift the ratio away
 from one (Lemma~E2 of Ref.~\cite{zheng2025}).}
 \label{fig:finite}
 \label{fig:diagnostic}
\end{figure}

\begin{figure}[t]
 \centering\includegraphics[width=\textwidth]{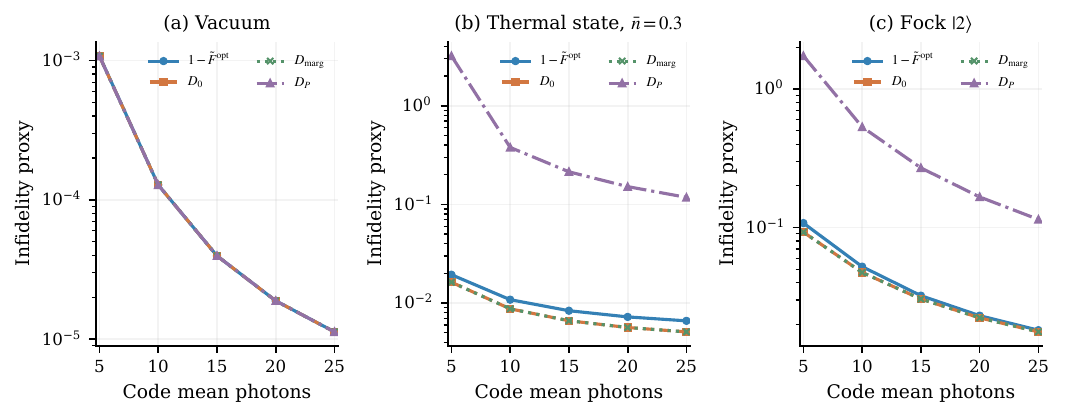}
 \caption{Reference choice changes the finite-energy infidelity proxy.
 Square qubit GKP codes undergo loss at $\eta=0.9$ in all three
 panels, with (a) a vacuum environment, (b) a thermal state of mean
 occupation $\bar n=0.3$, and (c) the two-photon Fock state $\ket2$.
 Circles show the near-optimal infidelity from Eq.~\eqref{eq:FP}. Squares, crosses,
and triangles show the proxy in Eq.~\eqref{eq:eps} for $D_0$, $D_{\rm marg}$, and
$D_{\rm p}$, respectively.
 The proxy curves are labeled by their reference alone, with $D_P$
 denoting the product reference $D_{\rm p}$.
 The $D_0$ and $D_{\rm marg}$ curves nearly coincide on this scale.
 The horizontal coordinate is the mean energy of the Gram-isometric code.}
 \label{fig:referencecomparison}
\end{figure}

\subsection{Numerical parameters and checks}

In Fig.~1(b) of the Letter, $\tau:=G\eta$ is the net transmissivity
or gain. We apply Sec.~\ref{sec:low_noise_capacity} with $\bar n=(G-1)/(1-\tau)$
for loss ($\tau<1$), $\bar n=(G-\tau)/(\tau-1)$ for amplification ($\tau>1$)
and $v=G-1$ for displacement noise ($\tau=1$).
Both axes use the pure-channel capacities~\cite{wolf2007}.
Analogues of Fig.~\ref{fig:thermal_loss_capacity} use $(\bar n,G)$ for
amplification and $v$ alone for displacement noise.

In Fig.~2(a) of the Letter, $\bar n_\star$ solves the thermal-loss
inequality in Sec.~\ref{sec:low_noise_capacity} at equality for $\eta=0.9$.
For $\bar n>\bar n_\star$, we evaluate Zhuang's Gaussian-extension bound
[Theorem~4 and Eq.~(A.10) of Ref.~\cite{zhuang2026thermal}] by local optimization
and check Eqs.~(M2) and (M3) of that reference at each point.
We also use a data-processing bound. A thermal attenuator with transmissivity
$u>\eta$ and occupation $m=(1-\eta)\bar n\,u/[\eta(1-u)]$ followed by pure
loss of transmissivity $\eta/u$ reproduces the target channel. When $(u,m)$
lies on the boundary of Zhuang's sufficient region, we plot the smaller of
the extension bound and $\log[u/(1-u)]-g_2(m)$.

G.Z. used OpenAI Codex (GPT-6) to help implement the numerical upper
bound and prepare Figs.~1(b) and~2(a) of the Letter and
Fig.~\ref{fig:thermal_loss_capacity} of this Supplemental Material.

For each point in Fig.~\ref{fig:finite}, we evaluate the Petz infidelity
and the marginal-reference proxy for the same Gram-orthonormalized code
and channel. Lemma~\ref{lem:linear} gives
$\tilde\epsilon_{D_{\rm marg}}/(1-\Fp)\geq1/4$ whenever $1-\Fp>0$.

\begin{samepage}
For Fig.~\ref{fig:referencecomparison}, we use the same basis of discarded-output
and purification labels for all three references. We compute the zero-displacement
reference from the exact finite-Fock QEC polynomial and the product reference from
Eq.~\eqref{eq:DP}.
We repeated the calculations with larger cutoffs for the input, comb,
outcomes, bath, and inverse reference.
\par
\end{samepage}

For the thermal-loss channel in Fig.~2(c) of the Letter, $\eta=0.95$ and $\bar
n=0.1,0.3,0.5$. We evaluate the Petz infidelity directly for mean photon numbers
from 5 to 25.
The dashed curves show the $D_0$ proxy up to 3000 photons
[Eq.~\eqref{eq:gramclosed}]. We use lattice radii 8 and 10 and quadrature orders
384 and 768. Equation~\eqref{eq:codeenergy} gives the horizontal coordinate. The
dotted lines show the infinite-energy limit in Eq.~\eqref{eq:thermalproxylimit}.

\clearpage
\section[Mathematical identities]{Mathematical identities}\label{sec:mathidentities}
This section collects the operator inequalities and integral
identities used in the QEC and coding proofs.

\begin{lemma}[Square-root comparison]\label{lem:rootcomparison}
Let $A,B$ be positive trace-class operators with
$\supp A\subseteq\supp B$. In an eigenbasis $B=\sum_m b_m\ket m\bra m$
on its support, set $X_{mn}:=(A-B)_{mn}/(\sqrt{b_m}+\sqrt{b_n})$.
If $X$ is Hilbert--Schmidt, then
$\norm{\sqrt A-\sqrt B}_F^2\leq4\norm X_F^2$.

\end{lemma}
\begin{proof}
We prove the finite-matrix bound using a Sylvester equation and extend it by
spectral compression and continuity of the square root.
\emph{Finite matrices.}
For finite matrices $A\geq0$ and $B>0$, set $C\mathrel{:=}\sqrt B$,
$Y\mathrel{:=}\sqrt A-C$, and $\mathcal T_C(Z)\mathrel{:=}CZ+ZC$. The inverse is
$\mathcal T_C^{-1}(Z)=\int_0^\infty e^{-tC}Ze^{-tC}dt$. Since $C>0$, the integral
converges. The inverse preserves positivity and is self-adjoint in the
Hilbert--Schmidt inner product.
The defining Sylvester equation for $X$ is

\begin{equation}
\mathcal T_C(X)=CX+XC=A-B,\qquad X\mathrel{:=}\mathcal T_C^{-1}(A-B).
\label{eq:sylvester}
\end{equation}
Keeping the factor order in $A=(C+Y)^2=B+CY+YC+Y^2$ gives

\begin{equation}
X=Y+\mathcal T_C^{-1}(Y^2).
\label{eq:Xidentity}
\end{equation}
Since $\sqrt A\geq0$ we have $Y\geq-C$, and $\mathcal T_C(I/2)=C$ gives
$\mathcal T_C^{-1}(Y)\geq-I/2$. Pairing Eq.~\eqref{eq:Xidentity} with $Y$ and using
self-adjointness,

\begin{equation}
\Tr(YX)=\Tr(Y^2)+\Tr\big[\mathcal T_C^{-1}(Y)\,Y^2\big]\geq\tfrac12\norm{Y}_{F}^2 ,
\end{equation}
because $\Tr(HP)\geq0$ for $H\mathrel{:=}\mathcal T_C^{-1}(Y)+I/2\geq0$ and $P\mathrel{:=}Y^2\geq0$. Cauchy--Schwarz then gives $\norm{Y}_{F}\leq2\norm{X}_{F}$, i.e.

\begin{equation}
\norm{\sqrt A-\sqrt B}_{F}^2\leq4\norm{X}_{F}^2 .
\label{eq:rootbound}
\end{equation}

\emph{Trace-class operators.} Now let $A,B$ be positive trace-class
operators, with $\supp A\subseteq\supp B$. On $\supp B$, write
$B=\sum_m b_m\ket m\bra m$, $b_m>0$, and set

\begin{equation}
P_j\mathrel{:=}\mathbf1_{[1/j,\infty)}(B)
     =\sum_{b_m\geq1/j}\ket m\bra m,\qquad
 A_j\mathrel{:=}P_jAP_j,\qquad B_j\mathrel{:=}P_jBP_j .
\label{eq:spectralcompression}
\end{equation}
The projections $P_j$ increase strongly to the identity on $\supp B$. Each has
finite rank because $\rank P_j\leq j\Tr B$.
Apply the finite-matrix bound on $\operatorname{span}\{\ket m:b_m\geq1/j\}$, where $B_j>0$,
and extend the resulting operators by zero.

Assume the weighted square sum is finite and define the Hilbert--Schmidt matrix
$X$ by $X_{mn}\mathrel{:=}(A-B)_{mn}/(\sqrt{b_m}+\sqrt{b_n})$.
The solution for the compressed problem is $X_j=P_jXP_j$, and

\begin{equation}
\norm{X_j}_F^2
 =\sum_{\substack{b_m\geq1/j\\b_n\geq1/j}}\abs{X_{mn}}^2
 \ \uparrow\ \sum_{m,n}\abs{X_{mn}}^2=\norm{X}_F^2 .
\label{eq:monotonenorm}
\end{equation}
Also $\norm{A_j-A}_1\to0$ and $\norm{B_j-B}_1\to0$.

The square-root continuity estimate

\begin{equation}
\norm{\sqrt A-\sqrt B}_F^2\leq\norm{A-B}_1
\label{eq:sqrtcontinuity}
\end{equation}
holds for positive trace-class operators. Indeed, with $Y=\sqrt A-\sqrt B$,
trace-norm duality and cyclicity give
$\norm{A-B}_1\geq\Tr[\operatorname{sign}(Y)(A-B)]
=\Tr[|Y|(\sqrt A+\sqrt B)]\geq\Tr Y^2$.
In an eigenbasis of $Y$, positivity of both square roots bounds each diagonal entry
of $\sqrt A+\sqrt B$ below by the absolute value of the corresponding entry of $Y$.
The Hilbert--Schmidt H\"older inequality ensures finite traces. By Eq.~\eqref{eq:sqrtcontinuity}, $\sqrt{A_j}$ and $\sqrt{B_j}$ converge in
Frobenius norm to $\sqrt A$ and $\sqrt B$, respectively. Together with
Eq.~\eqref{eq:monotonenorm}, this extends Eq.~\eqref{eq:rootbound} to trace-class
operators.

\end{proof}

\begin{lemma}[Oscillator envelope on tempered distributions]\label{lem:heatkernel}
For $s>0$, $e^{-s\hat n_{\rm tot}}$ is injective on tempered
distributions and maps them into Schwartz functions.

\end{lemma}
\begin{proof}
The Hermite coefficients of a tempered distribution grow at most
polynomially. The envelope multiplies the coefficient with multi-index
$\boldsymbol m$ by the nonzero factor $e^{-s|\boldsymbol m|_1}$.
This rapid decay characterizes Schwartz functions. If the result vanishes, every
original Hermite coefficient vanishes, proving injectivity.

\end{proof}

\begin{lemma}[Normal ordering of a displaced geometric operator]\label{lem:normalordering}
Let $\hat f$ be a bosonic annihilation operator and
$\hat n:=\hat f^\dagger\hat f$. For $0<r<1$ and $z\in\mathbb C$,

\begin{equation}
e^{z\hat f^\dagger}r^{\hat n}e^{-z^*\hat f}
 =e^{|z|^2/(1+r)}
 \hat D\!\left(\frac z{1+r}\right)r^{\hat n}
 \hat D\!\left(\frac z{1+r}\right).
\label{eq:displacednormalorder}
\end{equation}
\end{lemma}
\begin{proof}
Normal ordering the displacement operators and using
$\hat f r^{\hat n}=r\,r^{\hat n}\hat f$ and
$r^{\hat n}\hat f^\dagger=r\hat f^\dagger r^{\hat n}$ gives

\[
\hat D(h)r^{\hat n}\hat D(h)
 =e^{-(1+r)|h|^2}e^{(1+r)h\hat f^\dagger}
 r^{\hat n}e^{-(1+r)h^*\hat f}.
\]
Set $h=z/(1+r)$.

\end{proof}

\begin{lemma}[Hermite coefficient identity]\label{lem:hermitecoefficients}
For $b>0$, $z\in\mathbb C$ and nonnegative integers $a,h$,

\begin{equation}
[y^aw^h]e^{byw-z^*y+zw}
 =\frac{b^{(a+h)/2}}{\sqrt{a!h!}}
 e^{|z|^2/(2b)}\bra h\hat D(z/\sqrt b)\ket a.
\label{eq:hermiteidentity}
\end{equation}
\end{lemma}
\begin{proof}
Expansion of the left side gives
$\sum_{j=0}^{\min(a,h)}b^j(-z^*)^{a-j}z^{h-j}/[j!(a-j)!(h-j)!]$.
The normal-ordered form
$\hat D(\alpha)=e^{-|\alpha|^2/2}e^{\alpha\hat f^\dagger}e^{-\alpha^*\hat f}$
gives the same sum on the right after setting $\alpha=z/\sqrt b$.

\end{proof}

\begin{lemma}[Finite-projection approximation]\label{lem:finiteprojection}
Let $\hat\Phi:\mathbb C^k\to\mathcal H$ be an isometry and let $\hat\Pi_L$ be
finite-rank orthogonal projections that converge strongly to $I$.
For sufficiently large $L$,

\begin{equation}
G_L:=\hat\Phi^\dagger\hat\Pi_L\hat\Phi\to I_k,\qquad
 \hat\Psi_L:=\hat\Pi_L\hat\Phi G_L^{-1/2}\to\hat\Phi,\qquad
 \hat\Psi_L^\dagger\hat\Psi_L=I_k.
\label{eq:fockapproximation}
\end{equation}
The convergence is in operator norm. For every state $d$ on
$\mathbb C^k$, $\norm{\hat\Psi_Ld\hat\Psi_L^\dagger-\hat\Phi d\hat\Phi^\dagger}_1
\leq2\norm{\hat\Psi_L-\hat\Phi}$.

\end{lemma}
\begin{proof}
On the unit sphere of the finite-dimensional range of $\hat\Phi$, strong
convergence is uniform. Hence $G_L\to I_k$ in operator norm. For large $L$,
$G_L^{-1/2}$ exists and converges to $I_k$, which gives the stated isometry and
convergence. Split the state difference as
$(\hat\Psi_L-\hat\Phi)d\hat\Psi_L^\dagger+\hat\Phi d(\hat\Psi_L^\dagger-\hat\Phi^\dagger)$.
Trace-norm submultiplicativity and the unit norms of the isometries give
the claimed bound.

\end{proof}

\begin{lemma}[Two-mode Gaussian normal modes]\label{lem:gaussiannormalmodes}
Let $d$ be a zero-mean two-mode Gaussian state with finite occupations,
$\langle\hat f_j^\dagger\hat f_j\rangle=n_j$, $\langle\hat f_1\hat f_2\rangle=c\geq0$,
and all other independent anomalous and intermode moments zero.
Under the two-mode squeezing transformation with
$\tanh(2r)=2c/(n_1+n_2+1)$, its thermal occupations are

\begin{equation}
n_\pm:=\frac12\left[\sqrt{(n_1+n_2+1)^2-4c^2}-1
             \pm(n_1-n_2)\right].
\label{eq:gaussiannormalmodes}
\end{equation}
The labels $+$ and $-$ refer to the first and second modes,
respectively.

\end{lemma}
\begin{proof}
Set $\hat a_1=\cosh r\,\hat f_1-\sinh r\,\hat f_2^\dagger$
and $\hat a_2=\cosh r\,\hat f_2-\sinh r\,\hat f_1^\dagger$.
Their correlation is
$c\cosh(2r)-(n_1+n_2+1)\sinh(2r)/2=0$.
The occupations differ by $n_1-n_2$ and sum to $\sqrt{(n_1+n_2+1)^2-4c^2}-1$, which
gives $n_\pm$. Since the state is Gaussian and the cross moments vanish, the new
modes are in the product state $\rho_{\rm th}(n_+)\otimes\rho_{\rm th}(n_-)$.

\end{proof}

\begin{lemma}[All-vector symplectic first moment]\label{lem:allvectors}
The primitive-vector mean in Eq.~(0.3) of Ref.~\cite{kelmeryu2021} implies
Eq.~\eqref{eq:siegel} for every nonnegative integrable $f$
(see also Eqs.~(117)--(118) of Ref.~\cite{conrad2026shadows}).

\end{lemma}
\begin{proof}
Each nonzero lattice vector has a unique decomposition into a primitive vector and
a positive integer multiplier. Tonelli's theorem and the primitive-vector
constant $1/\zeta(2N)$ give
$\mathbb E S_f=\zeta(2N)^{-1}\sum_{j\geq1}\int f(jx)\,d^{2N}x
=\zeta(2N)^{-1}\sum_{j\geq1}j^{-2N}\int f=\int f$.
Monotone convergence extends the compactly supported formula to
nonnegative integrable functions.

\end{proof}

\begin{lemma}[Hardy--Hille identity, Eq.~(G17) of Ref.~\cite{zheng2025}]\label{lem:hardyhille}
For $j\geq0$, $x,y\geq0$, and $0<t<1$,

\begin{equation}
\sum_{k\geq0}\frac{k!}{(k+j)!}{t}^kL_k^{(j)}(x)L_k^{(j)}(y)
 =\frac{(xyt)^{-j/2}}{1-t}e^{-t(x+y)/(1-t)}I_j\!\left(\frac{2\sqrt{xyt}}{1-t}\right).
\label{eq:hardyhille}
\end{equation}
Zero arguments are interpreted by continuity.

\end{lemma}

\begin{lemma}[Fourier representation of spectral weights]\label{lem:fourierskellam}
For $\lambda_r,\lambda_s>0$ and $\nu_{rs}:=\tfrac12\ln(\lambda_r/\lambda_s)$,

\begin{equation}
w_{rs}(\omega):=\frac{\lambda_r\lambda_s}{(\sqrt{\lambda_r}e^{\omega/4}+\sqrt{\lambda_s}e^{-\omega/4})^2}
 =\frac{\sqrt{\lambda_r\lambda_s}}{4\cosh^2[(\omega+2\nu_{rs})/4]}\ \leq\ \frac{\sqrt{\lambda_r\lambda_s}}4 .
\label{eq:spectralweight}
\end{equation}
Define $\varrho_F(k)\mathrel{:=}2k/\sinh(2\pi k)$ with $\varrho_F(0)=1/\pi$ by
continuity. This positive, even function has integral $1/4$ and satisfies

\begin{equation}
\frac1{4\cosh^2(s/4)}=\int_\R\varrho_F(k)e^{iks}\,dk .
\label{eq:fourierweight}
\end{equation}
Let $J_j$ be independent symmetric Skellam variables with
$\Pr(J_j=m)=e^{-z_j}I_{\abs m}(z_j)$ and $z_j\geq0$. Then for real $\tau_j,\theta_j$,

\begin{equation}
\E\Big[w_{rs}\Big(\sum_j\tau_jJ_j\Big)e^{-i\sum_j\theta_jJ_j}\Big]
 =\sqrt{\lambda_r\lambda_s}\int_\R\varrho_F(k)\,e^{2ik\nu_{rs}}
 \exp\Big[\sum_jz_j\{\cos(k\tau_j-\theta_j)-1\}\Big]dk,
\label{eq:universal}
\end{equation}
whose modulus is at most $\sqrt{\lambda_r\lambda_s}/4$.

\end{lemma}
\begin{proof}
With $v=e^{s/2}$, the forward Fourier transform is

\[
\int_{\mathbb R}\frac{e^{-iks}}{4\cosh^2(s/4)}\,ds
 =2\int_0^\infty\frac{v^{-2ik}}{(1+v)^2}\,dv
 =2\Gamma(1-2ik)\Gamma(1+2ik)
 =\frac{4\pi k}{\sinh(2\pi k)}.
\]
The beta integral gives the middle equality, and the gamma reflection formula gives
the last. Fourier inversion yields Eq.~\eqref{eq:fourierweight}. At $s=0$, this
gives $\int\varrho_F=1/4$.
Substituting into Eq.~\eqref{eq:spectralweight}, we can exchange expectation and
integration since $\varrho_F$ is integrable and the phases have unit modulus. Each $J_j$ is the difference of two independent Poisson variables of mean $z_j/2$,
so $\E e^{i\vartheta J_j}=\exp[z_j(\cos\vartheta-1)]$. Independence gives the
product of these characteristic functions. Each factor has modulus at most one,
which proves the bound.

\end{proof}

\begin{lemma}[Geometric moments]\label{lem:geometricmoments}
For $0<t<1$ and nonnegative integers $v,w$, there is a constant
$b_{vw}>0$, independent of $t$, such that

\begin{equation}
\norm{(\hat f^\dagger)^v t^{\hat n/2}\hat f^w}_F^2
 =\sum_{m\geq0}t^m\frac{(m+v)!(m+w)!}{(m!)^2}
 \leq b_{vw}(1-t)^{-(v+w+1)}.
\label{eq:geometricmoments}
\end{equation}
\end{lemma}
\begin{proof}
The factorial ratio is a polynomial in $m$ of degree $v+w$. The geometric sum
therefore has the stated order, with $b_{vw}$ depending only on $v,w$.
 \end{proof}

\let\standardbibfont\bibfont
\renewcommand{\bibfont}{\standardbibfont\setlength{\baselineskip}{0.87\baselineskip}}